\documentclass[11pt,reqno]{amsart}

\usepackage[T1]{fontenc}
\usepackage[utf8]{inputenc}
\usepackage{lmodern}
\usepackage[a4paper,margin=1.15in]{geometry}
\usepackage{amsmath,amssymb,amsthm,mathtools}
\usepackage{microtype}
\usepackage{booktabs,multirow,array,tabularx}
\usepackage{graphicx}
\newcommand{\BNpoints}{325}
\newcommand{\BNrmin}{1.2}
\newcommand{\BNrmax}{6.3}
\newcommand{\BNrmed}{2.5}
\newcommand{\BNexpA}{31}
\newcommand{\BNexpB}{171}
\newcommand{\BNatanA}{42}
\newcommand{\BNarfmed}{0.99}
\newcommand{\BNarfmin}{0.91}
\newcommand{\BNarfmax}{1.11}
\newcommand{\BNkexpA}{3.9}
\newcommand{\BNkexpB}{14}
\newcommand{\BNkexpC}{30}
\newcommand{\BNkexpD}{59}
\newcommand{\BNkexpE}{2.0}

\newcommand{\BNwrapN}{22}
\newcommand{\BNwrapF}{31}
\newcommand{\BNwrapB}{31}
\newcommand{\BNwrapM}{46}
\newcommand{\BNpiM}{0.11}
\newcommand{\BNlogM}{0.23}
\newcommand{\BNguardrej}{24}
\newcommand{\BNgapmed}{3}
\newcommand{\BNgapq}{7}
\space 
\usepackage{xcolor}
\usepackage{enumitem}
\usepackage{algorithm}
\usepackage[noend]{algpseudocode}
\usepackage{siunitx}
\usepackage{caption}
\usepackage{needspace}
\usepackage[colorlinks=true,linkcolor=blue!50!black,citecolor=green!40!black,urlcolor=blue!50!black]{hyperref}
\usepackage[capitalise,noabbrev]{cleveref}

\setlist{itemsep=2pt,topsep=4pt}
\allowdisplaybreaks[2]

\newtheorem{theorem}{Theorem}[section]
\newtheorem{lemma}[theorem]{Lemma}
\newtheorem{proposition}[theorem]{Proposition}

\theoremstyle{definition}
\newtheorem{definition}[theorem]{Definition}

\theoremstyle{remark}
\newtheorem{remark}[theorem]{Remark}

\newcommand{\R}{\mathbb{R}}
\newcommand{\Z}{\mathbb{Z}}
\newcommand{\Q}{\mathbb{Q}}

\newcommand{\M}{\mathsf{M}}                 
\newcommand{\ulp}{\operatorname{ulp}}
\newcommand{\agm}{\operatorname{agm}}
\newcommand{\atan}{\operatorname{atan}}
\newcommand{\atanh}{\operatorname{atanh}}
\newcommand{\asin}{\operatorname{asin}}
\newcommand{\acos}{\operatorname{acos}}

\newcommand{\acosh}{\operatorname{acosh}}
\newcommand{\logp}{\operatorname{log1p}}
\newcommand{\expm}{\operatorname{expm1}}

\newcommand{\rnd}{\operatorname{rnd}}

\newcommand{\bits}{w}                       
\newcommand{\floor}[1]{\left\lfloor #1 \right\rfloor}
\newcommand{\ceil}[1]{\left\lceil #1 \right\rceil}
\newcommand{\abs}[1]{\left| #1 \right|}
\newcommand{\code}[1]{\texttt{\detokenize{#1}}}
\newcommand{\Oh}{O}
\newcommand{\eps}{\varepsilon}
\newcommand{\hF}[2]{{}_{#1}F_{#2}}

\renewcommand{\Im}{\operatorname{Im}}
\algrenewcommand\algorithmicrequire{\textbf{Input:}}
\algrenewcommand\algorithmicensure{\textbf{Output:}}
\algnewcommand{\LineComment}[1]{\State \(\triangleright\) \textit{#1}}

\title[Arbitrary-precision elementary functions in FLINT]{Arbitrary-precision elementary functions in FLINT 3.7}
\author{Fredrik Johansson}
\address{Inria Bordeaux and Institut de Math\'ematiques de Bordeaux, 33400 Talence, France}
\email{fredrik.johansson@gmail.com}
\date{December 16, 2026. Describes FLINT 3.7.0-dev at commit \texttt{fce4579e2}.}

\begin{document}

\begin{abstract}
We describe the new implementation of the elementary functions in FLINT~3.7,
covering all precisions from one machine word to billions of bits.
In our benchmarks it is $1.2$ to $6.3$ times faster than FLINT~3.6 and $2$ to $56$ times faster than MPFR.
We describe algorithms, precomputation strategies,
techniques for low-level arithmetic,
error bounds and tuning.
A common set of fixed-point kernels
serves all input and output formats
including balls with rigorous error bounds
and binary and decimal floating-point numbers with correct rounding.
A separate set of elementary functions is provided
for floating-point expansions and balls in double precision up to quad-double precision;
applied to vectors, these are $1.2$ to $18$ times faster than
the arbitrary-precision functions.
\end{abstract}

\maketitle
\enlargethispage{3pt}

\setcounter{tocdepth}{1}
\tableofcontents

\section{Introduction}\label{sec:intro}

The elementary functions are, after the four arithmetic operations and the square root,
the most frequently used primitives of arbitrary-precision numerical software.
They sit in the inner loops of many algorithms and they are called at every conceivable
precision: a few bits beyond machine precision when a computation in doubles needs a little headroom,
hundreds or thousands of digits in scientific computing when dealing with
ill-conditioned problems,
and up to millions of digits in computational number theory.
A general-purpose library should be near-optimal across this whole range.

FLINT \cite{FLINT} has provided the elementary functions in rigorous ball arithmetic
since its merger with the Arb library \cite{Johansson2017arb} in version~3.0.
That implementation grew out of three layers written over a decade:
table-based code in fixed-point arithmetic for precisions up to about 4600 bits \cite{Johansson2015elementary},
multi-prime argument reduction for higher precision \cite{Johansson2022multiprime},
and the bit-burst algorithm with binary splitting beyond.
This paper describes its complete replacement in the development version of FLINT~3.7:
a new module, \code{mp_real}, which evaluates all elementary functions
through one set of fixed-point kernels,
together with the layers through which every numeric type of the library uses those kernels.
Our goals are twofold: to document what the code does, with the constants and tuning parameters
that determine its behaviour, and to give an essentially self-contained and, we hope, readable account of the
state of the art in arbitrary-precision elementary function evaluation,
with proofs of the error bounds that a rigorous implementation needs.

\subsection{Background}

\subsubsection*{Asymptotically fast algorithms}
We write $\M(n)$ for the cost of multiplying $n$-bit integers.
Brent showed in 1976 that the elementary functions can be evaluated to $n$ bits
in time $\Oh(\M(n) \log n)$ \cite{Brent1976jacm}, using the quadratically convergent
arithmetic-geometric mean (AGM) iteration for the logarithm \cite{Salamin1976} and Newton's method for the inverse functions,
and, by entirely different means, in time $\Oh(\M(n) \log^2 n)$:
the argument is split into pieces of geometrically increasing length
and the Taylor series of each piece, a series of rational numbers, is summed by \emph{binary splitting}
\cite{Brent1976complexity,Brent1976zero}.
This second method is known as the \emph{bit-burst algorithm}; the same idea
was rediscovered and extended by E.~Karatsuba \cite{Karatsuba1991},
and binary splitting itself is the method of choice for constants given by hypergeometric series,
such as the Chudnovsky series for $\pi$ \cite{ChudnovskyChudnovsky1988,HaiblePapanikolaou1998,CHTZZ2007}.
Although the AGM has the better exponent, its constant factor is large,
and the bit-burst algorithm is faster in practice up to extreme precisions;
practical variants of the AGM logarithm go back to Sasaki and Kanada \cite{SasakiKanada1982}
(see also \cite{BorweinBorwein1987}).
The monograph of Brent and Zimmermann \cite[Chapter~4]{BZ2010} is the standard reference
for all of these techniques.
Arndt's book \cite{Arndt2011} is a second general source, in particular for Newton-type iterations of high order for inverse functions
and for the simultaneous computation of the logarithms of small primes by Machin-like formulas.

\subsubsection*{Medium precision}
Below a few thousand digits, the asymptotically fast methods lose to
a direct evaluation of the Taylor series after an \emph{argument reduction} which makes the argument small.
Reducing $x$ to $x/2^r$ and squaring the result $r$ times, with $r \approx n^{1/3}$,
and evaluating the series with $\Oh(\sqrt{N})$ full multiplications for $N$ terms
by the baby-step giant-step scheme of Paterson and Stockmeyer \cite{PatersonStockmeyer1973},
introduced for elementary functions by Smith \cite{Smith1989} and usually called \emph{rectangular splitting},
gives a cost of $\Oh(n^{1/3} \M(n))$ \cite{BZ2010}.
This is essentially the algorithm used by MPFR \cite{MPFR2007} at moderate precision.
MPFR, which guarantees correct rounding at any precision and is the de facto reference
implementation, switches to binary splitting at high precision and uses the AGM for the logarithm
and for $\pi$.

\subsubsection*{Tables}
When the precision is fixed, or when many function values are needed at the same precision,
argument reduction can instead use precomputed tables.
For machine precision this is classical \cite{Tang1989,Muller2016};
correctly rounded functions for the IEEE~754 formats \cite{Ziv1991,LefevreMuller2001,COREMATH2022} and for
double-double and quad-double arithmetic \cite{QD2001} are built this way.
Shift-and-add algorithms of CORDIC and BKM type \cite{Volder1959,Walther1971,BKM1994},
designed for hardware, reduce the argument one bit at a time against a table of
$\log(1 + 2^{-i})$ or $\atan(2^{-i})$.
At multiple precision, the author's earlier implementation \cite{Johansson2015elementary}
used one or two table lookups consuming 8 to 14 bits in total, followed by rectangular splitting
directly on GMP's \code{mpn} layer \cite{GMP}; with about 237~KiB of static tables for precisions up to 4608 bits,
it was 3 to 30 times faster than MPFR at the time.
Sch\"onhage observed that a table of size two suffices in principle \cite{Schonhage2006}:
since $\log 2$ and $\log 3$ are linearly independent over $\Q$,
integer combinations $c \log 2 + d \log 3$ approximate any real number.
The generalisation to combinations of the logarithms of several primes,
found with the help of lattice reduction, and to the arguments of Gaussian primes
for the trigonometric functions \cite{Johansson2022multiprime}, makes a deep reduction possible with a table that is cheap to compute even at
a million digits.
Finally, van der Hoeven and the author \cite{HoevenJohansson2024} compared
bitwise tables, $m$-bit tables and multi-prime reduction for $\exp$
in a common cost model and in a prototype, and pointed out several possible improvements
which were not implemented at the time: a redundant SIMD number representation
that lets many table entries be added without carry propagation,
code specialised for each number of words at low precision,
and the reuse of FFT transforms in the binary splitting recursion.

\subsection{Contributions}

The implementation described here covers
$\exp$, $\log$, $\sin$, $\cos$, $\tan$, $\atan$, the functions of $\pi x$,
and the hyperbolic, inverse and reciprocal functions and powers derived from them.
Its main features are the following.

\begin{itemize}
\item \emph{One kernel layer for all types.}
All functions are evaluated by kernels on fixed-point numbers in $[0,1)$ in limb radix,
which return an explicit error bound counted in units in the last place (\cref{sec:overview}).
Thin wrappers turn a kernel result into a ball (\code{arb}, \code{acb}),
into a correctly rounded floating-point number by Ziv's strategy (\code{arf}, \code{acf}),
into a fixed-precision number (\code{nfloat}) or into a correctly rounded decimal number (\cref{sec:wrappers}).

\item \emph{Five argument reduction strategies}, selected by the number $n$ of 64-bit limbs:
table-driven evaluation entirely in registers for $n \le 3$;
\emph{dense tables} of seven-bit reduction steps with exact single-limb multipliers
for $4 \le n \le 32$ (\cref{sec:tables});
bitwise reduction for $33 \le n \le 600$, with signed digits chosen on a 64-bit model of the remainder
and the full-precision arithmetic carried out without carry propagation on SIMD lanes (\cref{sec:bitwise});
multi-prime reduction for $601 \le n \le 65536$ (\cref{sec:multiprime});
and table-free evaluation beyond (\cref{sec:highprec}).

\item \emph{Series evaluation} by rectangular splitting with tapered precision,
for which we prove an error bound of a few units in the last place (\cref{sec:series}),
and at high precision by the bit-burst algorithm, organised as a hybrid in which
one or more binary splitting steps are followed by a series,
with FFT transforms shared between the products of each merge and precomputed for the power table (\cref{sec:highprec}).

\item \emph{Inverse functions} by table-based reduction at low precision
and by a single Newton-type step of high order at high precision,
at a cost $5$ to $25\%$ above that of the forward function (\cref{sec:inverse});
and an implementation of the AGM with a series acceleration of its last iterations,
which we compare with the other methods (\cref{sec:agm}).
We also describe an AGM-type iteration for the arctangent that stays in real arithmetic, through the complete elliptic integral of the third kind,
which we have not found in the literature, and show by operation counts and measurements why neither it nor the complex AGM is competitive (\cref{sec:agm-atan}).

\item \emph{Roots of unity}: $\cos(\pi R/Q)$ and $\sin(\pi R/Q)$ are computed as algebraic numbers by an iteration of arbitrary order built on Chebyshev polynomials,
which needs no division, no square root and no minimal polynomial, and costs $\Oh(\M(n) \log Q)$ (\cref{sec:unitroots}).

\item \emph{Generated and specialised code}:
the kernels for $4$ to $10$ limbs are straight-line programs
emitted and tuned by a script, and the series for the most common reduced sizes are generated as well (\cref{sec:codegen}).

\item \emph{Constants} $\pi$, $\log 2$, the logarithms of small primes and the
arguments of small Gaussian primes, computed by binary splitting of
Ramanujan-type series and Machin-like formulas and kept as exact floors in a shared cache (\cref{sec:constants}).

\item A separate set of kernels on \emph{floating-point expansions} of one to four doubles
(the \code{dfloat} module), with statically proved error bounds and vectorised versions (\cref{sec:dfloat}).
\end{itemize}

\subsubsection*{Relation to earlier work}
With respect to \cite{Johansson2015elementary}, the new code replaces the
one- or two-level tables of $\exp(i/2^r)$-type values, whose use costs one or two
full multiplications, by multi-level tables with exactly representable factors,
whose use costs only multiplications by single limbs;
it replaces the uniform rectangular splitting by a tapered one;
it removes the limit of 4608 bits on the table-based code by adding the bitwise kernels;
and it adds dedicated code for one to three limbs, where the old code spent most of
its time in overhead.
With respect to \cite{Johansson2022multiprime}, the multi-prime reduction is retained
in a fixed-point form with a rigorous a~priori error bound,
its constants are computed with faster series \cite{Zuniga2025a,Zuniga2025b},
the product of prime powers is formed by simultaneous exponentiation instead of the binary splitting proposed in \cite{HoevenJohansson2024},
and its range of use is now delimited from below by the bitwise kernels and from above
by table-free evaluation.
With respect to \cite{HoevenJohansson2024}, we implement
the SIMD reduction with a redundant representation, the per-size specialised code and
some of the cached transforms that were proposed there; we extend the table-based methods
from $\exp$ to the logarithm, the arctangent and the trigonometric functions,
for which the reconstruction step requires new ideas
(a double-angle reconstruction without square roots for the dense tables,
and a half-angle reconstruction for the bitwise reduction);
and we add signed digits, which that paper did not study.

\subsubsection*{Results}
\Cref{sec:bench} reports measurements on a recent x86-64 server processor, with GMP and FLINT built for that processor. The main results, for repeated calls, are as follows.
\begin{itemize}
\item The ball functions are faster than in FLINT~3.6 at all 325 combinations of function and precision that we measured, from $32$ to $2.8 \cdot 10^7$ bits: by a factor $1.2$ to $6.3$, with a median of $2.8$ up to $38400$ bits and $1.9$ beyond.
\item They are $2$ to $56$ times faster than MPFR~4.2.1, with a median of about $25$ up to $192$ bits, $8$ up to $38400$ bits and $6$ beyond. At $64$ bits an exponential takes $31$~ns, against $170$~ns with FLINT~3.6 and $1.0$~\textmu{}s with MPFR.
\item The correctly rounded floating-point functions cost the same as the ball functions.
\item From $6$ to $270$ limbs, an exponential costs only $4$ to $8$ multiplications at the same precision.
\item The vectorised \code{dfloat} functions are $1.2$ to $18$ times faster per element than the multi-limb functions at the same precision.
\end{itemize}
At higher precision, the switches between kernels are placed by the cost of the precomputed tables and not by crossovers of warm timings (\cref{sec:bench-first}).
The timings are accurate to about fifteen per cent (\cref{sec:bench-noise}).

\subsection{Organisation}

\Cref{sec:prelim} collects the arithmetic primitives: multiplication and its truncated variants,
FFT multiplication and the reuse of transforms, Newton iteration for division and square roots,
and the ball arithmetic of \code{mp_real}.
\Cref{sec:overview} describes the architecture: reduction to the unit interval, the kernels and their
error contract.
\Cref{sec:series,sec:tables,sec:bitwise,sec:multiprime,sec:highprec,sec:inverse}
present the kernels in order of increasing precision, \cref{sec:agm} the arithmetic-geometric mean, \cref{sec:constants} the constants, \cref{sec:unitroots} the roots of unity,
\cref{sec:wrappers} the wrappers and their guarantees, \cref{sec:dfloat} the \code{dfloat} kernels,
and \cref{sec:bench} the benchmarks.

Throughout, the algorithms are stated in terms of symbolic parameters.
Where it helps to know the values that the implementation uses, we give them in the text; the complete set of thresholds and tuning parameters is collected in \cref{app:params}.
They are for 64-bit limbs on x86-64, were determined by measurement, and do not affect correctness.
Statements about the code refer to the FLINT source tree at the commit named on the title page.

\subsection{Acknowledgements and AI use}

This project was started in 2024 with prototype code for the exponential function
written for the author's paper~\cite{HoevenJohansson2024}.
The work to turn this prototype code into a production-quality
implementation and to generalise it to all the elementary functions
was significantly accelerated in 2026 with AI assistance.
Claude Opus and Fable were used to work out the details of several steps
and to write the majority of the final code.
The paper was also AI-drafted; it has been reviewed and edited by the author.
The author thanks Drew Sutherland for the extremely generous
donation of a Claude subscription which enabled this work.

\space 
\section{Preliminaries: arithmetic primitives}\label{sec:prelim}

This section fixes notation and reviews the building blocks on which the
elementary functions rest. Nothing here is specific to elementary functions,
and most of it is standard \cite{BZ2010}; we include what is needed to make the later cost
and error statements precise.

We write $\bits$ for the number of bits in a limb and $B = 2^{\bits}$ for the limb radix;
in all numerical statements $\bits = 64$.
A precision denoted $n$ is a number of limbs and a precision denoted $p$ a number of bits.
Logarithms without a base are natural.

\subsection{Fixed-point numbers}

A \emph{fixed-point number} $(x, n)$ is an array of $n$ limbs $x_0, \ldots, x_{n-1}$,
each in $[0, B)$, representing the real number
\[
  x = \sum_{i=0}^{n-1} x_i B^{i-n} \in [0, 1).
\]
Its \emph{unit in the last place} is $\ulp = B^{-n}$.
Values in $[0, B)$ or $[0,B^2)$ are represented with one or two additional
\emph{integral limbs} above the $n$ fraction limbs.
We systematically identify the array with the real number it represents,
and we call an integer multiple of $B^{-n}$ in $[0,1)$ an \emph{$n$-limb fraction}.
If $c \ge 0$ is a real constant, its $n$-limb \emph{floor} is $\floor{c B^n} B^{-n}$;
floors at different precisions are consistent in the sense that
the $n$-limb floor consists of the leading limbs of the $N$-limb floor for every $N \ge n$
(\cref{lem:nest}).

Fixed-point numbers carry neither a sign nor an exponent.
A signed quantity is held either as a magnitude with a separately known sign
or in two's complement; which one is used is a local decision in each algorithm.

\subsection{Multiplication}\label{sec:mul}

Let $\M(n)$ denote the cost of multiplying two $n$-limb integers (we use the same letter
for bit sizes when only orders of growth matter).
In practice $\M$ is realised by a sequence of algorithms: the schoolbook method with
$n^2$ limb products, Karatsuba's method and its Toom--Cook generalisations with $\Oh(n^{1.585})$
down to $\Oh(n^{1.2})$ operations, and FFT methods with $\Oh(n \log n)$ operations in the range of practical interest
\cite{SchonhageStrassen1971,HarveyHoeven2021}.
Squaring costs between one half (schoolbook) and two thirds (FFT) of a general product.

In FLINT, multiplication uses unrolled assembly basecases up to $16 \times 8$ limbs \cite{AhlbackJohansson2025},
Karatsuba's method and GMP's Toom--Cook functions \cite{GMP} in the middle range, and from about 500 limbs a small-prime FFT.
The latter computes the product modulo two or more primes below $2^{50}$ by number-theoretic transforms
whose butterflies are evaluated in double-precision floating-point arithmetic with vectorised fused multiply-adds (compare \cite{Harvey2014,HLQ2016}),
and recovers the result by the Chinese remainder theorem.
According to the measurements reported in the FLINT documentation, it is $1.5$ to $2.6$ times faster than GMP's multiplication between 800 and 50000 limbs.

\subsection{Short products}\label{sec:short}

A fixed-point product of two $n$-limb fractions is a $2n$-limb fraction of which
only the top $n$ limbs are wanted.
Computing only the partial products that contribute to these limbs saves up to half of the work
of the schoolbook method.

\begin{lemma}[High product]\label{lem:mulhigh}
Let $u = \sum_{i<n} u_i B^i$ and $v = \sum_{j<n} v_j B^j$ with $n \ge 2$, and let
\[
   H = \sum_{i+j \ge n-1} u_i v_j B^{i+j} + B^{n-1} \sum_{i+j = n-2} \floor{u_i v_j / B}.
\]
Then $uv - (2n-3) B^{n-1} < H \le uv$.
\end{lemma}

\begin{proof}
All terms of $H$ are nonnegative parts of terms of $uv$, so $H \le uv$.
The omitted part consists of $(u_i v_j \bmod B) B^{n-2}$ for the $n-1$ pairs with $i + j = n-2$,
together less than $(n-1) B^{n-1}$, and of the diagonals $d = i + j \le n-3$,
which contribute at most $\sum_{d \le n-3} (d+1)(B-1)^2 B^d < (n-2) B^{n-1}$.
\end{proof}

Thus $\floor{H / B^n}$, the high product of the two fractions, is at most the exact product and
falls short of it by less than $1 + (2n-3)/B$ ulps; for all sizes of practical interest
this is ``one ulp and a tiny bit''. The same statement holds for squares.
More generally, a \emph{middle product} computes a window of limbs $[\ell, h)$ of a product,
omitting the diagonals below $\ell$; if the operands have $m$ and $n$ limbs, the computed window is
at most the true one and too small by less than $\min(m, n, \ell) B$ units of its lowest limb,
by the same argument.
Above the schoolbook range, a high product is computed by Mulders' recursive scheme \cite{Mulders2000,HarveyZimmermann2011},
and in the FFT range by a product in which only the needed part of the result is reconstructed.
The balanced middle product of a $(2n-1)$-limb and an $n$-limb operand, which is what one step of
Newton's method needs, is the transpose of a full $n \times n$ product and can be computed at the same cost
\cite{HQZ2004,Harvey2012,BLS2003}.

\subsection{Reuse of transforms}\label{sec:fftreuse}

In the FFT range it is useful to look inside a multiplication.
A product $ab$ computed with a small-prime FFT consists, for each prime, of two forward transforms,
a pointwise product, and one inverse transform, followed by a reconstruction.
Let $T$ denote the cost of one transform of the length of the product; the remaining steps are cheaper,
so that $\M \approx 3T$.
The following savings are then available \cite{Bernstein2008,Hoeven2010}.

\begin{itemize}
\item \emph{Squaring}: one forward transform is saved, $2T$ instead of $3T$.
\item \emph{Shared operand}: two products $ax$ and $bx$ need the transform of $x$ only once,
$5T$ instead of $6T$.
\item \emph{Precomputed operand}: if the transform of $x$ is kept, each further product $xy$ costs $2T$.
\item \emph{Complex products}: $(a + bi)(c + di)$ needs four forward transforms,
two pointwise combinations $\hat a \hat c - \hat b \hat d$ and $\hat a \hat d + \hat b \hat c$, and two inverse transforms,
$6T$ instead of the $12T$ of four real products or the $9T$ of three products by Karatsuba's trick.
\end{itemize}

In practice, inverse transforms are more expensive than forward transforms
due to CRT costs; together with memory access overheads, this typically renders speedups due to transform
reuse somewhat smaller than predicted by theory.

A further classical saving, adding two products in transform space before a single inverse transform,
requires the products to be aligned to the same chunk boundaries;
in our applications this turns out to cost more than it saves (\cref{sec:bsplit-fft}).

FLINT's small-prime FFT provides both the product with a shared operand and the product by an operand whose transform has been stored;
the latter saves about $30\%$ of a two-prime product. Products of Gaussian integers,
used in the computation of trigonometric functions, share their transforms in the same way.

\subsection{Division and square roots}\label{sec:newton}

Division and square roots are reduced to multiplication by Newton's method.
For $a \in [1/B, 1)$, if $x = (1-\eps)/a$ then $x' = x + x(1 - ax)$ satisfies $x' = (1 - \eps^2)/a$,
so each step doubles the number of correct limbs; since $1 - ax$ is known to be small,
the product $ax$ is a middle product.
A step of third order, $x' = x(1 - e + e^2)$ with $e = ax - 1$, triples the accuracy for two middle products of
unequal sizes and is sometimes preferable.
Karp and Markstein \cite{KarpMarkstein1997} observed that for a quotient $b/a$ the last step can be
merged with the multiplication by $b$: with $x = (1 - \eps)/a$ at half precision, $y = bx$ and $q = y + x(b - ay)$
give $q = (b/a)(1 - \eps^2)$.
For the reciprocal square root, $y' = y + y(1 - ay^2)/2$ converges quadratically, a third-order
variant adds the term $\tfrac{3}{8} y (1 - a y^2)^2$, and the Karp--Markstein step
$s + y(a - s^2)/2$ with $s = ay$ produces $\sqrt{a}$.
A reciprocal then costs about $1.5\,\M(n)$ to $2\,\M(n)$, a quotient or a square root a little more,
with constants that depend on the multiplication regime \cite[Section~3.5]{BZ2010}.

In the implementation these iterations work on fixed-point numbers with middle products, and for $a \in [1/B, 1)$ they return $n$ fraction limbs
with an absolute error of at most $4 B^{-n} / a$ (respectively $4 B^{-n}/\sqrt{a}$): the error is bounded relative to the result, not in ulps.
The same routines now also serve integer division and integer square roots in FLINT at large sizes.

\subsection{Balls with limb-granular radii}\label{sec:balls}

Above the fixed-point layer, most of the high-precision algorithms are written in a
ball arithmetic designed to have negligible overhead.
In FLINT's general-purpose ball type \code{arb} \cite{Johansson2017arb},
the midpoint is a floating-point number with an arbitrary-size exponent and
the radius an independent floating-point number with a 30-bit mantissa.
The limb balls of \code{mp_real} tie the radius to the midpoint instead.

\begin{definition}\label{def:ball}
A \emph{limb ball} with mantissa $D = \sum_{i<s} d_i B^i$, $d_{s-1} \ne 0$, sign $\sigma$,
exponent $e \in \Z$ and error count $c \in [0, B)$ represents the interval
\[
   \bigl[ (-1)^\sigma D B^{e-s} - c B^{e-s},\; (-1)^\sigma D B^{e-s} + c B^{e-s} \bigr].
\]
The quantity $B^{e-s}$ is the \emph{ulp} of the ball. A ball with $c = 0$ is \emph{exact}
and is stored with $d_0 \ne 0$.
\end{definition}

The mantissa length $s$ thus plays the role of the precision:
when an operation produces an error bound exceeding $B - 1$ ulps,
low limbs of the mantissa are dropped (and the dropped part is added to the bound) until the count fits in a word;
when the bound is smaller than one ulp, zero limbs are appended.
Consequently an inexact ball has at most about one limb of noise, and, since $D \ge B^{s-1}$,
its relative radius is below $c B^{1-s}$.
Three properties make this representation efficient for our purposes.
First, exact values stay exact and short, so the integer arithmetic of binary splitting can be written
in ball arithmetic and becomes floating-point arithmetic automatically when the numbers outgrow the working precision.
Second, an in-place sum $x \gets x \pm y$ in which $y$ lies below the top of $x$ costs time proportional to the length of $y$,
which is what a multiply-accumulate loop needs.
Third, products are computed with input operands truncated to the working precision plus two limbs,
with the truncations and the propagated radii
$\abs{a} \rho_b + \abs{b} \rho_a + \rho_a \rho_b$ counted in ulps of the result.

At a working precision of $n+1$ limbs (one guard limb, because the top limb of a mantissa may be as small as 1),
addition, multiplication, division and square root return a relative radius of at most $4B^{-n}$ for exact operands.
Divisors and arguments of square roots must have a relative radius below $2^{-30}$; wider balls carry no accurate limb and are treated as errors.

The fixed-point kernels and the ball arithmetic are used together:
an inner loop (a series, a table reduction) is written in fixed point with an error analysis done on paper,
whereas the glue around it (a division by a computed quantity, a subtraction with cancellation, a Newton correction)
is written with balls, so that the bound is computed at run time and no analysis is needed.
The kernels' interface, described next, is the same in both cases.
\space 
\section{Architecture}\label{sec:overview}

Every evaluation of an elementary function proceeds in three stages, which are separated by narrow interfaces.

\begin{enumerate}
\item \emph{Reduction to the unit interval.}
The argument, a floating-point number $x = \pm m 2^e$, is transformed into a fixed-point number $v \in [0,1)$,
using an exact or nearly exact symmetry of the function
(\cref{sec:unit}).
\item \emph{A kernel} computes $f(v)$ for $v \in [0,1)$ at $n$ limbs, together with a bound for its error.
Kernels differ in how they reduce $v$ further to a remainder $t < 2^{-r}$
(tables of various kinds, combinations of logarithms of primes, or repeated halving),
and they finish by evaluating a Taylor series at $t$ and undoing the reduction (\cref{sec:contract,sec:tiers}).
\item \emph{A wrapper} converts the fixed-point result into the number type of the caller
(a ball, a correctly rounded floating-point number, \ldots) and accounts for an inexact input (\cref{sec:wrappers}).
\end{enumerate}

The second stage is where the time is spent.
The first and third stages are cheap but delicate, since they must preserve
relative accuracy near the zeros of each function and handle arguments of all magnitudes.

\subsection{Reduction to the unit interval}\label{sec:unit}

Let $x$ be the argument, an exact dyadic number.

\subsubsection*{Exponential}
For $\abs{x} \ge \log 2$ we write $\abs{x} = q \log 2 + t$ with an integer $q$ and $t \in [0, \log 2)$,
so that $e^{\abs{x}} = 2^q e^t$.
For negative $x$ we use instead $\abs{x} = (q+1) \log 2 - t'$ with $t' = \log 2 - t \in (0, \log 2]$,
so that $e^{x} = 2^{-(q+1)} e^{t'}$ and no reciprocal is needed.
The quotient is obtained from the leading two limbs of $\abs{x}$ and two limbs of $1/\log 2$,
which gives $q$ or $q - 1$; the remainder is computed by one multiply-subtract pass with
a floor $L \le \log 2$ of $\log 2$ at $N = n+1$ fraction limbs, followed by at most one correction.

\begin{proposition}\label{prop:expreduce}
Let $L$ be the $N$-limb floor of $\log 2$, let $x \ge 0$ and $q \ge 0$ be such that $\hat t = x - qL \in [0,1)$,
and let $t = x - q \log 2$. Then $\hat t - q B^{-N} < t \le \hat t$, and
\[
   e^{\hat t} \bigl( 1 - q B^{-N} \bigr) < e^{t} \le e^{\hat t}.
\]
\end{proposition}

\begin{proof}
$\hat t - t = q(\log 2 - L) \in [0, q B^{-N})$, and $e^{-\delta} > 1 - \delta$ for $\delta > 0$.
\end{proof}

Since the binary exponent of the result is about $q$, a quotient that fits in a word, $q < 2^{60}$ say,
contributes less than $2^{60} B^{-(n+1)} = B^{-n}/16$ to the relative error. Larger quotients
are handled by a variant with a multiprecision $q$, at the cost of a longer value of $\log 2$.

\subsubsection*{Logarithm}
For $x = 2^E u$ with $u \in [1/2, 1)$ we use
$\log x = (E - 1) \log 2 + \logp(2u - 1)$ when the kernel computes $\logp$ on $[0,1)$, and
$\log x = E \log 2 - (-\log u)$ when it computes $-\log$ on $[1/2, 1)$.
Both forms lose up to $z + 1$ bits to cancellation when $\abs{x - 1} < 2^{-z}$,
which is compensated by raising the working precision by as many bits. For large $z$ the kernel is bypassed:
with $s = \abs{x - 1}$, $\log(1 \pm s) = \pm 2 \atanh(s/(2 \pm s))$, and the $\atanh$ series
of \cref{sec:series} applies directly to the small argument.

\subsubsection*{Sine, cosine and tangent}
For $\abs{x} \ge 1$, let $q = \floor{2\abs{x}/\pi}$ (computed from a floor of $2/\pi$, and corrected so that the remainder is nonnegative)
and $t = \abs{x} - q \pi/2 \in [0, \pi/2)$. If $t > \pi/4$ the argument is folded to $v = \pi/2 - t$.
The values $\sin \abs{x}$ and $\cos \abs{x}$ are $\pm\sin v$ and $\pm\cos v$,
permuted according to $q \bmod 4$ and the fold, and $\tan \abs{x}$ is $\pm \tan v$ or $\mp 1/\tan v$.
The error of this reduction is that of \cref{prop:expreduce} with $\pi/2$ in place of $\log 2$.
The reduction is \emph{absolute}: if $x$ is close to a nonzero multiple of $\pi/2$, then $v$ is small and its leading bits
have cancelled. Where relative accuracy is required (always for the tangent, and for the sine and cosine in the floating-point
wrappers), the reduction is repeated with as many additional bits as were lost.
This terminates, and the number of extra bits can be bounded a priori:
an exact dyadic $x \ne 0$ is not a multiple of $\pi/2$, and since the irrationality measure of $\pi$ is at most
$7.10321$ \cite{ZeilbergerZudilin2020}, a dyadic number $x = a/2^j$ whose numerator and denominator have at most $b$ bits
satisfies $\abs{x - k\pi/2} > 2^{-7.2b}$ for every integer $k$ once $b$ is sufficiently large
(the rational number $2x/k$ approximating $\pi$ has a denominator of about the size of $a$).

\subsubsection*{Functions of $\pi x$}
For $\sin(\pi x)$, $\cos(\pi x)$ and $\tan(\pi x)$ the reduction is exact: the bits of $\abs{x}$ around the binary point give
$\abs{x} = a/2 + s t \pmod 2$ with $a \in \{0,1,2,3\}$, $s = \pm 1$ and $t \in [0, 1/4]$, and the kernel is applied to
$v = \pi t$ computed with as many extra bits as $t$ has leading zeros.
These functions therefore retain full relative accuracy near all of their zeros and poles, for arguments of any size.

\subsubsection*{Arctangent}
For $\abs{x} > 1$, $\atan \abs{x} = \pi/2 - \atan(1/\abs{x})$; for $1 < \abs{x} < 2$ the ball function prefers
$\pi/4 + \atan((\abs{x}-1)/(\abs{x}+1))$, which avoids the reciprocal of a number close to one.

\subsubsection*{Other functions}
The hyperbolic functions are formed from $E = e^{\abs{x}}$ and one approximate reciprocal,
with the working precision raised by the number of bits that cancel in $E - 1/E$ when $\abs{x} < 1$.
The inverse trigonometric and hyperbolic functions are compositions without cancellation, for instance
\[
   \asin x = \atan\frac{x}{\sqrt{(1-x)(1+x)}}, \qquad
   \acosh x = \logp\bigl(d + \sqrt{d(x+1)}\bigr), \quad d = x - 1,
\]
with $1 \pm x$ and $d$ formed exactly, and a power $x^y = \exp(y \log \abs{x})$ computes the logarithm to as many extra bits as
the magnitude of the exponent requires.

\subsubsection*{Entry points and magnitude limits}
We call \emph{entry points} the functions that perform these reductions and call a kernel: they take a mantissa and an exponent
and return a fixed-point result with an error count and a binary exponent (\cref{sec:wrappers}).
The repetition of the trigonometric reduction is capped at $8b + 1024$ extra bits for a $b$-bit argument.
Since the cost of the reductions grows with the exponent of $x$, the wrappers limit the magnitude of the argument
to $\abs{x} \le 2^{\max(128,\, 2p)}$ for the exponential and hyperbolic functions and
$\abs{x} \le 2^{\max(65536,\, 4p)}$ for the trigonometric functions at precision $p$;
beyond these limits balls return a trivial enclosure such as $[0 \pm 1]$ and floating-point functions return NaN.

\subsection{The kernel contract}\label{sec:contract}

A kernel for a function $f$ takes an $n$-limb fraction $v$ and writes an approximation $y$
with $n$ fraction limbs (and one integral limb when $f(v)$ may reach 1) together with a nonnegative integer $E$ such that
\begin{equation}\label{eq:contract}
   \abs{y - f(v)} \le E \cdot B^{-n}.
\end{equation}
Here $v$ denotes the exact value of the input array, so that the kernel has no knowledge of how $v$ was obtained;
a caller whose $v$ is itself an approximation adds the propagated error through a bound for $f'$.
Some bounds are one-sided ($y \le f(v)$, say), which the wrappers exploit when rounding.
The kernels are
$\exp$, $\logp$ (or $-\log$ on $[1/2,1)$), $\atan$, the pair $(\sin, \cos)$ and $\tan$.

A kernel does not attempt to make $E$ small by computing with extra precision internally:
it works at $n$ limbs throughout, and $E$ may be as large as a few thousand.
The reason is that the caller pads the precision anyway.
A caller that wants $p$ correct bits and knows that $E < 2^g$ requests $n = \ceil{(p + g)/\bits}$ limbs;
since $p + g$ is rounded up to a whole number of limbs, a bound of a few thousand ulps
costs, on average, a small fraction of a limb, while an internal guard limb in each kernel would
cost a full limb at every level of a composition.

The wrappers of \cref{sec:wrappers} use $g = 12$ guard bits below 4096 bits and $g = 16$ above for balls and fixed-precision floats,
and $g = 20$ or $g = 24$ for floating-point results with relaxed or correct rounding.

\subsection{Kernels by precision}\label{sec:tiers}

\Cref{tab:tiers} shows which kernel is used at which size.
The boundaries were determined by measurement and reflect the following trade-off.
A deeper reduction (a larger $r$) shortens the Taylor series, which needs about $\bits n / r$ terms up to logarithmic factors,
but costs more work in the reduction and reconstruction and, for table-based kernels, a larger table.
At small sizes a multi-level table with $2^7$ entries per level reaches $r = 63$ with tables of a few hundred kilobytes,
and all multiplications are by single limbs.
Such tables cannot be stored for all precisions, so beyond 32 limbs the table has one entry of $n$ limbs
per \emph{bit} of reduction and is computed at run time; its construction costs about as much as $r$ function evaluations,
which is acceptable up to several hundred limbs.
Beyond that, a table of $13$ to $32$ constants replaces it, at the price of a shallower reduction,
and for a single evaluation at tens of thousands of limbs even those constants are not worth computing.

\begin{table}[t]
\centering
\caption{Kernels by number of limbs $n$ (64-bit machines), with the depth $r$ of the reduction ($t < 2^{-r}$)
and the largest error count $E$ in \eqref{eq:contract} that the kernel may report.
For the logarithm and the arctangent, the kernels from 601 limbs invert the forward functions (\cref{sec:inverse}); in the version described here they keep the multi-prime kernel as the forward function at all larger sizes (see \cref{rem:invfwd}).}
\label{tab:tiers}
\small
\begin{tabularx}{\textwidth}{@{}l>{\raggedright\arraybackslash}p{0.27\textwidth}>{\raggedright\arraybackslash}Xlc@{}}
\toprule
$n$ & Kernel & Reduction & $r$ & $E$ \\
\midrule
1--3 & register tables & 2--4 lookups of 7 (9) bits & 9--27 & 8--64 \\
4--10 & dense tables, straight-line code & 7 bits per level, one-limb multipliers & 20--63 & $(\ast)$ \\
11--32 & dense tables, loops & 9 levels of 7 bits and a top level & 63 & $(\ast)$ \\
33--600 & bitwise & one bit per step, signed digits on SIMD lanes & 64--768 & $(\ast)$ \\
601--65536 & multi-prime ($\exp$, $\sin$, $\cos$, $\tan$) & integer relations among 13 or 32 constants & 75--390 & 3, 4 \\
$> 65536$ & table-free ($\exp$, $\sin$, $\cos$, $\tan$) & argument halving, then bit-burst & 16--32 & 128 \\
$\ge 601$ & Newton--Taylor ($\log$, $\atan$) & one high-order step over the multi-prime kernel & --- & 2 \\
\bottomrule
\end{tabularx}

\medskip
\begin{tabular}{@{}lccccc@{}}
\toprule
 & $\exp$ & $\logp$ & $\sin$, $\cos$ & $\tan$ & $\atan$ \\
\midrule
$(\ast)$ dense and bitwise kernels & $9r + 100$ & $3r + 64$ & $6r + 128$ & $8r + 256$ & $4r + 64$ \\
\bottomrule
\end{tabular}
\end{table}

Independently of $n$, an argument $v$ with many leading zero bits is better served by the series alone:
if $v < 2^{-z}$ with $z$ large, $v$ is already a reduced argument.
The kernels are therefore bypassed when $z$ exceeds a threshold depending on $n$,
which ranges from 32 bits at a few limbs to several hundred bits at 256 limbs (\cref{app:params}).

The remaining sections describe the kernels from the inside out:
first the series for the reduced argument, which all kernels share at low and medium precision (\cref{sec:series}),
then the reductions in order of increasing $n$.
\space 
\section{Taylor series of a reduced argument}\label{sec:series}

After any of the argument reductions, the task is to evaluate
\begin{equation}\label{eq:families}
\begin{aligned}
 e^{t} &= \sum_{k \ge 0} \frac{t^k}{k!}, &
 \frac{\sin t}{t} &= \sum_{k \ge 0} \frac{(-1)^k t^{2k}}{(2k+1)!}, &
 \frac{1 - \cos t}{t^2} &= \sum_{k \ge 0} \frac{(-1)^k t^{2k}}{(2k+2)!}, \\
 &&
 \frac{\atan t}{t} &= \sum_{k \ge 0} \frac{(-1)^k t^{2k}}{2k+1}, &
 \frac{\sinh t}{t} &= \sum_{k \ge 0} \frac{t^{2k}}{(2k+1)!},
\end{aligned}
\end{equation}
or the analogous series for $\cosh t - 1$ and $\atanh t$, at an $n$-limb fraction $t < 2^{-r}$.
We write each series as $P(v) = \sum_{k<N} a_k v^k$ with $v = t$ or $v = t^2$,
and let $s = r$ or $s = 2r$ be the number of leading zero bits of $v$.
The function value is $P$, $tP$ or $vP$.
The cosine is always computed in the form $g = 1 - \cos t$, which keeps the information
about a small $t$ in the leading limbs instead of losing it against the constant $1$.

To obtain $P$ with an absolute error of about $2^{-q}$ it suffices to take the least $N$ with
$a_N 2^{-sN} \le 2^{-q-3}$. Roughly, $N \approx q / (s + \log_2 (N/e))$ for the factorial families and
$N \approx q/s$ for $\atan$ and $\atanh$.
When the result is $tP$ or $vP$, the final multiplication by $t < 2^{-r}$ or $v < 2^{-2r}$ scales the error of $P$ down,
so that $P$ is only needed to $q = \bits n - h$ bits with $h = r - 8$ or $h = 2r - 8$ respectively
(eight bits of the damping are kept in reserve), and $h = 0$ for the exponential.

\subsection{Rectangular splitting}

Horner's rule needs $N$ multiplications of full-precision numbers.
\emph{Rectangular splitting} \cite{PatersonStockmeyer1973,Smith1989} exploits the fact that the coefficients $a_k$ are, up to
a common denominator, small integers. Choose a block size $m$ and write
\begin{equation}\label{eq:rs}
   P(v) = S_0, \qquad S_b = \sum_{i=0}^{m-1} a_{mb+i}\, v^i + v^m S_{b+1}, \qquad S_{\ceil{N/m}} = 0.
\end{equation}
The powers $v^2, \ldots, v^m$ are computed once, by $m - 1$ multiplications (half of them squarings).
Each inner sum is then a linear combination of these powers with single-limb coefficients,
costing $\Oh(n)$ limb operations per term, and each block costs one further full multiplication by $v^m$.
With $m \approx \sqrt{N}$ this takes about $2\sqrt{N}$ full multiplications and $\Oh(Nn)$ limb operations.

\subsubsection*{Integer coefficient chains}
The coefficients are rational, and division is expensive. Since consecutive coefficients have
simple ratios, they can be generated as integers over a running denominator.
For the factorial families, $a_{k-1} = F(k)\, a_k$ with $F(k) = k$ for $\exp$,
$2k(2k+1)$ for $\sin$ and $\sinh$, and $(2k+1)(2k+2)$ for the cosines.
The sum is accumulated downwards from $k = N-1$ in \emph{runs}.
Within a run that started at index $K$, we have $a_k = a_K c_k$ with the integer $c_k = F(K) F(K-1) \cdots F(k+1)$,
and the accumulator holds the partial sum divided by $a_K$, to which the term $c_k v^k$ is added;
passing from $k$ to $k-1$ multiplies the current coefficient by the small integer $F(k)$.
When the coefficient would no longer fit in a limb, the run is closed:
dividing the accumulator by $d = c_{K'}$, where $K'$ is the first index of the next run, expresses the partial sum relative to
$a_{K'}$ (one division of a multi-limb number by a single limb), and the chain restarts with coefficient~1.
For $a_k = 1/(2k+1)$ there is no such recurrence; instead the odd numbers are grouped greedily
into runs whose product $D$ fits in a limb, the terms of a run use the integer numerators $D/(2k+1)$,
and moving from one run to the next rescales $U$ by $D'/D$ (one multiplication and one division by single limbs).
This device was already used in \cite{Johansson2015elementary}.

\subsection{Tapering}\label{sec:taper}

In \eqref{eq:rs}, block $b$ ends up multiplied by $v^{mb} < 2^{-smb}$.
Its value is therefore needed only to an absolute precision of $2^{-(q - smb)}$:
block $b$ can be computed in a \emph{window} consisting of the top
\begin{equation}\label{eq:window}
   L_b = \min\bigl(n,\ \ceil{(q + g - smb)/\bits}\bigr)
\end{equation}
fraction limbs, where $g$ is a small number of guard bits.
All operations in block $b$ (the scalar multiply-adds, the divisions, and the multiplication of $S_{b+1}$ by $v^m$)
involve only $L_b$ limbs, and the windows shrink linearly to zero as $b$ grows.
This is the multiple-precision analogue of evaluating a polynomial with a floating-point format whose precision
decreases with the degree of the term; we call it \emph{tapering}.
\Cref{alg:rs} gives the resulting procedure.

\begin{algorithm}[t]
\caption{Tapered rectangular splitting}\label{alg:rs}
\begin{algorithmic}[1]
\Require An $n$-limb fraction $v < 2^{-s}$; coefficients $a_k = c_k / d_k$ generated by integer chains; number of terms $N$; block size $m$; guard bits $g$.
\Ensure An approximation of $P = \sum_{k<N} a_k v^k$.
\State Compute $v^2, \ldots, v^m$ by high products (squarings for even exponents).
\State $U \gets 0$ \Comment{accumulator: $L_b$ fraction limbs and one integral limb}
\For{$b = \ceil{N/m} - 1$ \textbf{down to} $0$}
   \State $U \gets $ the top $L_b$ limbs of $v^m \cdot U$ \Comment{high product in the window \eqref{eq:window}; $U$ has only $L_{b+1}$ limbs}
   \For{$i = \min(m, N - mb) - 1$ \textbf{down to} $0$}
      \State $k \gets mb + i$
      \If{the denominator changes at term $k$}
         \State rescale $U$ (one division of $U$ by a single limb, possibly after a multiplication by one)
      \EndIf
      \State $U \gets U + c_k \cdot v^i$ restricted to the window \Comment{a multiply-add by a single limb; $v^0 = 1$}
   \EndFor
\EndFor
\State \Return $U$ divided by the final denominator
\end{algorithmic}
\end{algorithm}

\begin{proposition}\label{prop:rscost}
Assume that an $\ell \times \ell$ limb product costs $\ell^\alpha$ for some $1 < \alpha \le 2$, and neglect operations of linear cost.
Then \cref{alg:rs} costs about
\[
   \Bigl( m + \frac{N}{(\alpha + 1)\, m} \Bigr) \M(n)
\]
which is minimised for $m = \sqrt{N/(\alpha+1)}$, where it equals $2\sqrt{N/(\alpha+1)}\, \M(n)$.
\end{proposition}

\begin{proof}
The powers cost at most $m\,\M(n)$. The product in line~4 for block $b$ involves two operands of which only $L_b$ limbs are significant
(the low limbs of $v^m$ cannot influence the window), and $L_b/n \approx 1 - bm/N'$ where $N' = (q+g)/s \approx N$.
Summing $(1 - bm/N)^\alpha$ over $0 \le b < N/m$ gives $(N/m) \int_0^1 (1-u)^\alpha\,du = N / ((\alpha+1) m)$.
\end{proof}

For schoolbook multiplication ($\alpha = 2$) the cost is $2\sqrt{N/3}\,\M(n) \approx 1.15 \sqrt{N}\,\M(n)$,
against $2\sqrt{N}\,\M(n)$ without tapering: a saving of $42\%$.
A tapered version of Horner's rule costs $N/(\alpha+1)$ products by the same computation;
it is preferable only when $N$ is very small.

The price of tapering is in the error analysis: truncations now happen in every block.

\begin{theorem}\label{thm:rs}
Let $t < 2^{-r}$ with $r \ge 8$ be an $n$-limb fraction, and let \cref{alg:rs} be run with $g = \ceil{\log_2 (N+1)} + 3$ guard bits,
with $m$ even, and with all products computed as high products in the sense of \cref{lem:mulhigh}.
Then, including the final multiplication by $t$ or $t^2$ where applicable,
the computed values of $e^t$, of $1 - \cos t$ and $\cosh t - 1$, and of $\sin t$, $\sinh t$, $\atan t$ and $\atanh t$
differ from the exact values by less than $5$, $3.6$ and $3.1$ ulps respectively.
\end{theorem}

\begin{proof}[Proof (outline)]
We measure errors of $P$ in units of $2^{-q}$.
\emph{Blocks $b \ge 1$.} An error $\delta$ committed in the window of block $b$ is an absolute error of at most $\delta \cdot 2^{smb - g} 2^{-q}$
by \eqref{eq:window}, and it reaches $P$ multiplied by $v^{mb} < 2^{-smb}$ and by a factor at most one from the coefficient
chain (an error committed while the running denominator is $d$ is divided by $d$ or by a later, larger denominator).
Every elementary step (a windowed scalar multiply-add, a floor in a division, the high product of line~4)
commits at most three window units, and there are at most $5N$ such steps; with $2^{-g} \le 1/(8(N+1))$ their total is below one unit.
\emph{Block $0$.} The powers $v^i$ carry errors of at most three units from the truncated products (one unit for $v = t^2$ itself, none for $v = t$),
weighted by the coefficients $a_i$: the total is at most $3 \sum_{i \ge 2} 1/i! = 3(e-2) < 2.2$ for $\exp$,
below $0.2$ for the sine and cosine families, whose coefficients decrease factorially from $1/6$ or $1/24$,
and below $1/3 + 3\sum_{i \ge 2} 1/(2i+1) < 4.6$ for $\atan$ and $\atanh$ when $m \le 32$.
The final division contributes one unit, any earlier division at most one more (its error is divided by a subsequent denominator, which exceeds $2^{40}$
except possibly for one run), the last block product at most $2 a_m$, and the truncation of the series $1/8$.
Hence $\abs{\tilde P - P} < 4.6$ units for $\exp$ and $< 7.5$ units for the other families.
\emph{Final product.} For $\exp$ the result is $P$ itself, whence the bound $5$.
Otherwise the error of $P$, at most $7.5 \cdot 2^{-(\bits n - h)}$, is multiplied by $t < 2^{-(h+8)}$ or $v < 2^{-(h+8)}$ and becomes
less than $1/32$ ulp. The final high product contributes $1 + \eps$ ulps with $\eps = 2n/B$, and each of its operands that was truncated to
its significant limbs up to one more: this gives $3 + \eps + 1/32 < 3.1$ for $tP$.
For $vP$, the square $v = t^2$ has its own error of up to three units of its last place, which is multiplied by $P \le 1/2 + 2^{-2r}$,
giving $2 + \eps + 3/2 + 1/32 < 3.6$.
Signs do not affect the argument: in the alternating families the accumulator is kept in two's complement,
and since $m$ is even every block starts with a positive term, so that all quantities entering the block products are nonnegative.
\end{proof}

The complete accounting, including the handling of carries and of the divisions in the alternating case,
is documented with the source code; the bounds are also checked against high-precision reference values in the test suite,
where the largest observed errors are $3.3$, $2.2$ and $2.1$ ulps for $1 - \cos$, $\atan$ and $\sin$.

In the implementation the block size is $m \approx \sqrt{N/1.5}$, rounded to an even number; this is somewhat larger than the optimum of \cref{prop:rscost} because half of the powers are squarings and because
the powers themselves shrink: $v^i$ has $\floor{si/\bits}$ leading zero limbs, which the scalar passes skip.
The sine and $1 - \cos$ are computed together, sharing the powers of $t^2$.
Very short series (up to about a dozen limbs for $\atan$, $\sin$ and $\cos$) use the tapered Horner scheme with stored coefficients,
and for the remainders that occur most often ($t < 2^{-32}$ and $t < 2^{-64}$ at up to a few dozen limbs) the whole series is generated as straight-line code (\cref{sec:codegen}).

\subsection{Variants}\label{sec:seriesvariants}

\subsubsection*{The exponential via the hyperbolic sine}
The series of $\sinh t$ has half as many terms as that of $e^t$ for the same accuracy, and
\[
   e^t = \sinh t + \sqrt{1 + \sinh^2 t}.
\]
When the series is long, the square root costs less than the saved terms \cite[Section~4.4]{BZ2010}.
Similarly, the cosine can be recovered from the sine as $1 - \cos t = 1 - \sqrt{1 - \sin^2 t}$.

\subsubsection*{The tangent}
The tangent is wanted directly in the half-angle reconstruction of \cref{sec:halfangle}.
The coefficients of $\tan t = t + t^3 \sum_k c_k t^{2k}$, $c_k = T_{k+2}/(2k+3)!$ with $T_j$ the tangent numbers,
are not ratios of small integers, but the first ones have small denominators.
The terms are therefore grouped into chunks: chunk $j$ contains the terms whose common denominator $Q_j$ fits in $j+1$ limbs,
with integer numerators taken from a static table, and the sum is carried as $Q_j$ times the partial sum,
so that a term of chunk $j$ costs $j+1$ scalar passes and the passage to the next chunk one division by $Q_j/Q_{j-1}$.
Tapering applies unchanged.

The $\sinh$ variant of the exponential pays off from about $128$ to $300$ terms, depending on $r$, and beyond a second threshold the series gives way to binary splitting (\cref{sec:burst}).
The chunked tangent series is used up to $600$ limbs.

\space 
\section{Low precision: tables with exact multipliers}\label{sec:tables}

At low precision the cost of an elementary function is dominated by a handful of multiplications,
and the design goal is to remove as many of them as possible.
The classical table-based scheme for the exponential \cite{Tang1989,Johansson2015elementary}
splits $v = i/2^{\beta} + t$ and uses $e^v = e^{i/2^\beta} e^{t}$ with $e^{i/2^{\beta}}$ read from a table:
one lookup removes $\beta$ bits, but the reconstruction costs a full $n \times n$ multiplication,
and a second level costs another.
The observation behind the kernels of this section is that it is not the \emph{argument} $i/2^\beta$ of the table entry that should be short,
but its \emph{value}: if the table holds $\log(1 + c)$ for short numbers $c$, then
\[
   e^{v} = (1 + c)\, e^{v - \log(1 + c)},
\]
and the multiplication by $1 + c$ is a multiplication by a single limb.
Many levels of such tables can then be chained at a cost that is linear in $n$ per level,
so that the reduction can be pushed until the remaining series is very short.
In the terminology of \cite{HoevenJohansson2024} this is an $m$-bitwise reduction with multipliers of the form
$1 + j 2^{-mk}$; the present section works it out for $m = 7$ and for all four function families.

\subsection{Dense tables for the exponential}\label{sec:dense}

Fix a number $m$ of bits per level and a number $L$ of levels with $mL \le \bits$.
For $k \ge 2$ let $G_k[j]$ be a floor of $\log(1 + j 2^{-mk})$ at the working precision, for $0 \le j \le J_k$,
where the index bounds $J_k$ are slightly larger than $2^m$ (see below).
The first level is special, because for $c$ of order one $\log(1 + c)$ is far from $c$ and a remainder $v - \log(1+c)$
would not be small. It uses instead, for $0 \le j < 2^m$,
\[
   C_1[j] = \floor{\bigl( e^{j/2^m} / 2^{\sigma_j} - 1 \bigr) B}, \qquad
   L_1[j] = \sigma_j \log 2 + \log\bigl(1 + C_1[j]/B\bigr),
\]
where $\sigma_j \in \{0, 1\}$ is chosen such that $e^{j/2^m}/2^{\sigma_j} \in [1, 2)$:
the factor $2^{\sigma_j}(1 + C_1[j]/B)$ is the number $e^{j/2^m}$ rounded down to one limb, and $L_1[j]$ is its exact logarithm.

\begin{algorithm}[t]
\caption{Exponential with dense tables}\label{alg:dense}
\begin{algorithmic}[1]
\Require An $n$-limb fraction $v \in [0, 1)$; tables $C_1, L_1$ and $G_2, \ldots, G_L$ of $n$-limb floors.
\Ensure $y \approx e^v$ with $n$ fraction limbs and one integral limb.
\State $j_1 \gets \floor{2^m v}$; \quad $t \gets v - L_1[j_1]$
\For{$k = 2, \ldots, L$}
   \State $j_k \gets \floor{2^{mk} t}$; \quad $t \gets t - G_k[j_k]$ \Comment{$j_k$ is read from the top limb of $t$}
\EndFor
\State $F \gets e^{t} - 1$ by a Taylor series \Comment{$t < 2^{-(mL-1)}$}
\For{$k = L, \ldots, 2$}
   \State $c \gets j_k 2^{-mk}$; \quad $F \gets F + c + cF$ \Comment{$1 + F \gets (1 + F)(1 + c)$; $c$ is one limb}
\EndFor
\State $c \gets C_1[j_1]/B$; \quad $F \gets F + c + cF$; \quad \Return $2^{\sigma_{j_1}}(1 + F)$
\end{algorithmic}
\end{algorithm}

\begin{proposition}\label{prop:dense}
Let $u = B^{-n}$, and suppose that $m \ge 4$ and that all table entries are floors with an error below $u$.
In \cref{alg:dense}, the value of $t$ after level $k$ satisfies
\begin{equation}\label{eq:denseinv}
   0 \le t_k < 2^{-mk} \bigl( 1 + \theta_k \bigr) + u, \qquad \theta_2 \le \tfrac12 + 2^{-m}, \quad \theta_k \le 2^{-m(k-2)+1} \ \ (k \ge 3),
\end{equation}
and $0 \le t_1 < 2^{-m} + 2^{1-\bits}$. In particular $j_k \le J_k$ with $J_2 = 2^m$, $J_3 = \tfrac32 2^m$ and $J_k = 2^m + 2$ for $k \ge 4$
(slightly sharper estimates give the index bounds $128$, $191$, $129$, $128, \ldots$ used for $m = 7$),
and $t_L < 2^{-(mL - 1)}$ for $L \ge 2$. Moreover, in exact arithmetic,
\[
    e^{v} = e^{-\delta} \cdot 2^{\sigma_{j_1}} \Bigl(1 + \frac{C_1[j_1]}{B}\Bigr) \prod_{k=2}^{L} \bigl(1 + j_k 2^{-mk}\bigr)\, e^{t_L},
    \qquad 0 \le \delta < L u.
\]
\end{proposition}

\begin{proof}
For the first level, $2^{\sigma}(1 + C_1[j]/B) \le e^{j/2^m} < 2^{\sigma}(1 + (C_1[j] + 1)/B)$, hence
$0 \le j/2^m - \log(2^\sigma(1 + C_1[j]/B)) < \log(1 + 1/B) < 1/B$;
together with $j_1/2^m \le v < (j_1 + 1)/2^m$ and the error of the stored $L_1$ this gives the bound for $t_1$.
For $k \ge 2$, let $c = j_k 2^{-mk}$, so that $c \le t_{k-1} < c + 2^{-mk}$. Since $G_k[j_k] \le \log(1 + c) \le c$, we get
$t_k \ge t_{k-1} - c \ge 0$, and
\[
   t_k < t_{k-1} - \log(1 + c) + u < 2^{-mk} + \bigl(c - \log(1+c)\bigr) + u \le 2^{-mk} + c^2/2 + u.
\]
With $c \le t_{k-1}$ and the bound for $t_{k-1}$, $c^2/2$ is at most $2^{-2m(k-1)-1}(1 + \theta_{k-1})^2$ up to negligible terms,
that is $2^{-mk} \cdot 2^{-m(k-2)-1} (1+\theta_{k-1})^2$: this is $\theta_2 2^{-2m}$ with $\theta_2 \le \frac12(1 + 2^{2-\bits+m})^2$ for $k = 2$,
and it decreases geometrically afterwards, which gives \eqref{eq:denseinv} and the index bounds.
The product formula follows by summing the logarithms that were subtracted:
$v - t_L = L_1[j_1] + \sum_{k \ge 2} G_k[j_k]$, and each stored value is at most $u$ below the logarithm of the corresponding factor.
\end{proof}

All operations other than the series are linear in $n$: the reduction consists of $L$ subtractions of $n$-limb table entries,
and the reconstruction of $L$ multiplications of an $n$-limb number by a single limb.
The stored logarithms being floors, the factor $e^{-\delta}$ makes the result slightly too large in exact arithmetic,
while every truncated single-limb product makes it too small by less than two ulps;
with the error of the series these add up to a bound of the form $c_1 L + c_0$ ulps, well within the bound stated in \cref{tab:tiers}.

With $m = 7$ and $\bits = 64$ one can take $L = 9$ levels, leaving $t < (1 + 2^{-8})\, 2^{-63}$.
A final \emph{top level}, which takes as its index the whole remaining top limb of $t$ ($j \le 2$, with the factor $1 + j/B$),
then leaves $t < 2^{-64}$ except in rare boundary cases:
the argument of the series has one limb fewer than the result.

\subsection{Logarithm, arctangent, sine and cosine}

\subsubsection*{Logarithm}
The logarithm uses the dual, multiplicative reduction: $1 + v$ is multiplied by short factors $1 - D$ that bring it towards $1$,
and the logarithms of the factors are accumulated.
Writing $u$ for the current value of $(1 + v) \prod (1 - D) - 1$, one level is
\[
   j = \floor{2^{mk} u}, \qquad u \gets u - D - uD, \qquad A \gets A + M_k[j], \qquad M_k[j] = -\log(1 - D_k(j)),
\]
where $D_k(j)$ is a one-limb lower approximation of $c/(1 + c)$, $c = j 2^{-mk}$:
a table entry $\floor{B j/(2^m + j)}/B$ at the first level and the value $c - \ceil{c^2 B}/B \le c/(1+c)$,
which needs no table, at the others.
Since $D \le c/(1+c)$ and $c \le u$, the new value $(1 + u)(1 - D) - 1$ is nonnegative, and it is below
$2^{-mk}$ up to a small relative excess as in \cref{prop:dense}.
At the end $\logp(v) = A + \logp(u)$, with $\logp(u)$ from its Taylor series.
The product $uD$ is a single-limb multiplication, so one level again costs $\Oh(n)$.

\subsubsection*{Arctangent}
For the arctangent, the vector $(X, Y) = (1, v)$ is rotated by the factors $1 - i c_k$ with $c_k = j_k 2^{-mk}$:
\[
   (X, Y) \gets (X + c_k Y,\; Y - c_k X),
\]
which subtracts $\atan c_k$ from the angle $\atan(Y/X)$ and multiplies the modulus by $\sqrt{1 + c_k^2}$.
The modulus is irrelevant, because only the ratio $Y/X$ matters. The index $j_k$ is obtained from a lower estimate of $Y/X$ computed with
a single-limb reciprocal of $X$ (which changes very little after the first level), so that $c_k \le Y/X$ and the angle stays nonnegative.
At the end,
\[
   \atan v = \sum_k \atan(c_k) + \atan(Y/X),
\]
with the $\atan(c_k)$ from tables, one division $Y/X$ at full precision, and the series of $\atan$ at $Y/X < 2^{-(mL-1)}$.

\subsubsection*{Sine and cosine}
Here the reconstruction is the interesting part.
Rotating $(\cos t, \sin t)$ back by factors $1 + i c_k$ produces the wanted vector multiplied by
$\prod_k (1 + c_k^2)^{1/2}$, an irrational scale factor that depends on the indices.
We avoid computing it by working with half the angle.

\begin{proposition}\label{prop:doubleangle}
Let $w = v/2$, let $c_1, \ldots, c_L \ge 0$ and $t$ be such that $w = \sum_k \atan(c_k) + t$, and let
\[
   X + iY = (\cos t + i \sin t) \prod_{k=1}^{L} (1 + i c_k), \qquad N = X^2 + Y^2 .
\]
Then $\cos v = (X^2 - Y^2)/N$ and $\sin v = 2XY/N$.
\end{proposition}

\begin{proof}
$X + iY = \rho e^{iw}$ with $\rho = \prod_k (1 + c_k^2)^{1/2}$, so $(X + iY)^2 = \rho^2 e^{iv}$ and $N = \rho^2$.
\end{proof}

Thus the reduction is performed on $w = v/2 < 1/2$ by subtracting tabulated arctangents
(the first level uses one-limb multipliers $C_1[j] = \floor{\tan(j/2^m) B}/B$ and the table of $\atan C_1[j]$,
the other levels $c_k = j_k 2^{-mk}$ and the same tables as the arctangent),
the series give $\cos t$ and $\sin t$, each level of the reconstruction is a pair of single-limb multiplications, and the end costs
two squarings, one product and one division by $N \in [1, 1.3]$, shared by both outputs via a reciprocal.
No square root and no table of scale factors is needed.

\subsection{One to three limbs}\label{sec:small}

For $n \le 3$ the same ideas are applied in a simpler form, with everything held in machine registers.
The exponential uses two or three levels of $7$ bits, $v = j_1 2^{-7} + j_2 2^{-14} (+ j_3 2^{-21}) + t$, with tables of
$e^{j 2^{-7}}$ and of $e^{j 2^{-14}} - 1$, $e^{j 2^{-21}} - 1$ and a Taylor polynomial of degree at most $8$ in $t$;
the products involved have at most $3 \times 3$ limbs and are expanded inline, so the classical additive scheme is adequate.
The logarithm uses the multiplicative reduction above with three or four levels, the sine and cosine tables of
$(\sin c, 1 - \cos c)$ at two levels combined by the addition formulas, and the arctangent a single table of $\atan(j/2^9)$
with $513$ entries together with the identity
\[
   \atan\frac{Y}{X} = \atan\frac{j}{2^9} + \atan\frac{2^9 Y - jX}{2^9 X + jY},
\]
which serves $\atan v$ (with $X = 1$) and $\atan(Y/X)$ at the cost of a single division, since
numerator and denominator are exact.
The polynomials are evaluated by Horner's rule with tapered precision:
the innermost coefficients are single limbs, then two limbs, then three.

The tables of these register kernels occupy $60$~KiB, and an exponential takes about $4$~ns at one limb, $14$~ns at two and $30$~ns at three on the machine of \cref{sec:bench}.

\subsection{Storing the tables}\label{sec:tablestorage}
The dense kernels use $m = 7$.
Between $4$ and $10$ limbs each function and size has its own straight-line kernel (\cref{sec:codegen}), reading static tables of $10$-limb entries,
with a number of levels tuned per function and size (\cref{tab:optr} in \cref{app:params}).
From $11$ to $32$ limbs a loop runs nine levels and the top level.
There, only the first two levels, whose entries are the most expensive to compute, are stored in the library;
the entries of the other levels are computed when an argument first touches them and shared by all threads.
These run-time tables take at most about a quarter of a megabyte per function family.
The static tables of the new code occupy $523$~KiB in all, against $237$~KiB for the tables of FLINT~3.6.

\subsection{Code generation and tuning}\label{sec:codegen}

Between $4$ and $10$ limbs the overhead of loops, calls and data-dependent branches is a significant fraction of the running time,
and the best depth of reduction changes from one size to the next.
The kernels for these sizes are therefore not written by hand but emitted by a generator.

For a function, a size $n$ and a depth $L$, the generator writes a single C function in which
every multi-limb value is a set of named scalar variables,
every subtraction of a table entry is one borrow chain over $n$ limbs,
every multiplication by a one-limb multiplier is a row of $n$ double-word products followed by two carry chains,
and the finishing series is a Horner scheme whose coefficients are literal constants and whose intermediate products
have exactly the widths that the size of the remainder requires (for instance, the eight-term series for $\exp$ at $n = 4$, $L = 5$
uses products of $1 \times 1$, $2 \times 1$, $2 \times 2$, $3 \times 2$, $3 \times 3$ and $4 \times 4$ limbs).
A tuning script then generates one candidate per admissible depth, verifies each against MPFR on adversarial inputs,
times it, and selects the fastest candidate whose observed error stays within a safety margin of the documented bound.
The chosen depths are those of \cref{tab:optr}.

The same approach is used for the series at the two most common remainder sizes:
straight-line rectangular splitting for $t < 2^{-32}$ and $t < 2^{-64}$ at up to a few dozen limbs,
in which the block structure, the windows \eqref{eq:window} and the positions of the divisions are fixed at generation time.
A generic engine performing the same operations in the same order serves the other sizes, so that the two give identical results.

About a quarter of the $85000$ lines of the new module are generated code or tables.

\space 
\section{Medium precision: bitwise reduction}\label{sec:bitwise}

Dense tables with $2^m$ entries per level cannot be stored for arbitrary precision, and computing them at run time
is too expensive beyond a few dozen limbs. With $m = 1$, however, a level has a single entry:
the table consists of the $r + 1$ numbers
\[
   L_i = \log(1 + 2^{-i}) \qquad\text{or}\qquad A_i = \atan(2^{-i}), \qquad 0 \le i \le r,
\]
and the multipliers $1 + 2^{-i}$ and $1 \pm i\,2^{-i}$ are applied by a shift and an addition.
This is the principle of the CORDIC and BKM algorithms \cite{Volder1959,Walther1971,BKM1994,Muller2016}.
In hardware these algorithms run until the remainder is negligible, $r \approx p$;
in software at multiple precision it is far better to stop at $r \ll p$ and to finish with a Taylor series \cite{HoevenJohansson2024}.
The reduction and the reconstruction then cost $\Oh(rn)$ limb operations with a very small constant,
and the series $\Oh(\sqrt{\bits n/r}\,\M(n))$.

\subsection{Greedy reduction}

\begin{lemma}\label{lem:greedy}
Let $c_0 > c_1 > \cdots > c_r > 0$ with $c_{i-1} < 2c_i$ for all $i$, and let $0 \le x < 2c_0$.
The greedy procedure which, for $i = 0, 1, \ldots, r$, replaces $x$ by $x - c_i$ if $x \ge c_i$,
ends with $0 \le x < c_r$ and uses each $c_i$ at most once.
\end{lemma}

\begin{proof}
By induction, $0 \le x < 2c_i$ before step $i$: after the step, $x < c_i$ in both cases, and $c_i < 2c_{i+1}$.
\end{proof}

The hypothesis holds for $c_i = L_i$, since $2L_{i+1} = \log(1 + 2^{-i} + 2^{-2i-2}) > L_i$, and for $c_i = A_i$ by the concavity of the arctangent on $[0, \infty)$.
As $L_r < 2^{-r}$ and $A_r < 2^{-r}$, the remainder is below $2^{-r}$.

\subsubsection*{Exponential}
For $x \in [0, 1)$ (note $1 < 2 L_0 = 2 \log 2$), the reduction gives $x = \sum_{i \in U} L_i + t$ with a set $U$ of used indices, and
\[
   e^x = e^t \prod_{i \in U} (1 + 2^{-i}),
\]
where each factor is applied as $y \gets y + (y \gg i)$.

\subsubsection*{Logarithm}
Dually, starting from $P = 1$, the factor $1 + 2^{-i}$ is accepted whenever $P(1 + 2^{-i}) \le X = 1 + x$; this is the greedy reduction of $\log X$ by the $L_i$,
performed on the product without reading the table. At the end $P \le X < P(1 + 2^{-r})$ and
\[
   \log X = \sum_{i \in U} L_i + 2 \atanh \frac{X - P}{X + P}.
\]
The numerator $X - P$ is maintained exactly through the reduction, and one division provides both the normalisation by $P$ and the argument of the
$\atanh$ series, which has half as many terms as the series of $\logp$ at the same argument size.

\subsubsection*{Arctangent}
The vector $(X, Y) = (1, x)$ is rotated by $1 - i 2^{-i}$, that is $(X, Y) \gets (X + 2^{-i} Y, Y - 2^{-i} X)$, whenever $Y \ge 2^{-i} X$.
This is the greedy reduction of the angle $\atan(Y/X)$ by the $A_i$, again decided without the table, and
$\atan x = \sum_{i \in U} A_i + \atan(Y/X)$ with one division at the end.

\subsection{Sine, cosine and tangent: half-angle reconstruction}\label{sec:halfangle}

For the forward trigonometric functions the reduction subtracts the angles $A_i$ and the reconstruction must rotate back.
As in \cref{sec:tables}, the difficulty is the modulus $\prod_{i \in U} (1 + 2^{-2i})^{1/2}$ of the product of the rotations,
which classical CORDIC handles by making every rotation mandatory (in one direction or the other), so that the modulus is a constant.
With a greedy or signed-digit reduction the set $U$ depends on the argument. We remove the modulus by reducing the half angle
and reconstructing through the tangent.

\begin{theorem}\label{thm:halfangle}
Let $W = w_x + i w_y = \prod_{i \in U} (1 + i 2^{-i})$, let $x/2 = \arg W + t'$, and let $u = \tan t'$.
With $T = w_y + w_x u$ and $D = w_x - w_y u$,
\[
   \sin x = \frac{2TD}{D^2 + T^2}, \qquad \cos x = 1 - \frac{2T^2}{D^2 + T^2}, \qquad \tan x = \frac{2TD}{D^2 - T^2}.
\]
\end{theorem}

\begin{proof}
By the addition theorem, $\tan(x/2) = (w_y/w_x + u)/(1 - u w_y / w_x) = T/D$.
The formulas are $\sin x = 2\tau/(1+\tau^2)$, $\cos x = (1 - \tau^2)/(1 + \tau^2)$ and $\tan x = 2\tau/(1 - \tau^2)$ for $\tau = \tan(x/2) = T/D$.
\end{proof}

The quotient $T/D$ is never formed, and $\abs{W}$ cancels between numerators and denominators.
Each output costs one reciprocal and one product beyond the common squares, and $1 - \cos x$ is obtained without cancellation.
The angle $x/2 < 1/2 < 2 A_1$ is reduced by the $A_i$ with $i \ge 1$.
(Halving is also what makes it possible to take the decisions on a short model of the remainder, as described next: this needs steps
below $2^{-i}$ at index $i$, which the doubled angles $2A_i$ would not provide.)
The remainder enters either through the tangent series of \cref{sec:seriesvariants} or through $\sin t'$ and $g = 1 - \cos t'$,
as $T = w_y + w_x \sin t' - w_y g$ and $D = w_x - w_x g - w_y \sin t'$, the common factor $\cos t'$ cancelling as well.

\subsection{Signed digits}\label{sec:signed}

The greedy reduction decides each step by comparing two full-precision numbers, and the decision at step $i$
depends on the result of step $i - 1$, so that the $\Oh(rn)$ limb operations form one long dependency chain with unpredictable branches.
Both problems disappear if negative steps are allowed. Let
\[
   a_i = \log(1 + 2^{-i}), \qquad b_i = -\log(1 - 2^{-i}) \quad (i \ge 1),
\]
and consider the recoding $x = d_0 a_0 + \sum_{i \ge 1} \bigl( [d_i = 1]\, a_i - [d_i = -1]\, b_i \bigr) + t$ with digits $d_i \in \{-1, 0, 1\}$,
for which $e^x = 2^{d_0} \prod_i (1 + d_i 2^{-i})\, e^t$.

\begin{lemma}\label{lem:signed}
Let $i \ge 1$ and $\abs{x} < 2a_i$, and let $\tilde x$ be any approximation of $x$ with $\abs{\tilde x - x} \le 2^{-i}/8$.
Define $d = 1$ if $\tilde x \ge \tfrac34 2^{-i}$, $d = -1$ if $\tilde x \le -\tfrac34 2^{-i}$, and $d = 0$ otherwise,
and let $x' = x - a_i$, $x + b_i$ or $x$ accordingly. Then $\abs{x'} < 2a_{i+1}$.
\end{lemma}

\begin{proof}
Put $u = 2^{-i} \le 1/2$. We use $u - u^2/2 < \log(1+u) < u$, whence $2a_{i+1} > u - u^2/4 \ge \tfrac78 u$, and
$u + u^2/2 \le b_i \le u + u^2/(2(1-u)) \le \tfrac32 u$.

If $d = 0$, then $\abs{x} < (\tfrac34 + \tfrac18) u = \tfrac78 u < 2a_{i+1}$.

If $d = 1$, then $x \ge (\tfrac34 - \tfrac18) u = \tfrac58 u$, so $x' \ge \tfrac58 u - a_i > -\tfrac38 u > -2a_{i+1}$,
and $x' < 2a_i - a_i = a_i < 2a_{i+1}$ as in \cref{lem:greedy}.

If $d = -1$, then $x \le -\tfrac58 u$, so $x' \le b_i - \tfrac58 u \le \tfrac78 u < 2a_{i+1}$. Finally $x' > b_i - 2a_i$, and, using $a_i < u - u^2/2 + u^3/3$,
$b_i - 2a_i + 2a_{i+1} > (u + u^2/2) - 2(u - u^2/2 + u^3/3) + (u - u^2/4) = \tfrac54 u^2 - \tfrac23 u^3 > 0$.
\end{proof}

After the initial greedy step with $a_0 = \log 2$, which leaves $0 \le x < \log 2 < 2a_1$, the lemma applies inductively:
the digits $d_1, \ldots, d_{r+1}$ can be chosen from approximations of the remainder that are correct to only about three bits
relative to the current scale, and the final remainder satisfies $\abs{t} < 2a_{r+2} < 2^{-r-1}$.
A negative $t$ is made nonnegative by one further step $t \gets t + b_{r+1}$, so that $0 \le t < 2^{-r}$ as the series requires.
The practical consequences are:
\begin{itemize}
\item The decisions can be taken on a \emph{model} of the remainder held in a single machine word,
which is updated with one-word approximations of $a_i$ and $b_i$; the full-precision remainder is not needed to choose the digits.
\item The full-precision work becomes a plain sum of table entries, $t = x - \sum_i (\pm\text{entry}_i)$, whose terms are known in advance of any carry propagation.
\item On average only about one third of the digits are nonzero, against one half for the greedy reduction, so that both the reduction and the reconstruction
perform about a third fewer full-precision operations. (In a simulation with random arguments the fractions of nonzero digits were $0.332$ and $0.495$.)
\end{itemize}
The same recoding applies to the logarithm (with $1 + x$ driven multiplicatively towards $1$ by factors $1 \pm 2^{-i}$),
to the arctangent (with rotations in both directions, where $b_i = a_i = A_i$), and to the half-angle reconstruction.

\subsection{Carry-free arithmetic on vector lanes}\label{sec:simd}

Since the digits are known before the full-precision sum is formed, the sum can use a redundant number representation, as proposed in
\cite[Section~IV.G]{HoevenJohansson2024} (see also \cite{Hoeven2017simd} for redundant representations in multiple-precision SIMD arithmetic).
A number is held in radix $2^{\beta}$ with $\beta$ smaller than the lane width $\lambda$ of a SIMD vector, one digit per lane, as signed lane integers.
Adding or subtracting a table entry stored in the same radix is then a lanewise vector operation without carries,
and up to about $2^{\lambda - \beta}$ entries can be accumulated before the digits must be renormalised by one carry-propagating pass.

The reconstruction can stay in the redundant representation as well. A factor $1 + d\,2^{-i}$ is applied as $y \gets y + d\,(y \gg i)$;
with $i = \beta q + s$, digit $k$ of $y \gg i$ is $(y_{k+q} \gg s) + ((y_{k+q+1} \bmod 2^s) \ll (\beta - s))$,
which is again a lanewise operation on (signed, unnormalised) digits. A bound on the magnitude of the digits is tracked, and a normalising pass is inserted when it approaches the lane capacity.

The implementation uses $\beta = 56$ in the 64-bit lanes of four-lane vectors (AVX2, or pairs of NEON registers).
The vectorised reductions are used for $\exp$, $\atan$ and the trigonometric functions, and from $48$ limbs for $\logp$,
whose limb version benefits from the short significant length of its running product; \cref{sec:bench-kernels} compares the two versions.

\subsubsection*{What to expect from SIMD}
The gain from this vectorisation is bound to be moderate.
The SIMD units of current processors are designed for independent operations on short lanes and are poorly adapted to multi-limb arithmetic: there is no carry between lanes and no $64 \times 64 \to 128$-bit product.
The redundant radix uses $56$ of the $64$ bits of a lane, the operands must be converted between the limb radix and the lane radix on entry and on exit,
and only the reduction and the reconstruction are vectorised: the series, which accounts for a large part of the time of a kernel, remains ordinary limb arithmetic.
Under these conditions a gain of ten per cent on the whole kernel is already worth having; \cref{sec:bench-kernels} measures between $1.0$ and $1.65$ depending on the function and the size.

It should also be said that no part of the implementation uses the AVX-512 IFMA instructions, which provide a $52 \times 52$-bit multiply-add in every lane.
With them a vector unit becomes a competent multi-limb multiplier in a redundant radix, and an implementation designed around IFMA would not simply run the present kernels faster:
the shapes of the series kernels, the balance between argument reduction and series, and the choice of the reduction strategies themselves would have to be reconsidered.
The design and the tuning described in this paper are those of a processor whose fastest wide multiplier is the scalar $64 \times 64 \to 128$-bit one.

\subsection{Error bound}

\begin{proposition}\label{prop:bitwiseerr}
Suppose that the table entries are lower approximations with an error below two ulps, that at most $r + 2$ of them are used,
that every shift-and-add of the reconstruction truncates by less than one ulp, and that the series for $e^t$ has an error of at most $E_s$ ulps,
all at $n$ limbs. Then the computed exponential differs from $e^x$ by less than $8.2\,(r+2) + e\,E_s + 1$ ulps.
\end{proposition}

\begin{proof}
Let $u = B^{-n}$. The computed remainder $\hat t$ exceeds the true one by $\delta < 2(r+2)u$, so $e^{\hat t} = e^{t} e^{\delta}$, and
the exact product $e^{\hat t} \prod (1 + d_i 2^{-i}) = e^{x} e^{\delta}$ exceeds $e^x < e$ by less than $e \cdot 2(r+2) u\,(1 + \delta)$.
The series error is multiplied by the product of the factors, which is below $e$.
A truncation committed when a factor is applied is multiplied by the remaining factors, again below $e$, and there are at most $r + 2$ of them.
Altogether the error is below $(3e(r+2) + eE_s)u$ up to second-order terms, and $3e < 8.2$.
\end{proof}

With $E_s \le 10$ and the conversions between representations this gives the bound $9r + 100$ of \cref{tab:tiers};
the bounds for the other functions are obtained in the same way, with a division in place of the series' final product.
In practice the errors are far smaller (below $10$ ulps for $\exp$), since the individual errors rarely conspire.
The depth is limited to $r \le \bits n - 16$, which keeps the accumulated error of the reduction below the last table entry.

\subsection{Computing the tables}\label{sec:bittables}

The table for precision $n$ and depth $r$ consists of $r + 1$ numbers of $n$ limbs (and as many again for the $b_i$).
For small $i$ the entries are computed by binary splitting (\cref{sec:bsplit}); for $i \le 6$ the numbers $1 + 2^{-i}$ factor over the primes up to $17$,
and the entries are combinations of seven logarithms of primes (\cref{sec:machin}).
For large $i$ the series
\[
   \log(1 + 2^{-i}) = \sum_{k \ge 1} \frac{(-1)^{k+1}}{k}\, 2^{-ik}
\]
has few terms, and its terms are shifts of the reciprocals $1/k$.
Writing $k = k' 2^{\ell}$ with $k'$ odd, $2^{-ik}/k = 2^{-(ik + \ell)}/k'$: a single fixed-point reciprocal $\floor{2^{q}/k'}$ serves all multiples $k' 2^\ell$
\emph{and all indices $i$ simultaneously}.
The whole tier of large indices thus costs about $q/(2 i_0)$ divisions by single limbs, where $i_0$ is its first index, and otherwise only shifted additions.
The negative logarithms satisfy $b_i = a_i + b_{2i}$, since $(1 - u)(1 + u) = 1 - u^2$, which reduces their small indices to the large ones.
The arctangents are treated in the same way.

Like the constants, the tables are cached (\cref{sec:cache}): they are built on first use for the largest precision and depth requested so far, and extended geometrically.
The split between binary splitting and the multi-summation lies at $i_0 \approx \sqrt{\bits n}$.
The default depth grows from $r = 64$ at $11$ limbs to $r = 768$ at $448$ limbs for the exponential (\cref{app:params});
at $600$ limbs and $r = 768$ the tables in both radices take $8.5$~MB, and their construction costs about a hundred evaluations (\cref{sec:bench-first}).

\space 
\section{High precision with precomputation: multi-prime reduction}\label{sec:multiprime}

The bitwise tables grow as $r n$ and take time proportional to $r$ function evaluations to build.
At several hundred limbs this is still amortised after a moderate number of calls, but it becomes prohibitive beyond.
The multi-prime reduction \cite{Johansson2022multiprime}, which builds on an idea of Sch\"onhage \cite{Schonhage2006}, achieves a
reduction of comparable depth from a table of only $k \approx 10$ to $30$ real constants.

\subsection{The exponential}\label{sec:mpexp}

Let $p_0 = 2, p_1 = 3, \ldots, p_{k-1}$ be the first $k$ primes.
If integers $c_0, \ldots, c_{k-1}$ are such that
\[
   t = x - \sum_{j<k} c_j \log p_j
\]
is small, then
\begin{equation}\label{eq:mpexp}
   e^{x} = 2^{c_0}\, \frac{P}{Q}\, e^{t}, \qquad P = \prod_{j \ge 1,\, c_j > 0} p_j^{c_j}, \quad Q = \prod_{j \ge 1,\, c_j < 0} p_j^{-c_j}.
\end{equation}
Because the numbers $\log p_j$ are linearly independent over $\Q$, the combinations $\sum c_j \log p_j$ are dense in $\R$,
and for $k \ge 3$ good approximations with small coefficients are plentiful.
What is needed is a fast way to find one, and a guarantee that $P$ and $Q$ stay small compared with $2^{\bits n}$,
since their computation, one multiplication by $P$ and one division by $Q$ are the price of the reduction.

\subsubsection*{Relations}
A \emph{relation} is an integer vector $d \in \Z^k$ with a small value $\eps(d) = \sum_j d_j \log p_j$.
A sequence of relations $d^{(1)}, d^{(2)}, \ldots$ with $\abs{\eps_1} > \abs{\eps_2} > \cdots$ decreasing roughly geometrically and with small entries
is precomputed once and for all by lattice reduction \cite{LLL1982}: the $i$-th relation is a short vector of the lattice generated by the rows
$(e_j, \floor{C^i \log p_j})$ for a constant $C > 1$. The relations do not depend on the working precision.

\subsubsection*{Descent}
The reduction (\cref{alg:descent}) is a greedy descent through this sequence: after the free reduction by $\log 2$, each relation in turn is used to
remove as much of the remainder as it can. The descent stops when the \emph{weight}
\[
   \omega(c) = \sum_{j \ge 1} \abs{c_j} \log_2 p_j ,
\]
which equals $\log_2(PQ)$, would exceed a budget $\Omega$.
Since $2^{c_0} P/Q = e^{x - t}$ is of moderate size, $P$ and $Q$ each have about $\omega(c)/2$ bits.
The whole descent runs in machine arithmetic: the remainder is tracked as a \texttt{double}, and to prevent the accumulation of rounding errors it is
recomputed from a short fixed-point evaluation of $x - \sum c_j \log p_j$ after every eight relations.

\begin{algorithm}[t]
\caption{Multi-prime reduction for the exponential}\label{alg:descent}
\begin{algorithmic}[1]
\Require $x \in [0,1)$; relations $d^{(i)}$ with values $\eps_i$; floors $\ell_j$ of $\log p_j$ at $n$ limbs; a weight budget $\Omega$.
\Ensure $c \in \Z^k$ and $\hat t = x - \sum_j c_j \ell_j \ge 0$.
\State $c \gets (\floor{x/\log 2}, 0, \ldots, 0)$; \quad $\tau \gets x - c_0 \log 2$ \Comment{$\tau$ in machine precision}
\For{$i = 1, 2, \ldots$}
   \State $q \gets \lfloor \tau/\eps_i \rceil$ \Comment{nearest integer}
   \State \textbf{if} $\omega(c + q\, d^{(i)}) > \Omega$ \textbf{then break}
   \State $c \gets c + q\, d^{(i)}$; \quad $\tau \gets \tau - q\, \eps_i$
\EndFor
\If{$\tau < 0$}
   \State $c \gets c - d^{(i')}$ for the last relation $i'$ reached with $\eps_{i'} > 0$ \Comment{then $0 < \tau \le \eps_{i'}$}
\EndIf
\State \Return $c$ and $\hat t = x - \sum_j c_j \ell_j$ computed exactly at $n$ limbs
\end{algorithmic}
\end{algorithm}

\subsubsection*{Prime powers}
The integers $P$ and $Q$ are computed by exponentiation on the whole exponent vector at once,
\[
   \Pi(c) = \Pi(\floor{c/2})^2 \cdot \prod_{j:\, c_j \text{ odd}} p_j,
\]
with one squaring per bit of the largest exponent and a single-limb multiplier for the product over the odd exponents.
The sizes double along the chain, so that the cost is essentially that of the last squaring.
This simultaneous exponentiation (multi-exponentiation) improves on the binary splitting proposed in \cite{HoevenJohansson2024}, where the powers $p_j^{c_j}$ are computed separately and multiplied together in a product tree:
the tree costs several full multiplications at the final size, the chain about one squaring.

\begin{proposition}\label{prop:mperr}
Let $\ell_j$ be the $n$-limb floors of $\log p_j$, and let $\hat t = x - \sum_j c_j \ell_j$. Then
$\abs{\hat t - t} < \bigl( \sum_j \abs{c_j} \bigr) B^{-n}$, and
\[
   \abs{ e^{\hat t} / e^{t} - 1 } < \Bigl( \sum_j \abs{c_j} \Bigr) B^{-n} \bigl( 1 + \abs{\hat t - t} \bigr).
\]
\end{proposition}

\begin{proof}
$\hat t - t = \sum_j c_j (\log p_j - \ell_j)$ and $0 \le \log p_j - \ell_j < B^{-n}$; the second claim follows from $\abs{e^\delta - 1} \le \abs{\delta}(1 + \abs{\delta})$ for $\abs{\delta} \le 1$.
\end{proof}

In \eqref{eq:mpexp} the multiplication by $P$ is exact, the division by $Q$ is a floor, and the factor $2^{c_0} P/Q < e$ amplifies the relative errors by less than $3$.
With one guard limb, $\sum \abs{c_j} \ll B$ and the result is within $3$ ulps.

\subsection{Trigonometric functions}\label{sec:mptrig}

For the sine and cosine the role of the primes is played by the Gaussian primes $\pi_1 = 1 + i$, $\pi_2 = 1 + 2i$, $\pi_3 = 2 + 3i$, \ldots\ (one of each
conjugate pair, in order of norm), and the constants are $\alpha_0 = \pi/2$ and $\alpha_j = 2 \arg \pi_j$.
With $x = c_0 \pi/2 + \sum_{j \ge 1} c_j \alpha_j + t$,
\[
   e^{ix} = i^{c_0}\, e^{it}\, \frac{A^2}{N}, \qquad A = \prod_{j \ge 1} \pi_j^{c_j}, \qquad N = \abs{A}^2,
\]
where a negative power of $\pi_j$ is to be read as the corresponding power of $\bar\pi_j$; this is correct because $\pi_j^2/\abs{\pi_j}^2$ and $\bar\pi_j^2/\abs{\pi_j}^2$ are
inverse to each other.
The Gaussian integer $A$ is computed by the vector exponentiation above, $N$ is an ordinary integer, and the result is obtained by complex multiplications
(with shared transforms, \cref{sec:fftreuse}) and one division by $N$; the tangent, being the ratio of the imaginary and real parts of $e^{it} A^2$, needs no normalisation at all.
The reduced sine and cosine are more expensive than a reduced exponential, which shifts the optimum towards a deeper reduction.

\subsubsection*{Parameters}
The implementation uses $k = 13$ primes and the budget $\Omega = \bits n$ for the exponential,
and $32$ Gaussian primes with $\Omega = 4 \bits n$ for the trigonometric functions.
The stored relations have entries below $2^8$, and the sequences end at $\abs{\eps} \approx 2^{-183}$ for $13$ primes, $2^{-462}$ for $32$ Gaussian primes and about $2^{-680}$ for $48$ primes or Gaussian primes.
The depth that the descent actually reaches is limited by the budget, and so grows with the precision and with the factor in $\Omega$.
Measured on random arguments between $601$ and $65536$ limbs, it grows from about $75$ to $170$ bits for the exponential, which thus approaches the end of its table,
and from about $230$ to $390$ bits for the sine and cosine; $48$ Gaussian primes with twice that budget would reach $290$ to $570$ bits.
In general the depth can be made to grow to several hundred bits by taking more constants and a larger budget, at the price of more expensive constants and power products.
These kernels are used from $601$ to $65536$ limbs, and they are also the forward functions of the Newton--Taylor logarithm and arctangent (\cref{sec:inverse}).

\subsection{Precomputation against evaluation}\label{sec:mptradeoff}

Near the switch, the multi-prime reduction is much shallower than the bitwise one: at $600$ limbs it reaches $r \approx 75$ for the exponential and $r \approx 230$ for the sine and cosine,
against $r = 768$ and $r = 640$ for the bitwise reduction, and a call is correspondingly slower, by a factor of about $2.3$ for the exponential and $1.4$ to $1.6$ for the sine and cosine (\cref{sec:bench-kernels}).
What it offers is a cheap precomputation: the $k$ constants are obtained together from one evaluation of a Machin-like formula (\cref{sec:machin}),
at the cost of a few function evaluations, whereas a bitwise table costs on the order of a hundred.

The two thresholds between the table-based methods are therefore not crossovers between kernels with warm tables, and are not meant to be.
At low precision a table is built in microseconds, and the implementation is optimised exclusively for the cost of repeated evaluations.
As the precision grows, the precomputation has to be taken into account: a hundred evaluations at $600$ limbs take tens of milliseconds,
which is the point where building a bitwise table becomes a noticeable delay in interactive use, or the dominant cost of a short-lived process that computes a few values.
From there on the default accepts an evaluation that is twice as slow in exchange for a precomputation that costs only a handful of evaluations.
The same reasoning places the second threshold at $65536$ limbs, where the constants of the multi-prime reduction themselves take seconds to compute:
a caller who needs function values at a million digits most often needs few of them, and the default becomes table-free.
Both kernels remain available beyond their thresholds through the lower-level interface, and they remain the faster choice there for a program that makes many evaluations at one precision.
In principle the two limits could be run-time parameters, set by a caller who knows how many evaluations will follow; the present interface does not expose them, for simplicity.
\Cref{sec:bench-first} measures the precomputation of each method in units of one evaluation and the number of evaluations from which each method pays off.

A short argument, finally, should not be turned into a long one. Reducing $x = 3 \cdot 2^{-100}$ modulo $\log 2$ or by relations
produces a full-length remainder and a full-cost evaluation, whereas the bit-burst algorithm of the next section handles a short dyadic argument at a cost that grows with its
number of bits. The dispatch therefore sends arguments with few significant bits directly to the bit-burst code.
The length below which an argument is sent to the bit-burst code grows with the number of its leading zero bits and with the precision,
from $64$ bits at a few hundred limbs to several thousand bits at tens of thousands of limbs (\cref{app:params}).

\space 
\section{High precision: binary splitting and the bit-burst algorithm}\label{sec:highprec}

When the series of the reduced argument has thousands of terms, evaluating it with full-precision arithmetic costs $\Oh(\sqrt N)$ multiplications at best.
Binary splitting removes this factor for series whose terms are rational numbers with small numerators and denominators,
and the bit-burst algorithm reduces the general case to that one.

\subsection{Binary splitting}\label{sec:bsplit}

Consider a series whose $k$-th term is $\frac{P(k)}{Q(k)} \prod_{j=1}^{k-1} \frac{R(j)}{Q(j)}$ for integer sequences $P$, $Q$, $R$
(polynomials in $k$, in the hypergeometric case).
For $a < b$ define
\[
  T(a,b) = \sum_{k=a}^{b-1} P(k) \prod_{j=a}^{k-1} R(j) \prod_{j=k+1}^{b-1} Q(j), \qquad
  Q(a,b) = \prod_{k=a}^{b-1} Q(k), \qquad R(a,b) = \prod_{k=a}^{b-1} R(k),
\]
so that the partial sum over $[a, b)$, relative to the product of the ratios before $a$, is $T(a,b)/Q(a,b)$.

\begin{lemma}\label{lem:merge}
For $a < m < b$, with $(T_1, Q_1, R_1)$ the values on $[a, m)$ and $(T_2, Q_2, R_2)$ those on $[m, b)$,
\[
   T(a,b) = T_1 Q_2 + R_1 T_2, \qquad Q(a,b) = Q_1 Q_2, \qquad R(a,b) = R_1 R_2 .
\]
\end{lemma}

\begin{proof}
The terms of $T(a,b)$ with $k < m$ are those of $T_1$ multiplied by $\prod_{j=m}^{b-1} Q(j) = Q_2$, and the terms with $k \ge m$ are those of
$T_2$ multiplied by $\prod_{j=a}^{m-1} R(j) = R_1$.
\end{proof}

Evaluating $T(1, N+1)$ and $Q(1, N+1)$ by a balanced recursion and dividing at the end gives the sum of $N$ terms exactly.
If the terms decrease geometrically, $N = \Oh(p)$ terms are needed for $p$ bits, the integers at depth $j$ of the recursion have $\Oh(2^{-j} N \log N)$ bits,
and the total cost is $\Oh(\M(p \log p) \log p) = \Oh(\M(p) \log^2 p)$ \cite{Brent1976complexity,HaiblePapanikolaou1998,BZ2010}.
For the series $\sum_k x^k/k!$ with $x = u/2^{s}$ an $s$-bit fraction below $2^{-\sigma}$, about $p/(\sigma + \log_2 (N/e))$ terms are needed and the integers $T, Q$ at the root have
about $N s$ and $N \log_2 N$ bits; the cost is small when $s$ is small.

\subsubsection*{The general engine}
All hypergeometric constants of FLINT and the logarithms and arctangents of rational numbers (\cref{sec:constants}) are computed by one implementation of \cref{lem:merge}
in limb-ball arithmetic. Four refinements matter in practice.
\begin{itemize}
\item \emph{Leaves.} The recursion stops at leaves of a few dozen terms, which are evaluated exactly by the backward recurrence
$T \gets P(k) Q_s + R(k) T$, $Q_s \gets Q(k) Q_s$, $R_s \gets R(k) R_s$ with multiplications by single limbs.
When $R$ divides $P$, as for most formulas of interest, $P = AR$ and the step becomes $T \gets R(k)(T + A(k) Q_s)$ with a shorter multiplier.
\item \emph{Removal of common factors.} A node only represents the ratios $T/Q$ and $R/Q$. The integers $\gcd(R_1, Q_2)$ divide all three results of a merge and can be removed beforehand \cite{CHTZZ2007};
the gcd is not computed but read off partial factorisations of $Q$ and $R$ over small primes, obtained by sieving the values of their linear factors and merged along the tree.
The effect is large: according to the FLINT documentation the final denominator shrinks from $91$ to $58$ bits per term for the Chudnovsky series and from $34$ to $14$ bits per term for the series for $\log 2$ of \cref{sec:pi}.
\item \emph{Truncation near the root.} Exact balls stay exact as long as they fit the working precision $n'$; near the root the products exceed $n'$ limbs and are rounded, with rigorous radii.
In $T_1 Q_2 + R_1 T_2$ the second product is smaller than the first by a factor comparable to the partial sum of the right half times the left term ratio, and need only be computed to the precision at which it contributes.
\item \emph{Tail bound.} The number of terms is chosen as the least $N$ for which a rigorous bound for the tail, a geometric series derived from the leading coefficients of $P$, $Q$, $R$, is below the target; the bound is added to the radius.
\end{itemize}

\subsection{The bit-burst algorithm}\label{sec:burst}

Let $t < 2^{-r}$ be an $n$-limb fraction. Write
\[
   t = t_0 + t_1 + \cdots + t_K,
\]
where $t_0$ consists of the leading bits of $t$ down to position $2r$ (roughly), $t_1$ of the next $2r$ bits, $t_2$ of the next $4r$ bits, and so on:
slice $t_k$ is a fraction with about $2^{k} r$ significant bits and satisfies $t_k < 2^{-2^k r}$. Then
\[
   e^{t} = \prod_{k=0}^{K} e^{t_k},
\]
and each factor is the sum of a series of rationals to which binary splitting applies \cite{Brent1976zero}.
Slice $k$ needs about $p/(2^k r)$ terms whose numerators grow by $2^k r$ bits per term, so the integers at the root have about $p$ bits for every slice,
each slice costs $\Oh(\M(p) \log p)$, and the $K = \Oh(\log p)$ slices together $\Oh(\M(p) \log^2 p)$.
The first slices dominate: they have the most terms and hence the deepest trees.

For the sine and cosine, $e^{i t} = \prod_k e^{i t_k}$ with complex factors.
Splitting the complex series of $e^{it_k}$ directly would double the size of all operands. Instead both functions are obtained from a single real tree over the series in $y = t_k^2$:
with the common denominator $Q = \prod_{j \le N} (2j)(2j+1)$,
\[
   \frac{\sin t_k}{t_k} - 1 = \sum_{j \ge 1} \frac{(-y)^j}{(2j+1)!}, \qquad
   \cos t_k - 1 = \sum_{j \ge 1} \frac{(2j+1)\,(-y)^j}{(2j+1)!},
\]
where the second identity is $1/(2j)! = (2j+1)/(2j+1)!$. The two series differ only in the polynomial $P$, so they share $Q$ and $R$ and the second costs two additional products per merge,
about half the work of a second tree. The slice factors are multiplied together as complex numbers with shared transforms (\cref{sec:fftreuse}).

\subsubsection*{A hybrid of binary splitting and series}
Running the cascade to the end is not optimal, because the last slices have very few terms: for them, a series evaluated by rectangular splitting at full precision is cheaper
than a binary splitting whose integers have the full size.
Conversely, a single binary splitting step for the leading slice doubles $r$ for the remaining series, halving its number of terms.
The evaluation of a reduced exponential is therefore organised as a recursion with three outcomes, chosen by the number of terms $\nu = \bits n / r$ that a direct series would need:
\begin{enumerate}
\item if $\nu$ is small, evaluate the series (via $\sinh$ if $\nu$ exceeds a first threshold);
\item if $\nu$ is moderate, perform \emph{one} burst step, $e^t = e^{t_0} \cdot e^{t - t_0}$, and evaluate $e^{t - t_0}$, whose argument is below $2^{-2r}$, recursively;
\item if $\nu$ is very large, run the full cascade, whose slices are independent and can be evaluated in parallel.
\end{enumerate}
This hybrid was introduced in \cite{HoevenJohansson2024}.
Slice boundaries are placed on limb boundaries, so that the slices are read off the limb array without shifting, and all arithmetic around the exact binary splitting
(the division $T/Q$, the products of the slice factors) is limb-ball arithmetic, which yields the error bound at run time.

For the exponential, one burst step is taken from about $500$ to $1000$ terms and the full cascade from about $8000$ to $32000$ terms, the thresholds depending on $r$ (\cref{app:params}).

\subsection{Reuse of transforms in binary splitting}\label{sec:bsplit-fft}

In the upper levels of a splitting tree all products are FFT products, and the savings of \cref{sec:fftreuse} apply in two ways.

\subsubsection*{Shared operands in a merge}
The four products of \cref{lem:merge} form two pairs with a common operand,
\[
   \{T_1 Q_2,\ Q_1 Q_2\} \ \text{share}\ Q_2, \qquad \{R_1 T_2,\ R_1 R_2\}\ \text{share}\ R_1,
\]
so each pair costs five transforms instead of six. The two pairs are also the natural units for running a merge on two threads.

\subsubsection*{Precomputed transforms of the power table}
In the splittings of the bit-burst algorithm, $P(k) = x$ (or $x^2$) is constant, so $R(a, m) = x^{m-a}$ depends only on the length of the left half.
If the recursion always splits at $m = a + \floor{(b-a)/2}$, few distinct lengths occur, the powers can be tabulated (as was already done in Arb),
and each product by a tabulated power can use a transform of that power computed once per tree.

\begin{lemma}\label{lem:lengths}
In a binary splitting of $N$ terms with midpoints $m = a + \floor{(b-a)/2}$, the ranges at any fixed depth have at most two distinct lengths, and these differ by one.
Consequently at most $2 \ceil{\log_2 N}$ distinct powers $x^{m-a}$ occur, and the number of merges using each of them, together with the largest cofactor it is multiplied by,
can be computed from $N$ in $\Oh(\log N)$ operations.
\end{lemma}

\begin{proof}
By induction on the depth: if all ranges at one depth have length $\ell$ or $\ell + 1$, their halves have lengths among
$\floor{\ell/2}$, $\ceil{\ell/2}$, $\floor{(\ell+1)/2}$ and $\ceil{(\ell+1)/2}$, which take at most two consecutive values. Tracking the two lengths and their multiplicities from depth to depth gives the counts.
\end{proof}

With the transforms of the powers stored, each product $x^{s} \cdot T_2$ costs two transforms instead of three.
The analysis in \cite[Section~VII]{HoevenJohansson2024} predicted, in the cost model of that paper, a reduction of the cost of the binary splitting from about
$2\mathsf{P}(n) + \tfrac43\M(n)$ to $\tfrac43\mathsf{P}(n) + \tfrac43\M(n)$, where $\mathsf{P}(n)$ denotes the cost of a balanced product tree with a root of $n$ bits; here the idea is implemented.

A third classical trick, forming the sum $T_1 Q_2 + R_1 T_2$ in transform space to save one inverse transform, turned out to be counterproductive:
exact balls carry no low zero limbs, so $Q_2$ lacks its $2$-adic part (a third of its length for the Chudnovsky series), the two products are aligned differently,
and padding them to a common alignment lengthens every transform by more than the inverse transform saves.

Sharing and precomputation only pay in the FFT range; the implementation applies them from about $150$ to $240$ limbs and limits the stored transforms to about $50$~MB per tree.
According to the FLINT documentation, the shared operands save $6$ to $10\%$ of the time of $\pi$ at $10^5$ to $10^6$ digits ($3\%$ at $10^8$ digits),
and the precomputed powers $8\%$ for the exponential and $4\%$ for the sine and cosine at $10^6$ digits.

\subsection{Table-free kernels}\label{sec:notab}

For a single evaluation at very high precision there is nothing to amortise a precomputation against.
The table-free kernels use the oldest argument reduction of all: halving. The argument is divided by $2^h$, so that it falls below $2^{-r}$ for a small depth $r$,
the reduced function is evaluated by the bit-burst algorithm, and the halving is undone by $h$ squarings for the exponential and by $h$ applications of a duplication formula for the trigonometric functions.
For the latter we use the single-variable form
\[
   g(2\theta) = 2\,g(\theta)\,\bigl(2 - g(\theta)\bigr), \qquad g = 1 - \cos, \qquad \sin x = \sqrt{2g(x) - g(x)^2},
\]
in which every intermediate value is a fraction, each step costs one squaring, and a single square root at the end recovers the sine.

\begin{proposition}\label{prop:notab}
(a) If $\tilde y = y(1 + \eps)$ then $\tilde y^2 = y^2(1 + 2\eps + \eps^2)$.
(b) If $\abs{\tilde g - g} \le \delta$ with $g, \tilde g \in [0, 1]$, then $\abs{2\tilde g(2 - \tilde g) - 2g(2 - g)} \le 4\delta$.
(c) For $g = 1 - \cos x$ with $0 < x \le 1$, an absolute error $\delta$ in $g$ changes $\sqrt{2g - g^2} = \sin x$ by at most $\delta/\tan x + \Oh(\delta^2)$.
\end{proposition}

\begin{proof}
(a) is immediate. (b) The derivative of $2g(2-g)$ is $4(1 - g) \in [0, 4]$ on $[0,1]$. (c) The derivative of $\sqrt{2g - g^2}$ is $(1-g)/\sqrt{2g - g^2} = \cos x/\sin x$.
\end{proof}

Hence $h$ squarings multiply the relative error by $2^h$, and $h$ doublings followed by the square root multiply the absolute error by at most $4^h/\tan x$;
since doubling only occurs for arguments $x \ge 2^{-z-1}$ with $z$ leading zero bits, $h + \log_2 n + 8$ respectively $2h + z + \log_2 n + 8$ guard bits suffice to keep the final error below one ulp.

The implementation takes $h = \max(0, r - z)$ with a depth $r$ of $16$ to $32$ bits.
The table-free kernels are the default above $65536$ limbs, and they also serve short arguments at lower precision (\cref{sec:mptradeoff}).

\subsection{Parallelism}\label{sec:parallel}

Although the benchmarks of this paper are single-threaded, the high-precision code is parallel throughout.
Independent series (the terms of a Machin-like formula, the slices of a bit-burst cascade) run as tasks on separate threads, costliest first.
Within one binary splitting, the two halves of a node run concurrently as long as the exact integers at that node are small compared with the working precision;
near the root, where concurrent halves would double the peak memory, the halves run one after the other and the two pairs of products of each merge are computed on two threads instead, each using the threads of the FFT.
The constants give bit-identical results for any number of threads.
The elementary functions give the same error bounds, but not always the same last bits:
with several threads the threshold for a burst step is lowered, since a slice parallelises well and a series does not,
so that the choice of algorithm may depend on the number of threads.
\space 
\section{Inverse functions}\label{sec:inverse}

Up to $600$ limbs the logarithm and the arctangent have table-based kernels of their own (\cref{sec:tables,sec:bitwise}).
Beyond, they are computed from the forward functions by a single Newton-type step of high order.
This is a choice and not a necessity: the multi-prime reduction of \cref{sec:multiprime} has a direct analogue for the inverse functions,
in which $x$ is divided by a smooth rational number $\prod_j p_j^{c_j}$ close to it (or rotated by a product of Gaussian primes) and the logarithm or the arctangent of the reduced argument is evaluated by its series.
But the series and the bit-burst algorithms for $\log(1+t)$ and $\atan t$ are more expensive than those for $\exp$, $\sin$ and $\cos$, whose terms decrease factorially.
The faster forward functions largely make up for the small overhead of a Newton--Taylor step of high order, and inverting them requires much less code than a second family of high-precision kernels.

\subsection{Newton--Taylor inversion}

\begin{proposition}\label{prop:newton}
For every real $t$ and every $x > 0$,
\begin{equation}\label{eq:nlog}
   -\log x = t - \log(1 + w), \qquad w = x e^{t} - 1 .
\end{equation}
For every real $x$ and $t$ with $\abs{\atan x - t} < \pi/2$,
\begin{equation}\label{eq:natan}
   \atan x = t + \atan w, \qquad w = \frac{x \cos t - \sin t}{x \sin t + \cos t} .
\end{equation}
\end{proposition}

\begin{proof}
$\log(1 + w) = \log x + t$, and $\tan(\atan x - t) = (x - \tan t)/(1 + x \tan t)$, which is the stated $w$ after multiplying numerator and denominator by $\cos t$.
\end{proof}

These identities are exact for \emph{any} $t$; the accuracy of $t$ only determines the size of $w$.
If $t$ approximates $-\log x$ (respectively $\atan x$) with an error below $2^{-p_0}$, then $\abs{w} \lesssim 2^{-p_0}$, and the Taylor series
\[
   \log(1 + w) = \sum_{k=1}^{N} \frac{(-1)^{k+1} w^k}{k} + \Oh(w^{N+1}), \qquad
   \atan w = \sum_{k=0}^{N-1} \frac{(-1)^k w^{2k+1}}{2k+1} + \Oh(w^{2N+1})
\]
gives $p$ bits as soon as $(N+1) p_0 \ge p$, respectively $(2N+1) p_0 \ge p$.
The method is therefore: compute a starting value $t$ at about $p/(N+1)$ (respectively $p/(2N)$) bits, by a table-based kernel or recursively; evaluate the forward function once at full precision;
form $w$; and sum a short series.
This is one step of an iteration of order $N + 1$ (or $2N + 1$) for the equation $e^{-t} = x$ or $\tan t = x$ \cite[Section~4.2]{BZ2010}, \cite{Brent1976zero,Arndt2011}.
Applied recursively to the starting value, it still needs forward evaluations at several precisions, but at about $p, p/q, p/q^2, \ldots$ bits with $q = N + 1$ (respectively $q = 2N$),
whose costs sum to a factor of only about $q/(q-1)$ over the single evaluation at full precision when the cost grows at least linearly with the precision,
where iterating Newton's second-order method needs evaluations at $p, p/2, p/4, \ldots$, which sum to about twice that cost.

The cost beyond the forward evaluation is small.
The number $w$ has only $p - p_0$ significant bits and the $k$-th term of the series is needed to $p - k p_0$ bits, so the powers of $w$ are computed at decreasing precision,
at a total cost equivalent to a few full multiplications for $N \approx 10$.
Since the coefficients have a small common denominator, the series is summed with integer numerators and one division by a single limb.
The starting value costs a forward evaluation at a fraction $1/(N+1)$ of the precision, and recursively a geometric series of such, which adds about $10\%$ for $q \approx 10$.
Altogether an inverse function costs little more than the corresponding forward function: $10$ to $25\%$ more in the measurements of \cref{tab:kern-large}.

For the arctangent the computation of $w$ involves a division, but its numerator has cancelled $p_0$ bits, so the division is performed at $p - p_0$ bits.
All arithmetic around the forward function is limb-ball arithmetic: the cancellation in $x e^t - 1$, the error of the forward kernel, and the tail of the series are carried by the radii,
and the result is checked against a small bound.

In the implementation, $N$ grows from $6$ to $12$ for the logarithm and from $3$ to $6$ for the arctangent as the precision increases (\cref{app:params}).
The starting value comes from the bitwise kernel up to $512$ limbs and from the same method recursively above;
the forward functions are the multi-prime kernels at one guard limb.

\begin{remark}[Forward functions at very high precision]\label{rem:invfwd}
Above $65536$ limbs the default exponential, sine and cosine are table-free (\cref{sec:mptradeoff}), but the Newton--Taylor logarithm and arctangent in the version described here
continue to call the multi-prime kernels, and hence to compute the logarithms of 13 primes or the arguments of 32 Gaussian primes on their first call at a new precision.
This is an inconsistency of the present code and not a design decision.
The intended rule is that from some threshold on the inverse functions, too, use the table-free forward kernels, which need no constants other than $\pi$ and $\log 2$,
up to the precision at which the AGM takes over for the logarithm (\cref{sec:agm}).
Whether this threshold should be the $65536$ limbs of the forward functions or a higher one is open: the Newton--Taylor step needs its forward function only once at full precision,
and the inverse functions may be used differently from the forward ones. \Cref{sec:bench-inv} gives the measurements that bear on the question.
\end{remark}

\section{The arithmetic-geometric mean}\label{sec:agm}

The AGM of two positive numbers is the common limit of $a_{k+1} = (a_k + b_k)/2$, $b_{k+1} = \sqrt{a_k b_k}$.
It converges quadratically, and it is connected to the logarithm through elliptic integrals; this yields the algorithms with the best known asymptotic complexity, $\Oh(\M(n) \log n)$,
for $\pi$, $\log$ and (by Newton's method) $\exp$ \cite{Brent1976jacm,Salamin1976,BorweinBorwein1987}.

\subsection{Computing the AGM}

Each iteration costs one multiplication and one square root at full precision, and about $\log_2 p$ iterations are needed once the two numbers are close.
The last few iterations can be replaced by a short series.

\begin{theorem}\label{thm:agm}
Let $a \ge b > 0$ and $z = (a - b)/(a + b)$. Then
\[
   \agm(a, b) = \frac{a + b}{2} \Bigl( 1 - \sum_{j \ge 1} c_j z^{2j} \Bigr),
\]
where the $c_j$ are the coefficients of $1/\hF21(\tfrac12, \tfrac12; 1; x) = 1 - \sum_{j \ge 1} c_j x^j$, that is
$c_1 = \tfrac14$, $c_2 = \tfrac{5}{64}$, $c_3 = \tfrac{11}{256}$, $c_4 = \tfrac{469}{16384}$, \ldots\,.
They satisfy $c_j \ge 0$ and $\sum_{j \ge 1} c_j = 1$, so that for every $m \ge 1$
\[
   0 \le \sum_{j \ge m} c_j z^{2j} \le z^{2m} .
\]
\end{theorem}

\begin{proof}
By homogeneity, $\agm(a,b) = \frac{a+b}{2} \agm(1 + z, 1 - z)$, and Gauss's formula $1/\agm(1+z, 1-z) = \frac{2}{\pi} K(z) = \hF21(\frac12, \frac12; 1; z^2)$ \cite{BorweinBorwein1987} gives the expansion.
The coefficients $u_k = \binom{2k}{k}^2 16^{-k}$ of $\hF21(\tfrac12,\tfrac12;1;x)$ are positive and log-convex, since $u_{k+1}/u_k = ((2k+1)/(2k+2))^2$ increases with $k$.
By Kaluza's theorem \cite{Kaluza1928}, the reciprocal of a power series with positive log-convex coefficients has nonpositive coefficients beyond the constant term; hence $c_j \ge 0$.
Since $\hF21(\tfrac12,\tfrac12;1;x) \to \infty$ as $x \to 1^-$, the reciprocal tends to $0$, and by monotone convergence $\sum_j c_j = 1$.
The tail estimate follows from $z^{2j} \le z^{2m}$ for $j \ge m$.
\end{proof}

Thus the iteration can stop as soon as $z^2 < 2^{-p/m}$, and the remaining $\log_2 m + \Oh(1)$ iterations are replaced by $m - 1$ terms of the series,
in which the $j$-th term is needed only to a relative precision of $p(1 - j/m)$ bits.
The $c_j$ are dyadic rationals, so the series is summed with integer coefficients and a final shift.
If the inputs are too inaccurate for the iteration to make progress, the enclosure $b \le \agm(a,b) \le a$ is returned.

The implementation uses the order $m = 8$ below $1024$ limbs and $m = 12$ above. The cost is flat for $8 \le m \le 16$,
and $3$ to $5\%$ lower than with the order $m = 5$ used by FLINT~3.6.

\subsection{Logarithm and exponential by the AGM}

The classical AGM logarithm uses the asymptotic formula $\log s = \pi/(2\agm(1, 4/s)) + \Oh(s^{-2} \log s)$, which requires scaling the argument up to $s > 2^{p/2}$
and hence $\log_2 p$ additional iterations in which the two numbers are far apart.
The formula of Sasaki and Kanada \cite{SasakiKanada1982} is exact and lets one trade these iterations for a few terms of theta series:
\begin{equation}\label{eq:sk}
   \log\frac{1}{q} = \frac{\pi}{\agm\bigl(\theta_2(q)^2,\, \theta_3(q)^2\bigr)}, \qquad
   \theta_2(q) = 2 q^{1/4} \sum_{k \ge 0} q^{k(k+1)}, \quad \theta_3(q) = 1 + 2 \sum_{k \ge 1} q^{k^2},
\end{equation}
for $0 < q < 1$.
(With $k = \theta_2^2/\theta_3^2$ and $K$, $K'$ the complete elliptic integrals of modulus $k$ and of the complementary modulus, $\agm(1, k) = \pi/(2K')$, $K = \tfrac{\pi}{2} \theta_3^2$ and $q = e^{-\pi K'/K}$ \cite{BorweinBorwein1987}; combining these gives \eqref{eq:sk}.)
For $x \in [1/2, 1)$ we take $q = (x 2^{-e})^4$, which makes $q^{1/4}$ rational in $x$:
\[
   -\log x = \frac{\pi/4}{\agm\bigl(4 \rho^2 S^2,\ \theta_3(q)^2\bigr)} - e \log 2, \qquad \rho = x 2^{-e}, \quad S = \sum_{k \ge 0} q^{k(k+1)} .
\]
With $e = \ceil{p/(4(N+1)^2)}$, the terms beyond $q^{N^2}$ and $q^{N(N+1)}$ are below $2^{-p}$, and the exponents of the two series merge into the sequence $\floor{j^2/4}$,
whose consecutive differences are $\floor{j/2}$, so the two series together cost about one multiplication per term, at decreasing precision.
The first AGM step needs no square root because $\theta_2^2 \theta_3^2 = (2 \rho S \theta_3)^2$.

The exponential is then obtained by one Newton--Taylor step in the other direction:
from $y_0 \approx e^x$ at $p/(N+1)$ bits, $e^x = y_0\, e^{d}$ with $d = x - \log y_0$ computed by the AGM, and $e^d$ from $N$ terms of its Taylor series.

Asymptotically these algorithms beat the bit-burst algorithm by a factor $\log n$. In practice the constant matters:
an AGM logarithm costs on the order of $2 \log_2 p$ iterations, each a multiplication and a square root, and up to very high precision this is more than the cost of
the Newton--Taylor logarithm over an exponential computed with tables.
\Cref{sec:bench-agm} locates the crossovers.

In the implementation the logarithm \eqref{eq:sk} uses $N = 4$ theta terms (the cost is flat for $1 \le N \le 6$).
The AGM exponential computes $y_0$ by the table-free kernel, and $\log y_0$ by the classical formula with the rigorous remainder bound $64(\log s + 8)/s^2$.
Neither is used by the default dispatch of the elementary functions. The AGM exponential serves where a single exponential at very high precision is needed,
for instance in the Hardy--Ramanujan--Rademacher formula for the partition function.

\subsection{An AGM for the arctangent, and why it is not used}\label{sec:agm-atan}

The AGM is implemented for the logarithm, and through it for the exponential, but not for the inverse trigonometric or the trigonometric functions.
This is a considered omission, and since one of the two possible algorithms does not seem to be stated explicitly in the literature, we describe both and account for their costs.

\subsubsection*{The complex AGM}
The classical route is $\atan x = \Im \log(1 + ix)$, with the logarithm computed by the AGM in complex arithmetic \cite{Brent1976jacm,BZ2010}:
with $s = 2^m (1 + ix)$ and $m \approx p/2$, $\log s = \pi / (2 \agm(1, 4/s)) + \Oh(\abs{s}^{-2} \log \abs{s})$, where the complex AGM takes the square root that is closer to the arithmetic mean.
Every step is a complex multiplication and a complex square root.
With a three-multiplication complex product and the square root computed from $\abs{z}$, a step costs $3\mathsf{M} + 2\mathsf{S} + 2\mathsf{R} + \mathsf{D}$ real operations
(multiplications, squarings, square roots and a division at full precision), or $5\mathsf{M} + 2\mathsf{S} + \mathsf{R} + \mathsf{R}^{-}$ with a reciprocal square root.
The sine and cosine would then be obtained by a Newton iteration on this complex logarithm.

\subsubsection*{A real AGM through the integral of the third kind}
AGM-like iterations for the arctangent in real arithmetic are classical: Borchardt's algorithm and its accelerations by Carlson \cite{Carlson1972} have the form of an AGM with the two updates performed in sequence.
They converge only linearly, because they are in essence repeated angle halving, $\cos(\theta/2) = \sqrt{(1 + \cos\theta)/2}$.
The quadratic convergence of the true AGM comes from the squaring of the nome $q \mapsto q^2$ under Landen's transformation,
and in the logarithm algorithm the argument is encoded in the modulus $k' \approx 4/s$ of an elliptic integral.
An angle cannot be encoded in this way in real arithmetic: the nome of a real modulus is real, so that a real iteration in which the argument enters through the modulus can only produce logarithms.
The way around the obstruction is to keep the modulus as an auxiliary quantity driven towards the degenerate value $k = 1$, and to let the argument enter through a second parameter.
The complete elliptic integral of the third kind with a negative characteristic,
\[
   \Pi(-x^2, k) = \int_0^{\pi/2} \frac{d\theta}{(1 + x^2 \sin^2\theta) \sqrt{1 - k^2 \sin^2\theta}},
\]
does this: its integrand has a pair of complex conjugate poles at $\sin\theta = \pm i/x$, whose residues contribute the imaginary part of a logarithm, that is, an arctangent.

\begin{proposition}\label{prop:atan-agm}
Let $x > 0$, $0 < k' < 1$ and $k = \sqrt{1 - k'^2}$. Define $a_0 = 1$, $g_0 = k'$, $p_0 = \sqrt{1 + x^2}$, $Q_0 = 1$ and, for $j \ge 0$,
\begin{equation}\label{eq:pi-agm}
   a_{j+1} = \frac{a_j + g_j}{2}, \quad g_{j+1} = \sqrt{a_j g_j}, \quad
   p_{j+1} = \frac{p_j^2 + a_j g_j}{2 p_j}, \quad
   Q_{j+1} = \frac{Q_j}{2} \cdot \frac{p_j^2 - a_j g_j}{p_j^2 + a_j g_j} .
\end{equation}
Then, with $M = \agm(1, k')$,
\[
   \atan x = \frac{\pi x}{4 M} \Bigl( 2 - \sum_{j \ge 0} Q_j \Bigr) + \rho, \qquad 0 \le \rho \le \frac{x\, k'^2}{k} \log\frac{2}{k'} .
\]
\end{proposition}

\begin{proof}
Write $s = \sin\theta$, $c = \cos\theta$ and $\Delta = \sqrt{1 - k^2 s^2}$. Since $(1 + x^2)/(1 + x^2 s^2) - 1 = x^2 c^2 / (1 + x^2 s^2)$,
\[
   (1 + x^2)\, \Pi(-x^2, k) - K(k) = x^2 \int_0^{\pi/2} \frac{c^2}{(1 + x^2 s^2)\, \Delta} \, d\theta =: x^2 I(k) .
\]
For $k = 1$ we have $\Delta = c$ and $I(1) = \int_0^1 ds / (1 + x^2 s^2) = \atan(x)/x$.
For $k < 1$, $\Delta \ge c$, hence $I(k) \le I(1)$, and from $1/c - 1/\Delta = k'^2 s^2 / (c \Delta (\Delta + c))$ and $\Delta (\Delta + c) \ge \Delta^2$,
\[
   0 \le I(1) - I(k) \le k'^2 \int_0^{\pi/2} \frac{c}{\Delta^2} \, d\theta = k'^2 \int_0^1 \frac{ds}{1 - k^2 s^2} = \frac{k'^2}{k} \atanh k = \frac{k'^2}{k} \log\frac{1 + k}{k'} .
\]
On the other hand, Gauss's formula $K(k) = \pi/(2M)$ and the AGM algorithm for the integral of the third kind \cite[\S 19.8(i)]{DLMF}, which for a characteristic $\alpha^2 < 1$ reads
\[
   \Pi(\alpha^2, k) = \frac{\pi}{4 M} \Bigl( 2 + \frac{\alpha^2}{1 - \alpha^2} \sum_{j \ge 0} Q_j \Bigr)
\]
with the sequences \eqref{eq:pi-agm} started at $p_0^2 = 1 - \alpha^2$, give for $\alpha^2 = -x^2$
\[
   (1 + x^2)\, \Pi(-x^2, k) - K(k) = \frac{\pi}{4M} \Bigl( 2 (1 + x^2) - x^2 \sum_j Q_j \Bigr) - \frac{\pi}{2M} = \frac{\pi x^2}{4M} \Bigl( 2 - \sum_j Q_j \Bigr) .
\]
Dividing by $x$ and combining the two expressions for $x^2 I(k)$ gives the claim with $\rho = x (I(1) - I(k))$.
\end{proof}

Taking $k' = 2^{-e}$ with $e \approx p/2$ makes $\rho < 2^{-p}$.
The sequence $p_j$ is a Newton iteration for $\sqrt{a_j g_j}$ and converges to $M$ along with $a_j$ and $g_j$, so that the factors $(p_j^2 - a_j g_j)/(p_j^2 + a_j g_j)$ and with them the $Q_j$ tend to zero quadratically
once the three sequences are close; as for the logarithm this takes about $\log_2 e$ steps of the initial phase and $\log_2 p$ steps of the quadratic phase, $2 \log_2 p$ in all, one more than the complex AGM at the same precision.
The quantity $2 - \sum_j Q_j = 2 \atan(x)/(x K(k)) + \Oh(k'^2)$ is of order $1/e$, so that about $\log_2 e$ bits are lost to cancellation.
Three observations make the iteration cheaper than it looks.

\begin{itemize}
\item \emph{One reciprocal per step.} Since $p_j^2 + a_j g_j = 2 p_j p_{j+1}$, the factor in \eqref{eq:pi-agm} equals $p_j/p_{j+1} - 1$. With $W_j = Q_j p_j$ and $v_j = 1/(2 p_j)$, a step becomes
\[
   p_{j+1} = (p_j^2 + a_j g_j)\, v_j, \qquad y_j = W_j v_j, \qquad W_{j+1} = y_j\, (p_j - p_{j+1}),
\]
with $Q_j = 2 y_j$: one squaring, one reciprocal and three multiplications, two of which share the operand $v_j$, in addition to the multiplication and the square root of the AGM itself.
\item \emph{No AGM limit and no $\pi$.} Because $K(k) = \log(4/k') + \Oh(k'^2 \log(1/k'))$, the factor $\pi/(2M)$ can be replaced by $(e + 2) \log 2$ at the cost of a relative error $\Oh(k'^2)$:
\[
   \atan x \approx \frac{x\, (e + 2) \log 2}{2} \Bigl( 2 - \sum_j Q_j \Bigr) .
\]
Only the sum of the $Q_j$ is then needed, and the step $j$ can be performed at the precision that $Q_j$ leaves, which saves about one full step.
\item \emph{The AGM chain does not depend on $x$.} The argument enters only through $p_0 = \sqrt{1 + x^2}$. The numbers $a_j g_j$ for $\agm(1, 2^{-e})$ are constants for a given precision, like $\pi$ or $\log 2$,
and caching them removes the square root and one multiplication from every step. The complex AGM has no counterpart, since its whole chain depends on the argument.
\end{itemize}

\begin{algorithm}[t]
\caption{Arctangent by the AGM for the integral of the third kind}\label{alg:atan-agm}
\begin{algorithmic}[1]
\Require $x \in (0, 1]$, a precision $p$; optionally the chain $c_j = a_j g_j$ of $\agm(1, 2^{-e})$, $e = \ceil{p/2} + \Oh(1)$.
\Ensure An approximation of $\atan x$ with error $\Oh(2^{-p})$.
\State $p_0 \gets \sqrt{1 + x^2}$; \quad $W \gets p_0$; \quad $\Sigma \gets 0$; \quad $a \gets 1$; \quad $g \gets 2^{-e}$ \Comment{working precision $p + 2 \log_2 p + \Oh(1)$}
\Repeat
   \State $c \gets a g$ \Comment{or the cached $c_j$}
   \State $v \gets 1/(2 p_0)$; \quad $p_1 \gets (p_0^2 + c)\, v$; \quad $y \gets W v$
   \State $\Sigma \gets \Sigma + 2 y$; \quad $W \gets y\, (p_0 - p_1)$; \quad $p_0 \gets p_1$
   \State $a \gets (a + g)/2$; \quad $g \gets \sqrt{c}$ \Comment{not needed with a cached chain}
\Until{$\abs{W} < 2^{-p}$}
\State \Return $\tfrac12\, x\, (e + 2) \log 2 \cdot (2 - \Sigma)$
\end{algorithmic}
\end{algorithm}

We have not found \cref{alg:atan-agm} stated as an algorithm for the arctangent in the literature, although its ingredients are classical
(the AGM for $\Pi$ is in the standard references \cite{DLMF,BorweinBorwein1987}, and the degeneration at $k \to 1$ is that of Heuman's lambda function); it may well be folklore.

\subsubsection*{Operation counts}
Per step, \cref{alg:atan-agm} costs $4\mathsf{M} + \mathsf{S} + \mathsf{I} + \mathsf{R}$ (with a reciprocal $\mathsf{I}$), and $3\mathsf{M} + \mathsf{S} + \mathsf{I}$ with a cached chain,
against $3\mathsf{M} + 2\mathsf{S} + 2\mathsf{R} + \mathsf{D}$ for the complex AGM and $\mathsf{M} + \mathsf{R}$ for the real AGM of the logarithm.
With the relative costs measured in FLINT's limb-ball arithmetic between $10^3$ and $2 \cdot 10^5$ limbs for the experiment reported in \cref{sec:bench-agm}
($\mathsf{S} \approx 0.7\,\mathsf{M}$, $\mathsf{I} \approx \mathsf{D} \approx 1.9\,\mathsf{M}$, $\mathsf{R} \approx 2.5\,\mathsf{M}$)
this is about $9\,\mathsf{M}$ per step, $5.6\,\mathsf{M}$ with a cached chain, $11\,\mathsf{M}$ for the complex AGM and $3.5\,\mathsf{M}$ for the logarithm.
In an idealised FFT model with full reuse of transforms and Harvey's constants $\mathsf{I} = \tfrac{13}{9} \mathsf{M}$ and $\mathsf{R} = \tfrac43 \mathsf{M}$ for power series \cite{Harvey2011}, the real and the complex iteration come within ten per cent of each other,
and the real advantage that remains is the cached chain.
So the real iteration improves on the complex AGM by a constant factor, about $1.3$, or $2$ with the cached chain;
but even its argument-dependent part alone, at about $5.6\,\mathsf{M}$ per step, costs more than a whole step of the logarithm,
which moreover saves some nine steps through the theta-function start \eqref{eq:sk} and the series finish of \cref{thm:agm}.
An arctangent by the AGM therefore costs two to three times as much as a logarithm by the AGM, and the logarithm itself only catches up with the Newton--Taylor step near $10^7$ bits (\cref{sec:bench-agm}).
The measurements in \cref{sec:bench-agm} confirm that the crossover for the arctangent, if the trend continues, lies beyond any precision that can be reached in practice;
the sine and cosine, which would need a further Newton inversion in complex arithmetic, are further away still.
This is why FLINT provides the AGM only for the logarithm and the exponential.
\space 
\section{Constants}\label{sec:constants}

The argument reductions need $\pi$ and $\log 2$ at every precision, and the multi-prime kernels need the logarithms of the first primes and the arguments of the first Gaussian primes.
All of these are computed with the binary splitting engine of \cref{sec:bsplit}.

\subsection{\texorpdfstring{$\pi$}{pi} and \texorpdfstring{$\log 2$}{log 2}}\label{sec:pi}

For $\pi$ we use the series of the Chudnovsky brothers \cite{ChudnovskyChudnovsky1988},
\[
   \frac{1}{\pi} = 12 \sum_{k=0}^{\infty} \frac{(-1)^k (6k)!\, (13591409 + 545140134\,k)}{(3k)!\,(k!)^3\, 640320^{3k + 3/2}},
\]
which adds $47.1$ bits per term; the sum is divided by one square root.
For $\log 2$ we use a Ramanujan-type series found by Zuniga \cite{Zuniga2025a},
\begin{equation}\label{eq:log2}
   \log 2 = \frac{1}{2160} \sum_{k=0}^{\infty} (1497 + 1794\,k) \prod_{j=1}^{k} \frac{j\,(2j-1)}{216\,(6j+1)(6j+5)},
\end{equation}
whose terms decrease like $3888^{-k}$, that is by $11.92$ bits per term.
In the form required by \cref{sec:bsplit} this is $R(k) = k(2k-1)$, $Q(k) = 216(6k+1)(6k+5)$ and $P(k) = (1497 + 1794k) R(k)$.
The speed of a series in binary splitting is governed by the ratio between the growth of the integers per term and the number of bits gained per term,
and for \eqref{eq:log2} this ratio is better than for the classical Machin-like combinations of $\atanh$ series.
Methods based on the AGM have a better asymptotic complexity for $\pi$ but are slower in practice (\cref{sec:bench-agm}).

\subsection{Logarithms of primes and arguments of Gaussian primes}\label{sec:machin}

A set of logarithms $\log p_1, \ldots, \log p_k$ is computed simultaneously from a \emph{Machin-like formula} \cite{Arndt2011}
\[
   \log p_i = \frac{1}{\delta} \sum_{j=1}^{k} c_{ij} \atanh\frac{1}{x_j}, \qquad 1 \le i \le k,
\]
with an integer matrix $(c_{ij})$, a common denominator $\delta$ and integers $x_j$ that are as large as possible.
Such a formula exists whenever the numbers $x_j^2 - 1$ factor over $\{p_1, \ldots, p_k\}$ and the matrix of exponents in
$(x_j + 1)/(x_j - 1) = \prod_i p_i^{e_{ji}}$ is invertible, since $2\atanh(1/x) = \log((x+1)/(x-1))$.
For example, with $x = 31, 49, 161$,
\[
  \log 2 = 14 \atanh\tfrac{1}{31} + 10 \atanh\tfrac{1}{49} + 6 \atanh\tfrac{1}{161},
\]
and similarly for $\log 3$ and $\log 5$ with the coefficients $(22, 16, 10)$ and $(32, 24, 14)$.
For a given set of primes there are finitely many integers $x$ with $x^2 - 1$ smooth over the set; they were enumerated for the primes below $100$ by Luca and Najman \cite{LucaNajman2011},
so that optimal sets can be found by exhaustive search, as measured by Lehmer's criterion $\sum_j 1/\log_{10} x_j$ \cite{Lehmer1938,Todd1949,Johansson2022multiprime}.
The arguments of Gaussian primes are obtained in the same way from $\atan(1/x_j)$ with $x_j^2 + 1$ smooth over the norms.
The $k$ series are independent and can be evaluated in parallel.

Each term is the logarithm of a rational number close to one, $2\atanh(1/x) = \log(u/v)$ with $u/v = (x+1)/(x-1)$, and can be evaluated either by the Taylor series of
$\atanh$ or by the general form of the series \eqref{eq:log2} \cite{Zuniga2025a}: for $u > v > 0$,
\[
   \log\frac{u}{v} = \sum_{n=1}^{\infty} \rho^n\, \frac{\alpha n + \beta}{\gamma\, n(2n-1)}\, \frac{(1)_n (\tfrac12)_n}{(\tfrac16)_n (\tfrac56)_n},
   \qquad \rho = \frac{(u-v)^6}{108\, u^2 v^2 (u+v)^2},
\]
with $\alpha = -2(u+v)(u^2 - 14uv + v^2)(u^2 + 4uv + v^2)$, $\beta = (u+v)^3(u^2 - 8uv + v^2)$ and $\gamma = 2(u-v)^5$.
In terms of $x$, $\rho = 4/(27 x^2 (x^2-1)^2)$: one term gains $6 \log_2 x + 2.75$ bits, as much as three terms of the Taylor series and a little more.
What matters in binary splitting is how much the integers grow per term \emph{in excess} of the bits gained:
about $\log_2 (2n)$ bits at the $n$-th term against $2 \log_2 x$ bits gained for the Taylor series, and about $2 \log_2 n + 1$ against $6 \log_2 x + 2.75$ for Zuniga's series,
which is relatively two thirds as much. The gain is largest for small $x$, and the longer terms make the series slower at low precision. The same series with complex conjugate $u, v$ gives arctangents \cite{Zuniga2025b}.

Machin-like sets are stored for every number of primes from $4$ to $32$ (from $3$ for the Gaussian primes) and for $40$ and $48$.
The sets were found with the search of \cite{JohanssonMachin}; those for small sizes were already used in FLINT~3.6.
For an argument of $b$ bits Zuniga's series is used from a precision of about $b^2/2$ limbs, and the Taylor series below.

\subsection{Caching floors}\label{sec:cache}

The reductions request these constants at precisions that typically grow during a computation, and from several threads.
They are stored as floors, which makes a single cache entry serve all smaller precisions.

\begin{lemma}\label{lem:nest}
For real $c \ge 0$ and integers $0 \le n \le N$, $\floor{c B^n} = \floor{\floor{c B^N} / B^{N-n}}$.
\end{lemma}

\begin{proof}
For real $y$ and an integer $q \ge 1$, $\floor{\floor{y}/q} = \floor{y/q}$; take $y = cB^N$ and $q = B^{N-n}$.
\end{proof}

Hence the $n$-limb floor is read off the top limbs of the cached $N$-limb floor, and, importantly, its value does not depend on the precision at which the cache entry happened to be computed:
results are reproducible regardless of the history of the process.
A floor is extracted from a ball computed with a few guard limbs, and the computation is repeated with more guard limbs in the (rare) event that the ball contains an integer multiple of $B^{-N}$;
for an irrational constant this terminates.
The same holds for the tables of $\log(1 + 2^{-i})$ and $\atan(2^{-i})$ of \cref{sec:bitwise}.

The caches are shared by all threads and lock-free for readers. A request beyond the current entry builds a larger one, at $1.5$ times the requested size,
so that a sequence of growing requests costs only a constant factor more than the last, and publishes it atomically; the old entry stays valid for threads that still hold it.
Floors of $\pi/4$, $\log 2$, $2/\pi$ and $1/\log 2 - 1$ are also stored statically to $64$ limbs, and those of the logarithms and arguments of the first $13$ primes and Gaussian primes to $4608$ bits,
so that the elementary functions up to $8$ limbs touch no run-time table at all.
The constants of \code{arb}, including Euler's constant, Catalan's constant and $\zeta(3)$, are computed by the same binary splitting engine.

\space 
\section{Roots of unity}\label{sec:unitroots}

The numbers $\cos(\pi R/Q)$ and $\sin(\pi R/Q)$, the real and imaginary parts of the roots of unity, are needed throughout computational number theory:
for Dirichlet characters, Gauss sums and discrete Fourier transforms, for theta functions and modular forms, and for the conjugates of cyclotomic numbers.
They are values of the cosine and sine at arguments that are known exactly, and they could be computed by the kernels of the preceding sections applied to an enclosure of $\pi R/Q$.
But they are also algebraic numbers, and an algebraic number can be computed by a Newton-type iteration at a cost of $\Oh(\M(n))$ for a fixed equation, without the factor $\log n$ or $\log^2 n$ of a transcendental function.
FLINT~3.6 used this for odd denominators up to $1000$ at sufficiently high precision (from $1500 + 150\,Q$ bits), by refining a root of the minimal polynomial of the cosine,
at a cost per step proportional to the degree of that polynomial and hence to $Q$; even denominators were reduced by half-angle formulas.
The new implementation uses an iteration that needs neither the minimal polynomial nor a division, and whose cost grows only logarithmically with the denominator.

\subsection{The Chebyshev step}

Let $\varphi^* = \pi R/Q \in (0, \pi/2)$ with $\gcd(R, Q) = 1$, and $x^* = \cos\varphi^*$.
In terms of the Chebyshev polynomials $T_k(\cos\varphi) = \cos(k\varphi)$, the number $x^*$ is a root of $T_Q(x) - (-1)^R$, and a simple root of the Chebyshev polynomial of the second kind $U_{Q-1}$.
Rather than solving one of these equations by Newton's method, which would require a derivative and a division, we use the fact that the error of an approximation can be recovered exactly from two values of Chebyshev polynomials.

\begin{theorem}[Chebyshev step]\label{thm:chebyshev}
Let $x_0 = \cos\varphi_0$ with $\varphi_0 = \varphi^* + \delta$ and $\abs{Q \delta} < \pi/2$, and let $\eps = (-1)^R$. Put
\[
   C = T_Q(x_0), \qquad A = x_0\, T_Q(x_0) - T_{Q+1}(x_0), \qquad a = \eps A, \qquad y = 1 - C^2 .
\]
Then, with $b = 1/Q$,
\begin{equation}\label{eq:chebstep}
   x^* = x_0 + x_0\, G(y) + \frac{a}{Q}\, F(y), \qquad
   G(y) = \hF21\bigl(-\tfrac b2, \tfrac b2; \tfrac12; y\bigr) - 1, \quad
   F(y) = \hF21\bigl(\tfrac{1-b}{2}, \tfrac{1+b}{2}; \tfrac32; y\bigr) .
\end{equation}
\end{theorem}

\begin{proof}
We have $C = \cos(Q\varphi^* + Q\delta) = \eps \cos(Q\delta)$, and
\[
   A = \cos\varphi_0 \cos(Q\varphi_0) - \cos((Q+1)\varphi_0) = \sin\varphi_0\, \sin(Q\varphi_0) = \eps\, s_0\, \sigma
\]
with $s_0 = \sin\varphi_0$ and $\sigma = \sin(Q\delta)$, so that $a = s_0 \sigma$ and $y = \sigma^2$.
Now $x^* = \cos(\varphi_0 - \delta) = x_0 \cos\delta + s_0 \sin\delta$, and $\delta = b \asin\sigma$ on the principal branch because $\abs{Q\delta} < \pi/2$.
The classical expansions
\[
   \cos(b \asin \sigma) = \hF21\bigl(-\tfrac b2, \tfrac b2; \tfrac12; \sigma^2\bigr), \qquad
   \sin(b \asin \sigma) = b\, \sigma\, \hF21\bigl(\tfrac{1-b}{2}, \tfrac{1+b}{2}; \tfrac32; \sigma^2\bigr)
\]
give $x_0 \cos\delta = x_0 (1 + G(y))$ and $s_0 \sin\delta = s_0 \sigma\, b\, F(y) = (a/Q)\, F(y)$.
\end{proof}

The identity \eqref{eq:chebstep} is exact: it is not one step of an iteration of some fixed order, but a convergent expansion of the correction in powers of $y = \sin^2(Q\delta)$.
If $x_0$ is accurate to $e$ bits, then $\abs{\sigma} \approx Q\, 2^{-e}$ up to the conditioning $1/\sin\varphi^*$, and $y \approx Q^2 2^{-2e}$;
truncating the two series after the terms in $y^{J}$ leaves an error of order $y^{J+1} = \sigma^{2J+2}$, so that the step has order $r = 2J + 2$: about $r/2$ terms of each series are needed for a step of order $r$.
No division and no square root occurs: $s_0 = \sqrt{1 - x_0^2}$ enters only through the products $a = s_0 \sigma$ and $y = \sigma^2$, which are polynomials in $x_0$.

\subsubsection*{The ladder}
The pair $(T_Q(x_0), T_{Q+1}(x_0))$ is computed by the doubling formulas for $V_k = 2 T_k$,
\[
   V_{2k} = V_k^2 - 2, \qquad V_{2k+1} = V_k V_{k+1} - V_1,
\]
in a Montgomery ladder that maintains $(V_k, V_{k+1})$ along the bits of $Q$: one squaring and one multiplication per bit.
(For odd $Q = 2k+1$ the last doubling and the product $x_0 T_Q$ are replaced by $V_Q = V_k V_{k+1} - V_1$ and $A = (V_k - V_{k+1})(V_k + V_{k+1})/4$.)
Since $x_0$ is a short number, of about $n/r$ limbs for a step of order $r$, the first $\log_2 r$ doublings are short products.
The absolute error of the pair grows by at most two bits per doubling, which is covered by $2 \log_2 Q$ guard bits.

\subsubsection*{The series}
The coefficients of $G(y) = \sum_{j \ge 1} c_j y^j$ and $F(y) = \sum_{j \ge 0} f_j y^j$ satisfy
\[
   c_1 = -\frac{1}{2Q^2}, \quad \frac{c_{j+1}}{c_j} = \frac{4 j^2 Q^2 - 1}{2 Q^2 (j+1)(2j+1)}, \qquad
   f_0 = 1, \quad \frac{f_{j+1}}{f_j} = \frac{(2j+1)^2 Q^2 - 1}{2 Q^2 (2j+3)(j+1)} .
\]
Both ratios are positive and less than one: the $c_j$ are negative and decrease in magnitude from $1/(2Q^2)$, and the $f_j$ are positive and decrease from $1$.
Hence for $\abs{y} \le \tfrac12$ the tails after the term in $y^J$ are bounded by $\abs{y}^J/Q^2$ and $2 \abs{y}^J$ respectively.
In the variable $z = y/(4Q^2)$ both series have integer coefficients over the common denominators $m!\,(2m-1)!!$ and $m!\,(2m+1)!!$ for $m$ terms;
a term therefore costs one multiplication of the running power of $z$ by a one-word integer, and each series ends with one division by a word.
The powers of $z$ are shared between the two series and are computed at decreasing precision.

\subsubsection*{The recursion}
To obtain $x^*$ to $p$ bits with a step of order $r$, the approximation $x_0$ is needed to about
\[
   e = \frac{p + (r - 1) \log_2 (Q/\sin\varphi^*)}{r} + \Oh(1)
\]
bits; it is computed recursively by the same method, or by the general kernel as soon as that is cheaper at the precision of the level.
The whole computation is carried out in ball arithmetic. The radius obtained at one level is used only as the rigorous bound from which the next level verifies the branch condition $\abs{Q\delta} < \pi/2$:
if $\abs{x_0 - x^*} \le \rho$ with $\rho \le \min(s^2/8, s/Q)$, where $s = \sin\varphi^*$, then the condition holds.
The midpoint of the ball is then truncated to $e$ bits and taken as an exact $x_0$, which keeps the operands of the ladder short.

The cost is dominated by the ladder: about $(\log_2 Q - \log_2 r)\,(\mathsf{S} + \mathsf{M})$ at full precision, plus about $3\,\M(n)$ for the series at order $12$, plus the cost of the starting value at $n/r$ limbs.
For bounded $Q$ this is $\Oh(\M(n))$, and in general $\Oh(\M(n) \log Q)$, against $\Oh(\M(n) \log^2 n)$ for the bit-burst evaluation of the cosine.
The companion value follows from one square root, $\sin\varphi^* = \sqrt{1 - x^{*2}}$; of the two numbers $\cos(\pi t/q)$ and $\sin(\pi t/q) = \cos(\pi (q - 2t)/(2q))$, the one with the smaller denominator is computed by the iteration.

\begin{remark}
The obvious alternative is to compute the root of unity itself, as the $Q$-th root $w = e^{-i\varphi^*}$ of $\eps$, by the high-order Newton--Taylor step $w = w_0 (1 - u)^{-1/Q}$, $u = 1 - \eps w_0^Q$, familiar from real $Q$-th roots.
The power $w_0^Q$ costs a complex squaring per bit of $Q$ and a complex multiplication per nonzero bit, where the ladder has one real squaring and one real multiplication per bit.
In the same ball arithmetic the complex iteration was measured to be $1.4$ to $2$ times slower than the Chebyshev iteration together with its square root, even for $Q = 5$.
\end{remark}

\subsection{Square roots, half angles, and the choice of method}

Some denominators have cheaper expressions.
For $Q \le 6$ and $Q \in \{8, 10, 12\}$ the values are $\tfrac12$, $\tfrac{\sqrt2}{2}$, $\tfrac{\sqrt5 + 1}{4}$, $\tfrac{\sqrt3}{2}$ or simple quadratic expressions in such numbers, and cost one or two square roots.
For $Q = 2^k Q_0$ with $Q_0 \in \{1, 3, 5\}$ the half-angle formulas
\[
   \cos\frac\theta2 = \sqrt{\frac{1 + \cos\theta}{2}} \quad \bigl(\theta \le \tfrac\pi2\bigr), \qquad
   \cos\frac\theta2 = \sqrt{\frac{1 - \cos(\pi - \theta)}{2}} \quad \bigl(\theta > \tfrac\pi2\bigr)
\]
lead from a closed form to $\cos(\pi R/Q)$ in at most $k$ square roots.
The second form cancels, but $1 - \cos(\pi s/(Q/2)) \ge 1 - \cos(2\pi/Q)$, so the absolute error grows by at most a factor $Q/4$ per step, and each step is covered by $\log_2 Q$ guard bits.
A chain of $L = k + 1$ square roots is faster than the general kernel from about $L^2$ limbs, and for $L \le 6$ it remains $10$ to $20\%$ faster than the Chebyshev step at every precision.

For a word-size denominator the implementation tries, in this order: exact values ($Q \le 2$); closed forms; half-angle chains; the Chebyshev iteration of order $r = 12$,
when the bit length of $Q$ does not exceed a bound that grows with the precision; and otherwise the general kernel applied to $\pi R/Q$ or to its complement.
The bound is $0$ below $48$ limbs, where the iteration is not used, rises to $48$ bits at $98304$ limbs, and beyond that every denominator below $2^{56}$ is accepted,
since the general kernel no longer has tables there (\cref{app:params}).
The orders $8$, $12$ and $16$ are within a few per cent of each other from $192$ to $65536$ limbs; orders $6$ and $4$ are $9\%$ and $17\%$ slower.
At most $11$ terms of each series are used, the largest number for which the common denominators fit in a word.
The functions $\sin(\pi x)$, $\cos(\pi x)$ and $\tan(\pi x)$ of all number types use the same code when the reduced argument is a dyadic number with a small denominator,
so that $\sin(\pi/4)$ costs one square root at any precision,
and FLINT's roots of unity, Dirichlet characters, modular forms and algebraic numbers obtain their trigonometric values from it.
\Cref{sec:bench-unitroots} compares the methods.

\space 
\section{From kernels to number types}\label{sec:wrappers}

The entry points of \cref{sec:unit} return a \emph{frame}: an integer $Y$ (an array of limbs), a binary exponent $e$ and error counts $\eps_-, \eps_+ \ge 0$ such that the
function value $V$ satisfies
\begin{equation}\label{eq:frame}
   (Y - \eps_-)\, 2^{e} \le V \le (Y + \eps_+)\, 2^{e} .
\end{equation}
One of the counts is zero when the bound is one-sided. The number types differ in what they do with a frame; \cref{tab:guarantees} summarises their guarantees.

\begin{table}[t]
\centering
\caption{Guarantees of the elementary functions by number type, for a target precision $p$ (ulps refer to the result at precision $p$).}
\label{tab:guarantees}
\small
\begin{tabularx}{\textwidth}{@{}ll>{\raggedright\arraybackslash}X@{}}
\toprule
Type & Result & Guarantee \\
\midrule
\code{arb}, \code{acb} & ball & contains $f(x)$ for all $x$ in the input ball; radius a few ulps for exact input \\
\code{mp_real} & limb ball & as \code{arb}, with a radius of limb granularity \\
\code{arf} (strict modes) & float & correctly rounded in the given direction \\
\code{arf} (relaxed, nearest) & float & error at most $0.51$ ulp \\
\code{arf} (relaxed, truncated) & float & error below $1$ ulp \\
\code{acf} (strict modes) & complex float & each part correctly rounded \\
\code{acf} (relaxed modes) & complex float & each part within $1$ resp.\ $0.51$ ulp of the larger part \\
\code{nfloat} & fixed-size float & error about $1$ ulp; a valid bound with directed rounding flags \\
\code{decfloat}, \code{decball} & decimal float, ball & correctly rounded to $p$ decimal digits; rigorous decimal ball \\
\code{dfloat} (\cref{sec:dfloat}) & 1--4 doubles & static relative error bound; rigorous in the ball formats \\
\bottomrule
\end{tabularx}
\end{table}

\subsection{Balls}\label{sec:arb}

A ball function receives $[m \pm \rho]$ and must return a ball containing $f(x)$ for every $x$ in the input.
It evaluates $f$ at the exact midpoint $m$ and adds a bound for the variation of $f$ over the ball:
\begin{enumerate}
\item Special values and arguments beyond the magnitude limits of \cref{sec:unit} are handled directly.
\item If $\rho > 0$, the precision is lowered to the relative accuracy of the input plus a margin of $20$ to $30$ bits, since further bits would be hidden by the propagated error.
For very wide inputs the function is evaluated on the interval by monotonicity instead.
\item The entry point is called with $p + g$ bits for the exact midpoint, and the frame is converted into a ball: the midpoint is $Y 2^e$ rounded to $p$ bits and the radius the error count times $2^e$ plus the rounding error.
\item The propagated error is added, using a bound for $\abs{f'}$ on the ball.
\end{enumerate}
For exact input the radius is thus a few units in the last place, also near the zeros of the function, where the entry points provide relative accuracy.
The derivative bounds come nearly for free from the evaluation itself. For instance, by Taylor's theorem with $\abs{\sin''}, \abs{\cos''} \le 1$,
\[
   \abs{\sin(m + h) - \sin m} \le \abs{h} \abs{\cos m} + \tfrac{h^2}{2}, \qquad
   \abs{\cos(m + h) - \cos m} \le \abs{h} \abs{\sin m} + \tfrac{h^2}{2},
\]
and upper bounds for $\abs{\sin m}$ and $\abs{\cos m}$ are read off the leading bits of the two frames, which are computed together.
Similarly the error of the exponential is bounded by $e^m (e^\rho - 1)$, that of the logarithm by $\log(1 + \rho/(m - \rho))$ for $\rho < m$,
and that of the arctangent by $\rho/(1 + (\abs{m} - \rho)^2)$.

The limb-ball functions of \code{mp_real} follow the same scheme.
Functions with a restricted domain return a status flag there instead of an indeterminate ball.

\subsection{Correct rounding}\label{sec:arf}

The floating-point functions of \code{arf} return $f(x)$ rounded to $p$ bits in a prescribed direction, like the arithmetic operations of IEEE~754 \cite{IEEE754} and the functions of MPFR \cite{MPFR2007}.
A small error bound is not enough for this: one must know on which side of every rounding boundary the value $V$ lies, and $V$ may be arbitrarily close to one
(the \emph{table maker's dilemma} \cite{HFPA2018,LefevreMuller2001}).

\begin{proposition}\label{prop:certify}
Let $Y$, $e$ and $\eps_\pm < 2^{\beta}$ be as in \eqref{eq:frame}, and let $2^{k}$, $k > \beta + 1$, be the weight (in units of $2^e$) of the last bit kept at precision $p$.
If the bits of $Y$ at positions $\beta, \ldots, k-2$ are neither all zero nor all one, then $V 2^{-e}$ and $Y$ lie strictly between the same two consecutive multiples of $2^{k-1}$,
and $V$ rounds to $p$ bits like $Y 2^e$ in every rounding mode.
\end{proposition}

\begin{proof}
Write $Y = h 2^{k-1} + D$ with $0 \le D < 2^{k-1}$. The hypothesis gives $2^\beta \le D \le 2^{k-1} - 2^{\beta} - 1$, so $D - \eps_- > 0$, $D + \eps_+ < 2^{k-1}$ and
$h 2^{k-1} < V 2^{-e} < (h+1) 2^{k-1}$.
The rounding boundaries for the directed modes are multiples of $2^k$ and those for rounding to nearest are odd multiples of $2^{k-1}$; none lies in the open interval, on which every rounding function is therefore constant.
\end{proof}

With a one-sided bound, one of the two excluded patterns is harmless (if $V \ge Y 2^e$, all zeros is acceptable), and for rounding to nearest a window that is uniformly equal to the bit at position $k-1$
places $V$ within a quarter ulp of a representable number, far from any midpoint. The test costs a few word operations.
When it fails, the evaluation is repeated with more guard bits, following Ziv \cite{Ziv1991} (\cref{alg:ziv}).

\begin{algorithm}[t]
\caption{Correctly rounded evaluation}\label{alg:ziv}
\begin{algorithmic}[1]
\Require A floating-point number $x$, a precision $p$, a rounding mode; guard bit count $g$.
\Ensure $f(x)$ correctly rounded to $p$ bits.
\State Handle special values, exact cases and asymptotic cases (see below); \Return if one applies.
\State $\gamma \gets 0$
\Loop
   \State Compute a frame for $f(x)$ at $p + g + \gamma$ bits.
   \State \textbf{if} \cref{prop:certify} or one of its variants decides the rounding \textbf{then return} the rounded frame.
   \State $\gamma \gets 32$ if $\gamma = 0$, otherwise $\gamma \gets 2\gamma$.
\EndLoop
\end{algorithmic}
\end{algorithm}

If the bits of $V$ behave like random bits, the first attempt fails with probability about $2^{\beta + 2 - g}$, and each retry squares this probability, so the expected cost is that of one evaluation at $p + g$ bits.

\subsubsection*{Termination}
The loop terminates if and only if $V$ is not a rounding boundary, in particular whenever $V$ is not a dyadic number.
For the elementary functions at dyadic arguments this follows from the Lindemann--Weierstrass theorem \cite{Baker1975}:
$e^\alpha$ is transcendental for algebraic $\alpha \ne 0$, hence so are $\log \alpha$ for algebraic $\alpha \notin \{0, 1\}$ and the trigonometric, hyperbolic and inverse functions at algebraic $\alpha \ne 0$.
The exceptions are finite in kind and are recognised before any evaluation: the values at $0$ (and $\log 1$, $\acos 1$, and so on); the exact powers of two and ten in $2^x$, $10^x$, $\log_2 x$ and $\log_{10} x$;
the functions of $\pi x$, for which by Niven's theorem \cite{Niven1956} the only rational values of $\sin(\pi x)$ and $\cos(\pi x)$ at rational $x$ are $0, \pm\tfrac12, \pm 1$, attained for dyadic $x$ only at multiples of $1/2$ (and $\tan(\pi x) \in \{0, \pm 1\}$ at multiples of $1/4$);
and powers $x^y$ with dyadic $x$ and $y$, which are dyadic only for integer $y$ or when $x$ is a perfect $2^j$-th power, both of which are tested.
No a~priori bound on the number of retries is known at arbitrary precision.

\subsubsection*{Asymptotic cases}
Retries would be systematic, not rare, for arguments at which $V$ is a dyadic number $c$ times $1 + \delta$ with $\abs{\delta}$ far below $2^{-p}$:
$e^x = 1 + x + \cdots$ and $\sin x = x(1 - x^2/6 + \cdots)$ for tiny $x$, $\tanh x = 1 - 2e^{-2x} + \cdots$ and $\atan x = \pi/2 - 1/x + \cdots$ for huge $x$, and so on.
With a two-sided bound the window would be uniformly zero or one at every precision until the working precision reaches the size of $1/\abs{\delta}$.
These arguments are recognised from their exponents, and the result is rounded directly from $c$ and the sign of $\delta$, as a one-sided frame, without evaluating the function.

\subsubsection*{Relaxed modes}
In the strict modes \cref{alg:ziv} runs with $g = 24$.
Two relaxed modes use $g = 20$ and accept the first frame, rounded to nearest (an error of at most $0.51$ ulp) or truncated (below one ulp),
provided its error bound is below $2^{-7}$ or $2^{-3}$ ulp; otherwise they retry.
Less common functions ($\asin$, $\acosh$, $\log_{10}$, the reciprocal functions, \ldots) are compositions evaluated in a relaxed mode at a few more bits,
with an explicit bound for the error of the composition, and are certified in the same way.
Beyond the magnitude limits of \cref{sec:unit} the functions return NaN, since a result could not be computed in time polynomial in $p$.

\subsection{Fixed precision}\label{sec:nfloat}

The \code{nfloat} type \cite{Johansson2025generic} represents floating-point numbers with a precision of $n \le 66$ whole limbs fixed by a context object, without heap allocation.
Its elementary functions evaluate the entry point once, at the precision of the context plus $g$ guard bits, and round the frame: there is no retry, and the result has an error of about one ulp.
With the directed rounding flags of the context the error count is added in the direction of rounding, so that the result is a valid lower or upper bound, and the exact and asymptotic cases are treated as for \code{arf}.

\subsection{Register fast paths}\label{sec:fast}

At one and two limbs a function value takes a few tens of nanoseconds, and the generic path through an entry point (allocation of temporary arrays, a multi-limb reduction, dispatch) would cost as much again.
For arguments with a mantissa of at most one or two limbs and a target precision of at most $64$ or $128$ bits, the wrappers of \code{arf}, \code{nfloat}, \code{arb}, \code{acb} and \code{acf} therefore share a path which
performs the whole computation in registers: the quotient of the reduction is obtained in \code{double} arithmetic and corrected exactly in integer arithmetic,
the two- or three-limb kernels of \cref{sec:small} are evaluated, and a frame of three or four words with an error count of a few units is returned.
Arguments outside the range of these paths (very small, very large, or with a long mantissa) fall back to the general code.

\subsection{Complex functions}\label{sec:complex}

The complex functions of \code{acb}, \code{acf} and the complex \code{nfloat} type are assembled from the real ones by formulas in which every part of the result is a product or quotient of accurately computed real numbers, for instance
\[
   e^{a + bi} = e^a (\cos b + i \sin b), \qquad \sin(a + bi) = \sin a \cosh b + i \cos a \sinh b,
\]
\[
   \tan(a + bi) = \frac{\sin a \cos a + i \sinh b \cosh b}{\cos^2 a + \sinh^2 b},
\]
and $\log z = \log\abs{z} + i \arg z$ with special care for $\abs{z}$ close to $1$.
Since each factor has its own relative accuracy, each part of the result has the relative accuracy of a product, independently of the size of the other part.
This is what allows \code{acf} to round each part correctly in the strict modes by the method of \cref{sec:arf}.
In the relaxed modes \code{acf} only guarantees the accuracy of each part relative to the larger part, which avoids resolving a part that is exponentially smaller than the other.
The principal branches and branch cuts follow the usual conventions.

\subsection{Decimal arithmetic}\label{sec:decimal}

The \code{decimal} module provides floating-point numbers and balls in radix $10$, stored in limbs of radix $10^{19}$, whose arithmetic operations are correctly rounded to a given number of decimal digits,
in the spirit of the decimal formats of IEEE~754 and of the General Decimal Arithmetic specification \cite{IEEE754,Cowlishaw2009}.
Its elementary functions do not have kernels of their own: a decimal argument is in general not a dyadic number, so the function is evaluated in binary ball arithmetic on a ball enclosing the exact decimal argument,
at increasing precision, until both endpoints of the result round to the same $p$-digit decimal number.

\begin{lemma}\label{lem:interval}
Let $\rnd$ be a monotone rounding function. If $a \le y \le b$ and $\rnd(a) = \rnd(b)$, then $\rnd(y) = \rnd(a)$.
\end{lemma}

As in \cref{sec:arf}, this strategy would stall on exactly representable values and on asymptotic cases, and these are detected first from the sign, the exponent and a few digits of the argument, in time independent of its length;
for instance $\sin(\pi x)$ is rational only if $4x$ is an integer, and $\sin(10^{-10^9})$ in a directed rounding mode is decided from the leading term and the sign of the remainder.
The overhead of the decimal layer over the binary one consists of the conversion of the argument to binary, the conversion of the result to decimal (both by divide-and-conquer radix conversion, in $\Oh(\M(n) \log n)$), and occasional retries.

The retry loop gives up, reporting failure, at $64p + 1000$ digits (plus twice the length of the argument). \Cref{sec:bench-decimal} measures the overhead.

\space 
\section{Floating-point expansions: the \texttt{dfloat} kernels}\label{sec:dfloat}

Between $53$ and about $200$ bits there is an alternative to integer limbs: a number is represented as an unevaluated sum $x_0 + x_1 + \cdots + x_{N-1}$ of $N$ doubles of decreasing magnitude
(a \emph{floating-point expansion}; double-double arithmetic for $N = 2$, quad-double for $N = 4$) \cite{Dekker1971,Priest1991,Shewchuk1997,QD2001,JMMP2016,JMP2017}.
Taken by itself this is not an efficient way of doing multiple-precision arithmetic: error-free transformations need many floating-point operations to do the work of
a single widening $64 \times 64 \to 128$-bit multiplication or of an addition with carry, and the multi-limb kernels of the previous sections use these scalar capabilities of the processor very efficiently.
The attraction of expansions is that all their operations are floating-point additions, multiplications and fused multiply-adds, which modern processors execute in wide vectors:
SIMD units are designed for exactly this kind of workload, and not for the other.
One therefore expects the scalar expansion kernels to be slower than the limb kernels at equal precision and the vectorised ones to be faster per element, and this is what \cref{sec:bench-dfloat} finds.
(Here, too, vector integer multiplication with AVX-512 IFMA could change the picture.)
The \code{dfloat} module of FLINT~3.7 implements expansions with $N = 1, \ldots, 4$ in plain formats and in ball formats with a \code{double} radius, and provides its own kernels for
$\exp$, $\expm$, $\log$, $\logp$, $\sin$, $\cos$ and $\atan$. These kernels are independent of those of the previous sections; we describe them briefly, since they
follow the same principles in a different arithmetic, and compare the two in \cref{sec:bench-dfloat}.

\subsection{Design}

Each kernel is a fixed sequence of expansion operations (no data-dependent branches except for special cases) organised as in the classical table-driven methods for double precision \cite{Tang1989,Muller2016},
with three adaptations.

\subsubsection*{Exact reduction of the head}
The argument reduction is arranged so that the cancelling operations on the leading component are exact, which keeps the reduced argument accurate relative to its own size.
For the exponential, with $k = \lfloor x_0/\log 2 \rceil$ and $L_0$ the $41$-bit truncation of $\log 2$, the three subtractions
\[
   h = x_0 - k L_0, \qquad d = h - i/2^8, \qquad s_0 = d - j/2^{16}
\]
(with $\abs{i} \le 89$, $\abs{j} \le 128$, leaving $\abs{s_0} \le 2^{-17}$) are exact in double precision for all $x_0$ in the range of the function:
$k L_0$ is exact because $k < 2^{11}$ has at most $11$ bits, and the differences are exact by Sterbenz's lemma or because both operands are multiples of the same unit and the result fits in $53$ bits.
The low-order terms of $x$ and of $k \log 2$ are then added with the expansion arithmetic.
The value is reconstructed as $e^x = 2^k \bigl(T + T s E(s^2) + T s^2 O(s^2)\bigr)$, where $T = e^{i/256} e^{j/65536}$ is the product of two table entries and $E$, $O$ are the even and odd parts of the Taylor polynomial of $(e^s - 1)/s$.
The sine and cosine reduce by a $33$-bit truncation of $\pi/2$ and two table levels of $(\sin, \cos)$ with steps $2^{-6}$ and $2^{-13}$; the logarithm uses two tabulated reciprocals, which bring the argument to $1 + z$ with $\abs{z} \lesssim 2^{-14}$ by multiplications
that cancel the leading component exactly, and needs no division; the arctangent uses one table of $\atan(i/64)$ and one division.

\subsubsection*{Tapered precision}
As in \cref{sec:taper}, the inner steps of Horner's rule are multiplied by powers of a small quantity, so they are performed with fewer components: for the exponential at $N = 4$ the six steps use $4, 3, 3, 2, 1, 1$ components.

\subsubsection*{Parallel chains}
An expansion operation consists of a long chain of dependent floating-point operations, so the latency of a kernel is determined by the number of expansion operations on its critical path.
Each polynomial is therefore split into four independent chains (the even and odd parts, each split again into even and odd parts), which are evaluated simultaneously in the four lanes of a SIMD register and combined by a single lanewise product and one multi-term sum.
The degree of the polynomial then matters little; what matters is the number of full-precision operations, which the tables keep at one or two.
The vector functions, which evaluate a function at many arguments, use the lanes differently: four \emph{arguments} are processed at a time by the same sequence of operations.

\subsection{Static error bounds}

Because a kernel is a fixed straight-line program, its rounding error can be bounded once and for all.
A script models every operation of the kernel (the error-free transformations, the renormalisations, the dropped terms of truncated products) by bounds on the magnitudes of the components, in $400$-bit arithmetic,
and derives a bound for the relative error over the whole argument range; the same script chooses the tapering schedules.
\Cref{tab:dfloat-eps} lists the resulting bounds.
The ball functions add this static bound to the radius and propagate the input radius through a bound for the derivative, exactly as in \cref{sec:arb}; they do not track rounding errors operation by operation.
Arguments outside the range of a kernel (very large arguments of the trigonometric functions, nonfinite values) are handled through \code{arb}, so that the ball functions are rigorous for every input.

\begin{table}[t]
\centering
\caption{Static error bounds of the \code{dfloat} kernels, as $\log_2$ of the relative error for $\exp$, $\log$ and $\atan$, and of the constant $\eps$ in the absolute bounds
$\eps(\abs{x} + \min(\abs{x}, 1))$ for $\sin x$ and $\eps(\abs{x} + 1)$ for $\cos x$.}
\label{tab:dfloat-eps}
\small
\begin{tabular}{@{}lrrrr@{}}
\toprule
$N$ (bits) & 1 (53) & 2 (106) & 3 (159) & 4 (212) \\
\midrule
$\exp$ & $-50.9$ & $-100.1$ & $-151.0$ & $-201.6$ \\
$\log$ & $-49.2$ & $-99.3$ & $-150.1$ & $-200.7$ \\
$\atan$ & $-49.8$ & $-99.6$ & $-150.5$ & $-201.3$ \\
$\sin$, $\cos$ & $-50.3$ & $-98.5$ & $-148.5$ & $-200.0$ \\
\bottomrule
\end{tabular}
\end{table}

The tables of the module take $74$~KiB in all.
Since the error analysis assumes that every operation is rounded separately, the module is compiled with floating-point contraction disabled.
The vector code uses AVX2 or NEON. For $N = 1$ the kernels are ordinary double-precision code of about the speed of the C library, without its near-correct rounding.
\space 
\section{Benchmarks}\label{sec:bench}

This section measures the implementation against its predecessor and against MPFR, and looks inside it:
which kernel is fastest where, what the tables cost, what the wrappers add, and where the AGM stands.
All numbers were produced for this paper by the programs that accompany it; we report where the new code gains little as well as where it gains much, and what its default choices cost.

\subsection{Setup}\label{sec:bench-setup}

\subsubsection*{Machine}
The measurements were made on a virtual machine (KVM) with two virtual cores of an Intel Xeon processor of the Emerald Rapids generation
(family~6, model~207, nominal 2.1~GHz; AVX2, AVX-512 including IFMA, ADX, BMI2), 8~GB of memory, running Linux~6.18 and Ubuntu~24.04 with GCC~13.3.
A shared virtual machine is not an ideal instrument: we could not pin the clock frequency or isolate a core, and the hypervisor occasionally steals time.
We therefore report minima over repetitions and over several passes made at different times, and we regard differences below ten to fifteen per cent as insignificant;
\cref{sec:bench-noise} describes the noise and the precautions in detail.
All timings are single-threaded; the parallel paths of \cref{sec:parallel} are not measured.

\subsubsection*{Software and configuration}
The libraries are FLINT~3.7.0-dev (git \code{main}, commit \code{fce4579e2} of 10 December 2026), FLINT~3.6.0 (the release tag), MPFR~4.2.1 and GMP~6.3.0, all built from source with GCC~13.3 and linked dynamically;
both versions of FLINT and MPFR use the same GMP.
The configuration needed attention on three points.
\begin{itemize}
\item GMP selects its assembly code from the processor family detected by \code{config.guess}. GMP~6.3.0 does not know this processor and falls back to the code for the Nehalem generation of 2008, which lacks the instructions \code{mulx}, \code{adcx} and \code{adox};
we therefore configured it for the most recent Intel family that it knows, with
\code{--build=alderlake-pc-linux-gnu}, which selects the assembly code using these instructions.
\item FLINT has its own assembly for basecase arithmetic and its own FFT (\code{fft_small}, used when AVX2 or NEON is available), and it also dispatches on the detected processor.
The current \code{main} recognises the processor as \code{sapphirerapids}; the detection of FLINT~3.6.0 does not, so we passed \code{--build=sapphirerapids-pc-linux-gnu} to both.
Both builds then use \code{-O3 -march=sapphirerapids}, the ADX assembly and \code{fft_small}, with the default options otherwise (in particular without AVX-512 specific code paths, which are off by default in both versions).
\item MPFR was configured against this GMP with its default options, and uses GMP's \code{mpn} layer for all multiplications.
\end{itemize}
\Cref{sec:bench-gmp} quantifies what a generic GMP costs MPFR.
Note that above a few thousand bits FLINT multiplies with its own FFT whereas MPFR depends on GMP's, which is slower by a factor that grows to about three (\cref{sec:mul});
part of the difference between the two libraries at high precision is therefore a difference in integer multiplication and not in the algorithms for elementary functions.
The comparison between the two versions of FLINT is free of this effect.

\subsubsection*{Method}
Unless stated otherwise, a function is timed at precision $p$ on positive pseudo-random arguments $x = m \, 2^{e-p}$ with a full $p$-bit odd mantissa $m$, so that $x \in [2^{e-1}, 2^e)$, for exponents $e \in \{-2, \ldots, 3\}$:
the arguments have magnitudes between $1/8$ and $8$ and no special structure, and the same arguments are given to all libraries.
We average over eight arguments up to $20000$ bits and over two beyond (with $e \in \{0, 1\}$), repeat the loop until it has run for at least $20$~ms, and take the minimum of three to five such samples (one or two when a call takes more than a second).
Tables and constants are computed by an untimed first call, so that the times are those of a warm cache; the cost of the first call is the subject of \cref{sec:bench-first}.
The precisions form a geometric grid with four points per octave from $32$ to $2^{17}$ bits and two per octave beyond, up to $2.8 \cdot 10^7$ bits;
the grid contains precisions that are multiples of the limb size (the powers of two) as well as precisions that are not.
Every series of measurements was repeated in at least three passes (four for the main curves up to $4 \cdot 10^6$ bits; two for a few of the longest computations, listed in \cref{sec:bench-noise}), and we use the pointwise minimum over the passes.
For the ball functions of FLINT the output is a ball whose radius is a few ulps;
MPFR returns the correctly rounded result, which is a stronger guarantee and costs it an occasional second evaluation; the correctly rounded functions of \code{arf} are the like-for-like comparison and are reported separately.

\subsection{Ball functions against FLINT~3.6 and MPFR}\label{sec:bench-curves}

\begin{figure}[t]
\centering
\includegraphics[width=\textwidth]{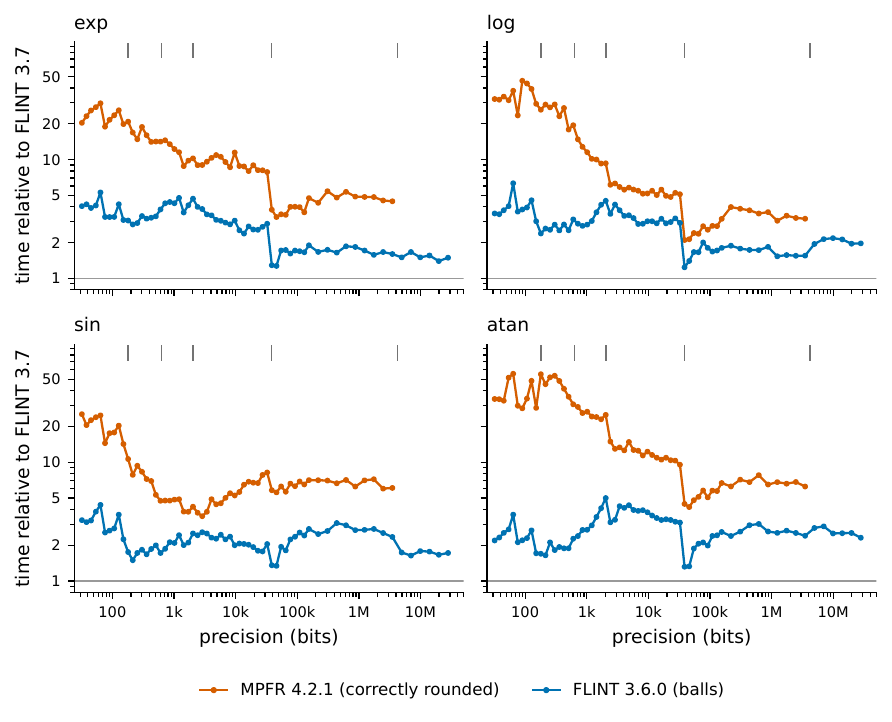}
\caption{Time of the ball functions $\exp$, $\log$, $\sin$ and $\atan$ of \code{arb} in FLINT~3.6.0, and of the corresponding MPFR~4.2.1 functions,
divided by the time of the same function in FLINT~3.7, as a function of the precision (full-precision arguments of magnitude $1/8$ to $8$, warm caches, one thread, minimum over four passes, two above $4.2 \cdot 10^6$ bits).
The ticks at the top mark the precisions at which FLINT~3.7 changes kernel: $3$, $10$, $32$, $600$ and $65536$ limbs.
MPFR was measured up to $4.2 \cdot 10^6$ bits.}
\label{fig:speedup}
\end{figure}

\begin{table}[t]
\centering
\caption{Speedup of the ball functions of FLINT~3.7 by range of precision: minimum~/ median~/ maximum over the grid points in the range of the ratio of times. Same data as \cref{fig:speedup}.}
\label{tab:bands}
\small
\setlength{\tabcolsep}{4pt}
\begin{tabular}{@{}lccccc@{}}
\toprule
Precision (bits) & $\exp$ & $\log$ & $\sin$ & $\sin, \cos$ & $\atan$ \\
\midrule
\multicolumn{6}{@{}l}{\emph{Time of FLINT 3.6.0 divided by time of FLINT 3.7}} \\
$32$--$192$ & 3.1 / 3.9 / 5.3 & 2.4 / 3.7 / 6.3 & 1.8 / 3.1 / 4.4 & 1.2 / 3.3 / 4.6 & 1.7 / 2.3 / 3.6 \\
$193$--$2048$ & 2.8 / 3.7 / 4.8 & 2.5 / 2.8 / 4.5 & 1.5 / 1.9 / 2.5 & 1.5 / 2.0 / 2.8 & 1.6 / 2.3 / 5.0 \\
$2049$--$38400$ & 2.4 / 2.9 / 4.0 & 2.9 / 3.1 / 4.2 & 1.8 / 2.2 / 2.6 & 1.8 / 2.2 / 2.8 & 3.1 / 3.5 / 4.3 \\
$38401$--$4.2\cdot 10^6$ & 1.3 / 1.7 / 1.9 & 1.2 / 1.7 / 2.0 & 1.3 / 2.5 / 3.1 & 1.3 / 2.5 / 3.0 & 1.3 / 2.4 / 3.0 \\
$4.2\cdot 10^6$--$2.8\cdot 10^7$ & 1.4 / 1.5 / 1.7 & 1.9 / 2.0 / 2.2 & 1.6 / 1.7 / 1.8 & 1.6 / 1.7 / 1.9 & 2.3 / 2.5 / 2.9 \\
\addlinespace
\multicolumn{6}{@{}l}{\emph{Time of MPFR 4.2.1 divided by time of FLINT 3.7}} \\
$32$--$192$ & 19 / 23 / 30 & 24 / 32 / 46 & 11 / 20 / 25 & 7.4 / 19 / 25 & 28 / 34 / 56 \\
$193$--$2048$ & 8.8 / 14 / 19 & 9.3 / 16 / 29 & 3.8 / 4.9 / 9.3 & 3.8 / 5.0 / 8.0 & 23 / 30 / 53 \\
$2049$--$38400$ & 7.9 / 9.0 / 11 & 4.8 / 5.5 / 6.3 & 3.5 / 5.4 / 8.2 & 3.6 / 5.2 / 8.6 & 9.5 / 12 / 15 \\
$38401$--$4.2\cdot 10^6$ & 3.3 / 4.4 / 5.4 & 2.1 / 3.1 / 4.0 & 5.6 / 6.6 / 7.2 & 5.3 / 6.4 / 7.4 & 4.2 / 6.2 / 7.8 \\
$4.2\cdot 10^6$--$2.8\cdot 10^7$ & --- & --- & --- & --- & --- \\
\bottomrule
\end{tabular}
\end{table}

\begin{table}[t]
\centering
\caption{Time per call at round binary precisions (bits) and decimal precisions. For each function: the ball function of FLINT~3.7 (\code{arb}),
the correctly rounded function of FLINT~3.7 (\code{arf}, rounding to nearest), the ball function of FLINT~3.6.0, and MPFR~4.2.1 (correctly rounded). Warm caches.}
\label{tab:times}
\footnotesize
\setlength{\tabcolsep}{3.5pt}
\begin{tabular}{@{}lrrrrrrrr@{}}
\toprule
 & \multicolumn{4}{c}{$\exp$} & \multicolumn{4}{c}{$\log$} \\
\cmidrule(lr){2-5}\cmidrule(l){6-9}
Precision & 3.7 \code{arb} & 3.7 \code{arf} & 3.6 \code{arb} & MPFR & 3.7 \code{arb} & 3.7 \code{arf} & 3.6 \code{arb} & MPFR \\
\midrule
64 & 31.2~ns & 28.5~ns & 171~ns & 1.01~\textmu s & 26.8~ns & 26.4~ns & 146~ns & 963~ns \\
128 & 51.1~ns & 48.8~ns & 244~ns & 1.32~\textmu s & 43.4~ns & 41.3~ns & 226~ns & 1.85~\textmu s \\
256 & 126~ns & 127~ns & 392~ns & 1.97~\textmu s & 126~ns & 129~ns & 369~ns & 3.40~\textmu s \\
512 & 245~ns & 251~ns & 919~ns & 3.49~\textmu s & 281~ns & 293~ns & 816~ns & 5.72~\textmu s \\
1024 & 623~ns & 634~ns & 3.28~\textmu s & 7.84~\textmu s & 923~ns & 927~ns & 2.84~\textmu s & 10.6~\textmu s \\
2048 & 2.76~\textmu s & 3.01~\textmu s & 10.8~\textmu s & 24.1~\textmu s & 2.99~\textmu s & 2.91~\textmu s & 11.2~\textmu s & 21.6~\textmu s \\
$10^3$ digits & 5.65~\textmu s & 5.56~\textmu s & 20.8~\textmu s & 54.4~\textmu s & 7.18~\textmu s & 7.19~\textmu s & 27.9~\textmu s & 41.0~\textmu s \\
4096 & 8.16~\textmu s & 8.10~\textmu s & 26.8~\textmu s & 77.8~\textmu s & 9.71~\textmu s & 9.03~\textmu s & 33.3~\textmu s & 57.3~\textmu s \\
\addlinespace
$10^4$ digits & 307~\textmu s & 313~\textmu s & 873~\textmu s & 2.63~ms & 331~\textmu s & 328~\textmu s & 996~\textmu s & 1.78~ms \\
$10^5$ digits & 16.2~ms & 15.2~ms & 30.1~ms & 83.1~ms & 17.5~ms & 17.2~ms & 32.9~ms & 62.6~ms \\
$10^6$ digits & 347~ms & 351~ms & 569~ms & 1.83~s & 383~ms & 380~ms & 634~ms & 1.27~s \\
$10^7$ digits & 9.52~s & --- & 14.6~s & 36.4~s & 7.08~s & --- & 14.8~s & 27.2~s \\
\midrule
 & \multicolumn{4}{c}{$\sin$ and $\cos$ together} & \multicolumn{4}{c}{$\atan$} \\
\cmidrule(lr){2-5}\cmidrule(l){6-9}
64 & 47.4~ns & 44.3~ns & 207~ns & 1.07~\textmu s & 42.3~ns & 42.0~ns & 161~ns & 2.34~\textmu s \\
128 & 76.9~ns & 77.5~ns & 289~ns & 1.46~\textmu s & 75.3~ns & 73.5~ns & 218~ns & 3.79~\textmu s \\
256 & 294~ns & 318~ns & 532~ns & 2.13~\textmu s & 190~ns & 199~ns & 392~ns & 10.5~\textmu s \\
512 & 633~ns & 622~ns & 1.31~\textmu s & 3.52~\textmu s & 461~ns & 446~ns & 1.05~\textmu s & 16.7~\textmu s \\
1024 & 1.64~\textmu s & 1.59~\textmu s & 4.29~\textmu s & 7.18~\textmu s & 1.10~\textmu s & 1.22~\textmu s & 3.56~\textmu s & 30.7~\textmu s \\
2048 & 5.43~\textmu s & 5.02~\textmu s & 14.0~\textmu s & 20.9~\textmu s & 4.09~\textmu s & 4.18~\textmu s & 12.7~\textmu s & 66.1~\textmu s \\
$10^3$ digits & 11.4~\textmu s & 11.5~\textmu s & 29.0~\textmu s & 45.9~\textmu s & 8.92~\textmu s & 9.40~\textmu s & 33.2~\textmu s & 120~\textmu s \\
4096 & 16.1~\textmu s & 15.7~\textmu s & 39.1~\textmu s & 72.8~\textmu s & 11.6~\textmu s & 11.7~\textmu s & 48.2~\textmu s & 178~\textmu s \\
\addlinespace
$10^4$ digits & 487~\textmu s & 481~\textmu s & 954~\textmu s & 4.37~ms & 391~\textmu s & 373~\textmu s & 1.26~ms & 4.60~ms \\
$10^5$ digits & 18.1~ms & 18.5~ms & 49.3~ms & 120~ms & 20.2~ms & 20.9~ms & 52.9~ms & 135~ms \\
$10^6$ digits & 360~ms & 350~ms & 937~ms & 2.39~s & 427~ms & 422~ms & 1.08~s & 2.69~s \\
$10^7$ digits & 12.1~s & --- & 19.2~s & 50.0~s & 8.45~s & --- & 21.2~s & 51.5~s \\
\bottomrule
\end{tabular}
\end{table}

\Cref{fig:speedup} shows the times of FLINT~3.6 and MPFR relative to FLINT~3.7 over the whole range of precisions, \cref{tab:bands} summarises the ratios by range,
and \cref{tab:times} gives absolute times at round precisions.
The new code is faster than FLINT~3.6 at every one of the \BNpoints{} measured points (five functions on the grid); the ratio ranges from \BNrmin{} to \BNrmax{}, with a median of \BNrmed.

\subsubsection*{Up to 2048 bits}
This is the domain of the register kernels and of the dense tables.
At 64 bits an exponential takes \BNexpA~ns as a ball, against \BNexpB~ns in FLINT~3.6 and about one microsecond in MPFR; a logarithm is slightly cheaper, an arctangent takes \BNatanA~ns and a sine-cosine pair a little more.
The gain over FLINT~3.6 is largest for $\exp$ and $\log$ (median factors of $3.9$ and $3.7$ up to 192 bits) and smaller for the trigonometric functions and the arctangent, for which the median is about $2$ between 200 and 2000 bits:
the old tables for these functions were already effective in that range, and the new kernels for the sine and cosine cost roughly twice as much as the exponential kernel at the same size (\cref{tab:kern-small}).
The ratio to MPFR is between $7$ and $56$ in this range, except for the sine and cosine between 200 and 2000 bits, where it is $4$ to $9$.

\subsubsection*{From 2048 to 38400 bits}
These are the larger dense kernels and the bitwise kernels.
FLINT~3.6 left its tables between 2240 and 3400 bits, depending on the function, for multi-prime reduction with 13 constants, with Newton iteration for the inverse functions;
its tables themselves ended at 4608 bits.
The new code is $1.8$ to $4.4$ times faster here, with the largest gains for the arctangent (median $3.5$), the logarithm ($3.1$) and the exponential ($2.9$), and a factor of about $2.2$ for the sine and cosine:
in this range a deep bitwise reduction against a table competes with a shallow reduction against 13 constants.

\subsubsection*{Above 38400 bits}
At 600 limbs the default changes from the bitwise kernels to multi-prime reduction, and the gain over FLINT~3.6 drops to $1.2$--$1.3$ at the first grid points after the switch for all functions.
This step in the curves is intended: the multi-prime kernel is about half as fast as the bitwise kernel at this size, but its precomputation is an order of magnitude cheaper,
and from here on the default weighs the cost of the first call against that of later ones (\cref{sec:mptradeoff,sec:bench-first}).
From there to $4 \cdot 10^6$ bits both versions use the same family of algorithms, and the new code is faster by a factor that grows from about $1.3$ to $1.9$ for $\exp$ and $\log$ and from $1.3$ to $3$ for the trigonometric functions and the arctangent.
The larger gain for the latter comes mainly from the 32 Gaussian primes (FLINT~3.6 used 13, as for the exponential).
Beyond 65536 limbs the forward functions are computed without tables, and the new code is $1.4$ to $1.7$ times faster than the old for $\exp$ and $1.6$ to $1.9$ times for the sine and cosine;
the logarithm and the arctangent, which keep the multi-prime kernel as their forward function, gain a factor $2$ to $2.9$.

\subsubsection*{MPFR}
The ratio to MPFR decreases from $20$--$50$ at one or two limbs to $3$--$7$ at $10^6$ bits.
Three effects are superimposed: at low precision MPFR has no tables and a relatively heavy calling sequence;
at medium precision it uses Brent's reduction by repeated halving with a generic series evaluation;
at high precision its algorithms are of the same family as ours (binary splitting and bit-burst for $\exp$, the AGM for $\log$),
and a part of the remaining factor is GMP's integer multiplication (\cref{sec:bench-setup}).
MPFR's slowest function relative to ours is the arctangent ($23$ to $56$ times slower up to 2048 bits) and its best is the logarithm at high precision, where its AGM is only $2$ to $4$ times slower than our Newton--Taylor step above 38400 bits.

\subsection{Correctly rounded functions}\label{sec:bench-arf}

The columns `3.7 \code{arf}' of \cref{tab:times} are the correctly rounded functions (\cref{sec:arf}), rounding to nearest.
Their cost is that of the ball function within the measurement noise: over all functions and precisions of the table, the ratio of the time of the \code{arf} function to that of the \code{arb} function has a median of \BNarfmed{} and lies between \BNarfmin{} and \BNarfmax.
Correct rounding is thus essentially free for arguments like those of the benchmark:
the guard bits make a second evaluation rare, and the first evaluation is the same as for a ball.
(Arguments for which the function value is exceptionally close to a rounding boundary cost a second evaluation at higher precision; we did not construct such arguments.)
Since MPFR also rounds correctly, the ratios to MPFR in \cref{tab:bands} are like-for-like when read against the \code{arf} functions.

\subsection{Kernels and crossovers}\label{sec:bench-kernels}

\begin{figure}[t]
\centering
\includegraphics[width=\textwidth]{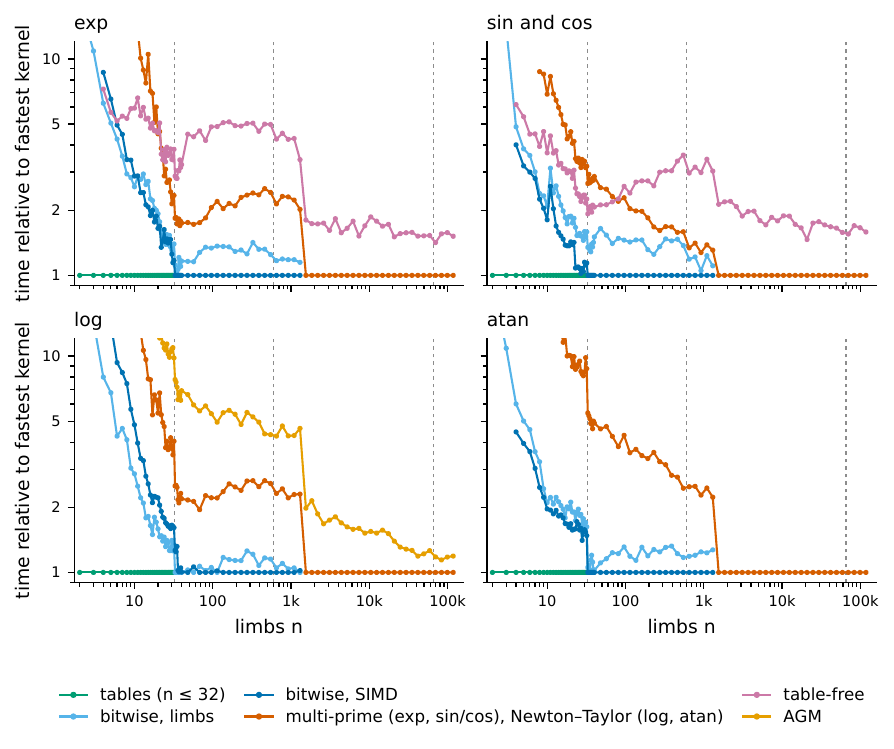}
\caption{Time of each fixed-point kernel relative to the fastest kernel at the same number of limbs $n$ (arguments in $[0,1)$, warm tables).
The dashed lines mark the default switches after $32$, $600$ and $65536$ limbs. The bitwise kernels were measured up to $1303$ limbs, at the default depth for each $n$.}
\label{fig:kernels}
\end{figure}

\begin{table}[t]
\centering
\caption{Time of the register kernels ($n \le 3$) and dense-table kernels ($4 \le n \le 32$) on $n$-limb fixed-point arguments in $[0, 1)$.}
\label{tab:kern-small}
\small
\begin{tabular}{@{}rrrrr@{}}
\toprule
$n$ & $\exp$ & $\logp$ & $\sin$ and $\cos$ & $\atan$ \\
\midrule
1 & 3.88~ns & 5.29~ns & 7.09~ns & 4.95~ns \\
2 & 13.9~ns & 13.4~ns & 22.4~ns & 24.2~ns \\
3 & 30.4~ns & 30.2~ns & 52.9~ns & 54.1~ns \\
\addlinespace
4 & 59.0~ns & 57.0~ns & 168~ns & 103~ns \\
6 & 114~ns & 118~ns & 289~ns & 161~ns \\
8 & 188~ns & 160~ns & 413~ns & 265~ns \\
10 & 245~ns & 278~ns & 672~ns & 454~ns \\
\addlinespace
12 & 312~ns & 405~ns & 817~ns & 515~ns \\
16 & 505~ns & 750~ns & 1.27~\textmu s & 758~ns \\
21 & 798~ns & 1.13~\textmu s & 1.97~\textmu s & 1.22~\textmu s \\
24 & 1.29~\textmu s & 1.34~\textmu s & 2.93~\textmu s & 1.36~\textmu s \\
32 & 2.01~\textmu s & 1.99~\textmu s & 4.38~\textmu s & 2.25~\textmu s \\
\bottomrule
\end{tabular}
\end{table}

\begin{table}[t]
\centering
\caption{Time of the kernels for larger $n$, with warm tables; the fastest kernel in each group is in bold.
`Limbs' and `SIMD' are the two versions of the bitwise kernel (\cref{sec:simd}).
The bitwise kernels are the default for $33 \le n \le 600$, the multi-prime kernels for $601 \le n \le 65536$ and the table-free kernels beyond.}
\label{tab:kern-large}
\footnotesize
\setlength{\tabcolsep}{3.5pt}
\begin{tabular}{@{}rrrrrrrrr@{}}
\toprule
 & \multicolumn{4}{c}{$\exp$} & \multicolumn{4}{c}{$\sin$ and $\cos$} \\
\cmidrule(lr){2-5}\cmidrule(l){6-9}
 & \multicolumn{2}{c}{bitwise} & & & \multicolumn{2}{c}{bitwise} & & \\
$n$ & limbs & SIMD & multi-prime & table-free & limbs & SIMD & multi-prime & table-free \\
\midrule
16 & 1.14~\textmu s & \textbf{954~ns} & 3.59~\textmu s & 2.42~\textmu s & 2.53~\textmu s & \textbf{1.87~\textmu s} & 6.35~\textmu s & 3.97~\textmu s \\
32 & 2.81~\textmu s & \textbf{2.36~\textmu s} & 4.71~\textmu s & 7.69~\textmu s & 6.95~\textmu s & \textbf{4.99~\textmu s} & 14.0~\textmu s & 9.86~\textmu s \\
48 & 5.50~\textmu s & \textbf{4.74~\textmu s} & 8.32~\textmu s & 21.3~\textmu s & 16.3~\textmu s & \textbf{9.88~\textmu s} & 25.1~\textmu s & 20.9~\textmu s \\
96 & 19.2~\textmu s & \textbf{14.3~\textmu s} & 29.5~\textmu s & 69.5~\textmu s & 43.5~\textmu s & \textbf{29.9~\textmu s} & 68.2~\textmu s & 77.0~\textmu s \\
193 & 69.0~\textmu s & \textbf{53.5~\textmu s} & 112~\textmu s & 263~\textmu s & 138~\textmu s & \textbf{105~\textmu s} & 193~\textmu s & 286~\textmu s \\
388 & 238~\textmu s & \textbf{181~\textmu s} & 425~\textmu s & 836~\textmu s & 472~\textmu s & \textbf{327~\textmu s} & 548~\textmu s & 996~\textmu s \\
548 & 385~\textmu s & \textbf{309~\textmu s} & 746~\textmu s & 1.54~ms & 742~\textmu s & \textbf{540~\textmu s} & 859~\textmu s & 1.94~ms \\
652 & 490~\textmu s & \textbf{419~\textmu s} & 896~\textmu s & 1.79~ms & 909~\textmu s & \textbf{765~\textmu s} & 1.02~ms & 2.27~ms \\
1096 & 987~\textmu s & \textbf{836~\textmu s} & 1.86~ms & 3.58~ms & 1.74~ms & \textbf{1.41~ms} & 1.95~ms & 4.84~ms \\
1303 & 1.34~ms & \textbf{1.17~ms} & 2.36~ms & 4.01~ms & 2.09~ms & \textbf{1.88~ms} & 2.47~ms & 5.72~ms \\
2607 & --- & --- & \textbf{5.77~ms} & 10.1~ms & --- & --- & \textbf{6.21~ms} & 12.9~ms \\
10429 & --- & --- & \textbf{36.4~ms} & 67.8~ms & --- & --- & \textbf{41.8~ms} & 78.8~ms \\
41717 & --- & --- & \textbf{261~ms} & 395~ms & --- & --- & \textbf{284~ms} & 477~ms \\
117994 & --- & --- & \textbf{973~ms} & 1.48~s & --- & --- & \textbf{1.08~s} & 1.71~s \\
\bottomrule
\end{tabular}

\medskip
\begin{tabular}{@{}rrrrrrrr@{}}
\toprule
 & \multicolumn{4}{c}{$\log$} & \multicolumn{3}{c}{$\atan$} \\
\cmidrule(lr){2-5}\cmidrule(l){6-8}
 & \multicolumn{2}{c}{bitwise} & & & \multicolumn{2}{c}{bitwise} & \\
$n$ & limbs & SIMD & Newton--Taylor & AGM & limbs & SIMD & Newton--Taylor \\
\midrule
16 & \textbf{1.23~\textmu s} & 1.71~\textmu s & 5.83~\textmu s & 12.1~\textmu s & 1.49~\textmu s & \textbf{1.36~\textmu s} & 8.77~\textmu s \\
32 & \textbf{2.67~\textmu s} & 3.20~\textmu s & 8.02~\textmu s & 19.4~\textmu s & 3.65~\textmu s & \textbf{3.33~\textmu s} & 19.6~\textmu s \\
48 & 5.47~\textmu s & \textbf{5.33~\textmu s} & 11.5~\textmu s & 35.3~\textmu s & 7.19~\textmu s & \textbf{6.50~\textmu s} & 29.9~\textmu s \\
96 & 19.2~\textmu s & \textbf{18.2~\textmu s} & 40.3~\textmu s & 98.5~\textmu s & 25.9~\textmu s & \textbf{19.7~\textmu s} & 84.8~\textmu s \\
193 & 63.5~\textmu s & \textbf{55.9~\textmu s} & 139~\textmu s & 301~\textmu s & 79.2~\textmu s & \textbf{66.4~\textmu s} & 223~\textmu s \\
388 & 225~\textmu s & \textbf{208~\textmu s} & 519~\textmu s & 1.03~ms & 286~\textmu s & \textbf{216~\textmu s} & 606~\textmu s \\
548 & 416~\textmu s & \textbf{361~\textmu s} & 930~\textmu s & 1.56~ms & 490~\textmu s & \textbf{418~\textmu s} & 1.02~ms \\
652 & 497~\textmu s & \textbf{473~\textmu s} & 1.10~ms & 2.02~ms & 602~\textmu s & \textbf{507~\textmu s} & 1.26~ms \\
1096 & 1.06~ms & \textbf{1.01~ms} & 2.32~ms & 4.35~ms & 1.20~ms & \textbf{976~\textmu s} & 2.40~ms \\
1303 & \textbf{1.14~ms} & 1.17~ms & 2.63~ms & 5.29~ms & 1.55~ms & \textbf{1.22~ms} & 2.72~ms \\
2607 & --- & --- & \textbf{6.97~ms} & 11.7~ms & --- & --- & \textbf{7.87~ms} \\
10429 & --- & --- & \textbf{44.3~ms} & 68.6~ms & --- & --- & \textbf{50.4~ms} \\
41717 & --- & --- & \textbf{289~ms} & 344~ms & --- & --- & \textbf{313~ms} \\
117994 & --- & --- & \textbf{1.08~s} & 1.28~s & --- & --- & \textbf{1.16~s} \\
\bottomrule
\end{tabular}
\end{table}

We now call the fixed-point kernels directly, without wrappers, on $n$-limb arguments in $[0, 1)$.
\Cref{fig:kernels} shows each kernel relative to the best one at each size, and \cref{tab:kern-small,tab:kern-large} give times.

\subsubsection*{Register and dense kernels}
At one limb an exponential takes \BNkexpA~ns, at two limbs \BNkexpB~ns and at three \BNkexpC~ns; a sine-cosine pair costs about $1.7$ times as much.
From $4$ to $32$ limbs the cost of the dense kernels grows from \BNkexpD~ns to \BNkexpE~\textmu s for $\exp$, roughly like $n^{1.7}$: the series (quadratic) dominates progressively over the reduction and reconstruction (linear).
The sine and cosine cost $2$ to $3$ times as much as the exponential, and the arctangent $1$ to $1.9$ times.
At $32$ limbs the dense kernels are still slightly ahead of the bitwise kernels ($2.0$ against $2.4$~\textmu s for $\exp$, $4.4$ against $5.0$~\textmu s for the sine and cosine), which confirms the position of this switch.

\subsubsection*{Bitwise kernels: limbs against SIMD}
Each version is run at its own default depth. Between $32$ and $1303$ limbs the vectorised signed-digit kernel is faster than the limb kernel by a factor $1.0$ to $1.4$ for $\exp$ (median $1.2$), by $1.05$ to $1.65$ for the sine and cosine (median $1.4$),
and by $1.0$ to $1.3$ for the arctangent (median $1.2$). For $\logp$ the two are equivalent: the ratio is between $0.8$ and $1.25$ with a median of $1.04$
(the limb version of the logarithm profits from the short length of its running product, as noted in \cref{sec:simd}).
At small sizes the limb version wins: below about $11$ limbs for $\exp$ and below about $48$ limbs for $\logp$, by up to a factor of two.
These are gains of the expected size (\cref{sec:simd}): the two versions share the series and a part of the reconstruction, the vector format pays for conversions and for a lower density of bits,
and the limb version uses a shallower reduction tuned to its own costs. A gain of $20$ to $40\%$ on the whole kernel from vectorising its reduction is a good result for multi-limb arithmetic on AVX2,
which is what was measured here (four lanes of 64 bits; no AVX-512 or IFMA code path exists).

\subsubsection*{Bitwise against multi-prime}
Around the default switch of $600$ limbs the warm bitwise kernel is faster than the warm multi-prime kernel by a factor of $2.0$ to $2.4$ for $\exp$ and $1.3$ to $1.6$ for the sine and cosine,
and the same holds at $1303$ limbs, the largest size at which we ran the bitwise kernels.
For $\log$ and $\atan$, the bitwise kernels are $2.2$ to $2.6$ times faster than the Newton--Taylor step over the multi-prime kernel in the same range.
As explained in \cref{sec:mptradeoff}, the switch is not placed at a crossover of these curves, which do not cross in this range, but where the precomputation of the bitwise tables becomes too expensive to be imposed by default;
\cref{sec:bench-first} quantifies this.

\subsubsection*{Multi-prime against table-free}
Between $2600$ and $118000$ limbs the multi-prime kernel with warm constants is faster than the table-free kernel by a factor $1.4$ to $1.9$ for $\exp$ and $1.5$ to $2.1$ for the sine and cosine, and the factor decreases only slowly with $n$.
The switch to table-free evaluation at $65536$ limbs is again a matter of precomputation and not of the warm speed.
The advantage of the 32 Gaussian primes shows in the fact that the multi-prime sine and cosine together cost only about $1.1$ times as much as the multi-prime exponential above $2600$ limbs (between $1.0$ and $1.3$ times at the individual sizes).

\subsection{The cost in multiplications}\label{sec:bench-em}

\begin{figure}[t]
\centering
\includegraphics[width=\textwidth]{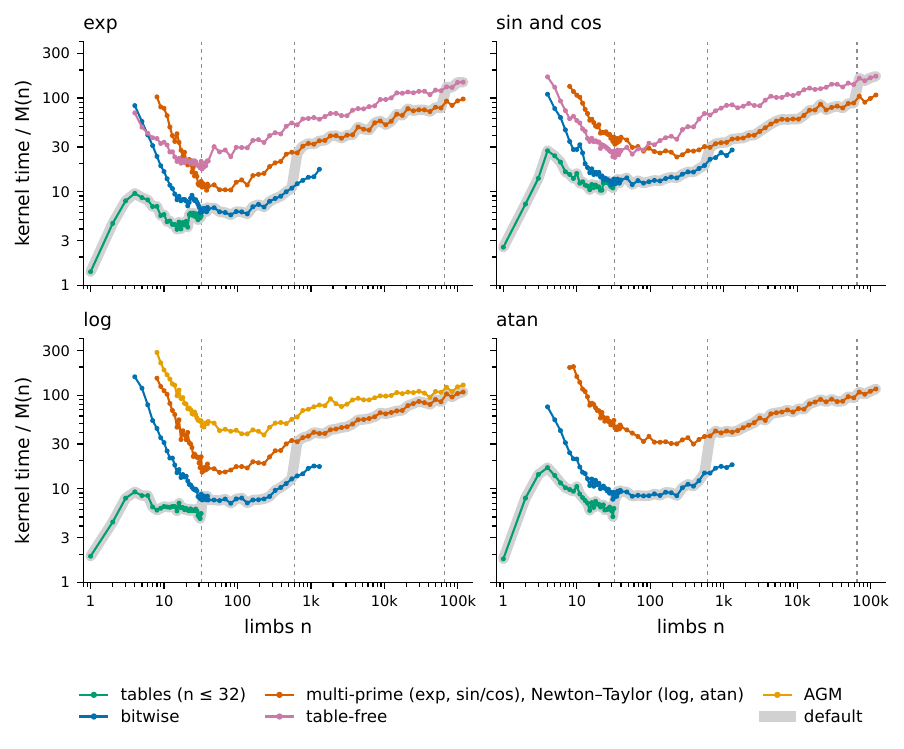}
\caption{Time of each kernel divided by the time $\M(n)$ of one $n \times n$-limb product (\code{flint_mpn_mul_n}) at the same $n$. The grey band follows the default dispatch.
Same kernel measurements as in \cref{fig:kernels}.}
\label{fig:emratio}
\end{figure}

A machine-independent way of looking at the same data is to divide the time $E(n)$ of a kernel by the time $\M(n)$ of one full multiplication at the same precision, the figure of merit used in \cite{HoevenJohansson2024}.
\Cref{fig:emratio} shows this ratio, with $\M(n)$ taken as the time of FLINT's $n \times n$-limb multiplication.

In the range of the dense tables and of the bitwise kernels the ratio is remarkably flat: an exponential costs between $4$ and $8$ multiplications from $6$ to $270$ limbs (with a minimum of $4.0$ at $15$ limbs), and $11$ at $550$ limbs;
a logarithm costs $5$ to $8.5$ multiplications in the same range, an arctangent $5$ to $12$, and the sine and cosine together $10$ to $16$ from $8$ to $390$ limbs.
(Below four limbs the ratio is smaller still, but there the cost of a multiplication is dominated by the function call.)
In this range the multiplication is quadratic or of Karatsuba type, the reduction and reconstruction cost $\Oh(r)$ additions, and the tapered series a few multiplications' worth of truncated products;
the depth $r$ grows with $n$ just fast enough to keep the total at a small constant number of multiplications.
Had the default kept the bitwise kernel beyond $600$ limbs, the exponential would cost $12$ to $17$ multiplications between $650$ and $1300$ limbs.

With the multi-prime kernels the ratio steps up to $26$ for $\exp$ at $650$ limbs and then grows slowly, to about $40$ at $2000$ limbs, $57$ at $9000$ and $78$ at $59000$ limbs, roughly like $\log n$;
the sine-cosine pair costs between $0.9$ and $1.3$ times as much as the exponential, and the logarithm and the arctangent, with their Newton--Taylor step, up to $1.3$ times as much as their forward functions.
The table-free kernels cost about $130$ to $150$ multiplications for $\exp$ and $150$ to $170$ for the sine and cosine at $70000$ to $118000$ limbs, and the AGM logarithm about $110$ to $130$, against $96$ to $108$ for the Newton--Taylor logarithm.
These ratios are larger than the operation counts of the algorithms would suggest because in the FFT range the unit itself is small:
a product that reuses transforms, a squaring ($0.7$ to $0.8$ of $\M(n)$ here) or a short product cost a larger fraction of a full multiplication than at low precision, and divisions and square roots cost two to three multiplications.

\subsection{First calls}\label{sec:bench-first}

\begin{table}[t]
\centering
\caption{Time of the first call of a function at a given precision in a fresh state (all caches cleared), time of a later call, and their ratio, for the ball functions of FLINT~3.7.
The precisions $36000$ and $40000$ straddle the switch from bitwise to multi-prime kernels, and $4000000$ and $4300000$ the switch to table-free kernels for $\exp$, $\sin$ and $\cos$.}
\label{tab:first}
\footnotesize
\setlength{\tabcolsep}{4pt}
\begin{tabular}{@{}rrrrrrrrrr@{}}
\toprule
 & \multicolumn{3}{c}{$\exp$} & \multicolumn{3}{c}{$\sin$ and $\cos$} & \multicolumn{3}{c}{$\log$} \\
\cmidrule(lr){2-4}\cmidrule(lr){5-7}\cmidrule(l){8-10}
Bits & first & later & ratio & first & later & ratio & first & later & ratio \\
\midrule
1024 & 10.8~\textmu s & 583~ns & 18 & 7.39~\textmu s & 1.41~\textmu s & 5.2 & 8.66~\textmu s & 859~ns & 10 \\
4096 & 960~\textmu s & 8.38~\textmu s & 115 & 625~\textmu s & 16.0~\textmu s & 39 & 1.02~ms & 9.10~\textmu s & 112 \\
16384 & 11.0~ms & 80.0~\textmu s & 137 & 4.95~ms & 161~\textmu s & 31 & 8.27~ms & 88.9~\textmu s & 93 \\
36000 & 36.6~ms & 313~\textmu s & 117 & 18.3~ms & 564~\textmu s & 33 & 33.1~ms & 367~\textmu s & 90 \\
\addlinespace
40000 & 4.69~ms & 914~\textmu s & 5.1 & 10.2~ms & 841~\textmu s & 12 & 7.12~ms & 980~\textmu s & 7.3 \\
65536 & 7.32~ms & 1.67~ms & 4.4 & 16.4~ms & 1.75~ms & 9.4 & 11.8~ms & 1.95~ms & 6.0 \\
262144 & 42.3~ms & 11.0~ms & 3.8 & 88.2~ms & 11.7~ms & 7.5 & 70.2~ms & 13.0~ms & 5.4 \\
1048576 & 234~ms & 69.7~ms & 3.4 & 498~ms & 78.5~ms & 6.3 & 310~ms & 73.2~ms & 4.2 \\
4000000 & 1.32~s & 439~ms & 3.0 & 2.73~s & 490~ms & 5.6 & 1.65~s & 478~ms & 3.4 \\
\addlinespace
4300000 & 699~ms & 707~ms & 1.0 & 844~ms & 811~ms & 1.0 & 1.85~s & 513~ms & 3.6 \\
\bottomrule
\end{tabular}

\medskip
\begin{tabular}{@{}rrrrrrr@{}}
\toprule
 & \multicolumn{2}{c}{FLINT 3.7} & \multicolumn{2}{c}{FLINT 3.6.0} & \multicolumn{2}{c}{MPFR 4.2.1} \\
\cmidrule(lr){2-3}\cmidrule(lr){4-5}\cmidrule(l){6-7}
Bits & $\exp$ & $\log$ & $\exp$ & $\log$ & $\exp$ & $\log$ \\
\midrule
4096 & 960~\textmu s & 1.02~ms & 127~\textmu s & 131~\textmu s & 233~\textmu s & 215~\textmu s \\
16384 & 11.0~ms & 8.27~ms & 1.46~ms & 1.76~ms & 775~\textmu s & 1.59~ms \\
65536 & 7.32~ms & 11.8~ms & 11.6~ms & 12.6~ms & 7.28~ms & 13.6~ms \\
262144 & 42.3~ms & 70.2~ms & 75.6~ms & 85.2~ms & 62.5~ms & 112~ms \\
1048576 & 234~ms & 310~ms & 432~ms & 459~ms & 393~ms & 696~ms \\
4194304 & 696~ms & 1.81~s & 1.22~s & 1.28~s & 2.19~s & 4.05~s \\
\bottomrule
\end{tabular}
\\[2pt]{\footnotesize Second table: time of the first call only, for the three libraries.}
\end{table}

\begin{figure}[t]
\centering
\includegraphics[width=\textwidth]{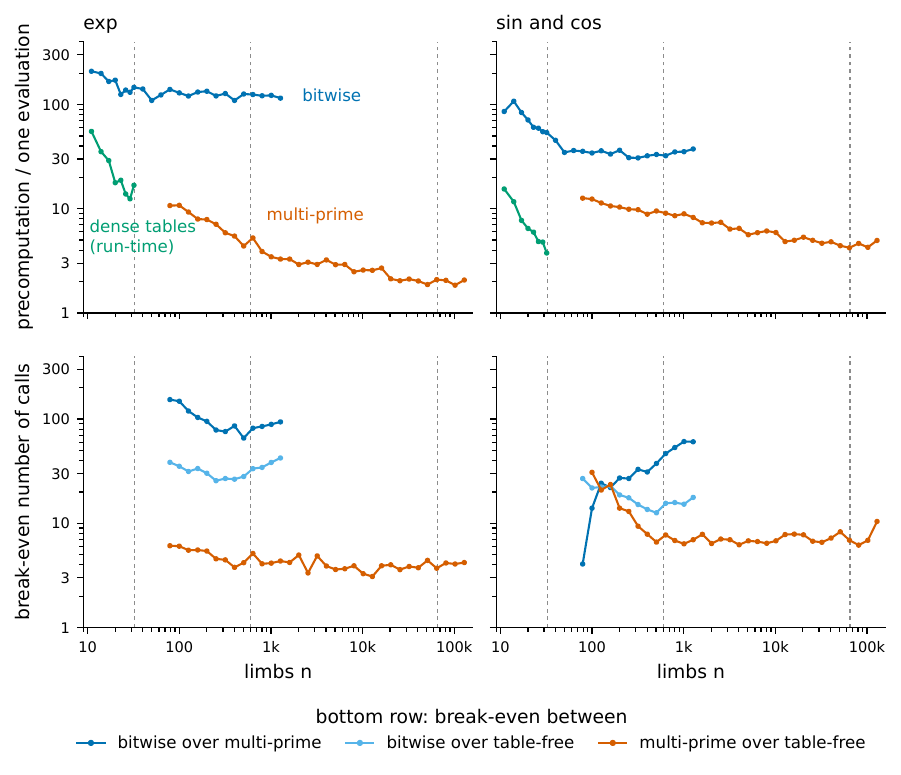}
\caption{Top: precomputation time of each table-based kernel in units of one evaluation with warm tables, as a function of the number of limbs.
Bottom: number of evaluations at one precision from which the kernel with the larger precomputation is cheaper in total than the other, for three pairs of kernels.
The dashed lines mark the default switches after $32$, $600$ and $65536$ limbs.}
\label{fig:precomp}
\end{figure}

All the measurements so far are for warm caches.
As explained in \cref{sec:mptradeoff}, the implementation is optimised for repeated evaluation at low precision and has to balance the first call against later ones at high precision;
this subsection measures the quantities on which that balance rests.
\Cref{tab:first} gives the time of the first call at a new precision through the ball functions, and \cref{fig:precomp} the precomputation of each kernel in units of one evaluation,
together with the number of evaluations from which a kernel with a larger precomputation pays off against a cheaper one.

\subsubsection*{Precomputation in units of one evaluation}
The dense kernels from $11$ to $32$ limbs build their tables at run time in $10$ to $45$~\textmu s (for $\exp$, the cost of $13$ to $56$ evaluations), once per size and per function; below $11$ limbs the tables are static.
A bitwise table costs $110$ to $140$ evaluations for $\exp$ between $40$ and $1300$ limbs, $90$ to $140$ for $\logp$, $45$ to $65$ for $\atan$ and $31$ to $45$ for the sine and cosine
(whose evaluation is itself about twice as expensive); the ratio is almost independent of $n$, so the absolute time grows like that of an evaluation:
$2$~ms at $100$ limbs, $9$~ms at $250$ limbs, $45$~ms at $640$ limbs and $124$~ms at $1270$ limbs for $\exp$.
The constants of the multi-prime reduction cost $4$ to $11$ evaluations of $\exp$ up to $600$ limbs and $2$ to $5$ beyond ($9$ to $13$ and $4$ to $9$ evaluations of the sine-cosine pair, for 32 constants instead of 13),
decreasing slowly with $n$: $5$~ms at $640$ limbs, $1.3$~s at $65000$ limbs and $3.2$~s at $129000$ limbs for $\exp$.
The table-free kernels have no precomputation.

\subsubsection*{Break-even counts}
The lower part of \cref{fig:precomp} turns these numbers into the question that a caller faces.
For the exponential, the bitwise kernel is cheaper in total than the multi-prime kernel only after $65$ to $150$ evaluations at the same precision (about $85$ around $600$ limbs), and cheaper than the table-free kernel after $25$ to $40$;
the multi-prime kernel pays off against the table-free one after $3$ to $6$ evaluations at every size from $80$ to $129000$ limbs.
For the sine and cosine the corresponding numbers are $25$ to $60$ (bitwise over multi-prime, from $200$ limbs), $13$ to $27$ (bitwise over table-free) and $6$ to $10$ (multi-prime over table-free, from $600$ limbs).
These figures agree with the rule of thumb of \cite[Section~VI.A]{HoevenJohansson2024}, which recommends bitwise tables for more than about $10^2$ evaluations and Diophantine tables for more than about $10$.

\subsubsection*{The default thresholds}
The break-even counts hardly depend on the precision, so they cannot by themselves determine where the default should change; what changes with the precision is the absolute price of guessing wrong.
Below $600$ limbs a bitwise table costs at most a few tens of milliseconds, which a caller who needed only one value will not notice, while a caller who needs many values gains a factor two on each;
the default therefore builds the table.
At $600$ limbs the table costs about $40$~ms against $5$~ms for the multi-prime constants, and it grows faster than linearly from there;
this is where the default starts to protect the caller who makes few evaluations, at the price of a factor of about $2.5$ for the caller who makes many
(in \cref{tab:first}, $0.31$~ms at $36000$ bits against $0.91$~ms at $40000$ bits for later exponentials, and $37$ against $4.7$~ms for the first one).
At $65536$ limbs the same choice is made between the multi-prime constants, which take one to three seconds, and no precomputation at all,
at the price of a factor $1.5$ for later calls ($1.3$~s against $0.7$~s for the first exponential on the two sides of the switch, $0.44$ against $0.71$~s for later ones).
A caller who knows that many evaluations will follow can call the faster kernel directly; an interface for setting the thresholds at run time, or a strategy that builds the tables after a number of calls at one precision, would make this automatic, and neither exists at present.

\subsubsection*{First calls across libraries}
The second part of \cref{tab:first} compares first calls with those of FLINT~3.6 and MPFR.
FLINT~3.6 also precomputed constants at high precision, and its first exponential is $1.6$ to $1.9$ times slower than that of FLINT~3.7 from $65536$ bits on.
At $4096$ and $16384$ bits the first call of the new code is about $7.5$ times slower than that of the old, and slower than MPFR's, which precomputes almost nothing:
at $16384$ bits a single exponential costs $11$~ms with FLINT~3.7, $1.5$~ms with FLINT~3.6 and $0.8$~ms with MPFR.
This is the regime that the design gives up deliberately: in absolute terms the difference is ten milliseconds, paid once per precision and per function, and it is recovered after about sixty evaluations.
The logarithm and the arctangent at $4 \cdot 10^6$ bits and above, whose first call is slower than in FLINT~3.6 ($1.8$~s against $1.3$~s for the logarithm at $2^{22}$ bits), are a different matter, to which we turn next.

\subsection{The inverse functions at very high precision}\label{sec:bench-inv}

\begin{table}[t]
\centering
\caption{The kernels for $-\log x$ and $\atan x$ at $n$ limbs with different forward functions: the Newton--Taylor step over the multi-prime kernel (`mp', the present default at all sizes above $600$ limbs),
the same step over the table-free kernel (`tf'), and the AGM logarithm. First call with all caches cleared, and a later call.}
\label{tab:invfwd}
\footnotesize
\setlength{\tabcolsep}{3.4pt}
\begin{tabular}{@{}rrrrrrrrrrr@{}}
\toprule
 & \multicolumn{6}{c}{$-\log x$} & \multicolumn{4}{c}{$\atan x$} \\
\cmidrule(lr){2-7}\cmidrule(l){8-11}
 & \multicolumn{3}{c}{first call} & \multicolumn{3}{c}{later calls} & \multicolumn{2}{c}{first call} & \multicolumn{2}{c}{later calls} \\
\cmidrule(lr){2-4}\cmidrule(lr){5-7}\cmidrule(lr){8-9}\cmidrule(l){10-11}
$n$ & mp & tf & AGM & mp & tf & AGM & mp & tf & mp & tf \\
\midrule
1024 & 10.5~ms & 5.78~ms & 6.62~ms & 1.92~ms & 3.18~ms & 3.83~ms & 20.1~ms & 6.06~ms & 2.02~ms & 4.27~ms \\
4096 & 63.0~ms & 38.6~ms & 36.2~ms & 11.7~ms & 19.6~ms & 20.6~ms & 102~ms & 36.7~ms & 13.7~ms & 24.1~ms \\
16384 & 256~ms & 127~ms & 201~ms & 74.9~ms & 117~ms & 115~ms & 542~ms & 158~ms & 93.1~ms & 151~ms \\
65536 & 1.48~s & 708~ms & 1.09~s & 512~ms & 683~ms & 629~ms & 2.91~s & 873~ms & 554~ms & 864~ms \\
131072 & 3.50~s & 1.67~s & 2.50~s & 1.26~s & 1.66~s & 1.40~s & 6.53~s & 2.15~s & 1.29~s & 2.15~s \\
262144 & 7.90~s & 3.95~s & 5.68~s & 2.88~s & 3.95~s & 3.32~s & 15.2~s & 5.01~s & 3.03~s & 5.04~s \\
524288 & 18.7~s & 9.18~s & 12.9~s & 6.94~s & 9.37~s & 7.59~s & 37.2~s & 11.8~s & 7.99~s & 11.6~s \\
1048576 & 44.0~s & 22.4~s & 29.3~s & 17.1~s & 22.3~s & 16.7~s & 81.4~s & 28.7~s & 19.0~s & 28.3~s \\
\bottomrule
\end{tabular}
\end{table}

As noted in \cref{rem:invfwd}, the logarithm and the arctangent currently keep the multi-prime forward kernels above $65536$ limbs, where the forward functions themselves have become table-free.
The Newton--Taylor step can be run over either forward kernel, and \cref{tab:invfwd} compares the two, together with the AGM logarithm, counting the first call.

With the table-free forward kernel the first call is about twice as fast for the logarithm and three times as fast for the arctangent at every size in the table, and it needs no constants at all;
later calls are $1.3$ to $1.7$ times slower for the logarithm and $1.45$ to $2.1$ times slower for the arctangent.
The multi-prime forward kernel pays off after $4$ to $6$ logarithms or $6$ to $8$ arctangents at the same precision, independently of the size.
These are the same break-even counts as for the exponential and for the sine and cosine (\cref{sec:bench-first}), so the measurements give no reason to place the threshold for the inverse functions elsewhere than for the forward functions,
unless the inverse functions are expected to be called more often at a given precision.
At $65536$ limbs the difference is $1.5$~s against $0.7$~s for the first logarithm and $0.51$ against $0.68$~s for later ones.

The AGM enters the comparison earlier than the warm timings of \cref{sec:bench-agm} suggest.
Once the forward kernel is table-free, the AGM logarithm with cached $\pi$ and $\log 2$ is the faster of the two table-free methods from about $16000$ limbs on, by $8\%$ at $65536$ limbs and $25\%$ at $2^{20}$ limbs,
and it is within $15\%$ of the Newton--Taylor step over the multi-prime kernel from $1.3 \cdot 10^5$ limbs and level with it at $2^{20}$ limbs.
For a first call with nothing cached it is $1.3$ to $1.6$ times slower than the Newton--Taylor step over the table-free kernel, because it has to compute $\pi$ and $\log 2$;
but $\log 2$ is needed in any case for arguments outside $[1/2, 1)$, and $\pi$ is cheap by comparison (\cref{tab:const}).
A natural rule above the threshold is therefore the table-free Newton--Taylor step when neither constant is available and the AGM as soon as they are.
For the arctangent there is no such alternative (\cref{sec:agm-atan}), and the choice is between the two forward kernels only.

\subsection{Wrappers}\label{sec:bench-wrap}

\begin{table}[t]
\centering
\caption{Time per call through the different interfaces at the same precision: the limb-ball function of \code{mp_real}, the ball function of \code{arb}, the floating-point function of \code{nfloat} (about one ulp),
and the functions of \code{arf} in the relaxed truncating mode (below one ulp) and with correct rounding to nearest; for comparison \code{arb} and \code{nfloat} in FLINT~3.6.0.}
\label{tab:wrap}
\footnotesize
\setlength{\tabcolsep}{4pt}
\begin{tabular}{@{}lrrrrrrrr@{}}
\toprule
 & & \multicolumn{5}{c}{FLINT 3.7} & \multicolumn{2}{c}{FLINT 3.6.0} \\
\cmidrule(lr){3-7}\cmidrule(l){8-9}
 & Bits & \code{mp_real} & \code{arb} & \code{nfloat} & \code{arf} relaxed & \code{arf} nearest & \code{arb} & \code{nfloat} \\
\midrule
$\exp$ & 64 & 45.7~ns & 31.0~ns & 22.3~ns & 30.1~ns & 31.3~ns & 175~ns & 223~ns \\
 & 128 & 60.5~ns & 52.6~ns & 42.5~ns & 49.1~ns & 51.1~ns & 252~ns & 320~ns \\
 & 256 & 121~ns & 133~ns & 116~ns & 128~ns & 138~ns & 379~ns & 494~ns \\
 & 1024 & 649~ns & 646~ns & 622~ns & 673~ns & 660~ns & 3.36~\textmu s & 3.53~\textmu s \\
 & 4096 & 8.33~\textmu s & 8.52~\textmu s & 8.00~\textmu s & 8.61~\textmu s & 8.31~\textmu s & 26.9~\textmu s & 30.1~\textmu s \\
\addlinespace
$\log$ & 64 & 35.2~ns & 27.1~ns & 19.2~ns & 24.9~ns & 27.6~ns & 153~ns & 219~ns \\
 & 128 & 55.9~ns & 44.8~ns & 38.7~ns & 43.8~ns & 44.9~ns & 235~ns & 318~ns \\
 & 256 & 110~ns & 132~ns & 121~ns & 128~ns & 132~ns & 350~ns & 478~ns \\
 & 1024 & 877~ns & 936~ns & 919~ns & 942~ns & 920~ns & 2.95~\textmu s & 2.88~\textmu s \\
 & 4096 & 9.63~\textmu s & 9.48~\textmu s & 9.83~\textmu s & 9.57~\textmu s & 9.51~\textmu s & 34.8~\textmu s & 38.2~\textmu s \\
\addlinespace
$\sin,\cos$ & 64 & 50.3~ns & 45.7~ns & 35.5~ns & 43.3~ns & 44.9~ns & 198~ns & 519~ns \\
 & 128 & 82.8~ns & 75.7~ns & 65.7~ns & 77.4~ns & 77.3~ns & 274~ns & 684~ns \\
 & 256 & 247~ns & 300~ns & 268~ns & 305~ns & 303~ns & 501~ns & 1.37~\textmu s \\
 & 1024 & 1.40~\textmu s & 1.63~\textmu s & 1.58~\textmu s & 1.56~\textmu s & 1.58~\textmu s & 4.23~\textmu s & 8.08~\textmu s \\
 & 4096 & 16.3~\textmu s & 16.8~\textmu s & 16.1~\textmu s & 16.4~\textmu s & 16.6~\textmu s & 41.5~\textmu s & 83.1~\textmu s \\
\addlinespace
$\atan$ & 64 & 62.8~ns & 43.7~ns & 35.1~ns & 40.3~ns & 41.4~ns & 156~ns & 232~ns \\
 & 128 & 101~ns & 74.0~ns & 70.2~ns & 75.8~ns & 77.1~ns & 224~ns & 304~ns \\
 & 256 & 182~ns & 199~ns & 189~ns & 193~ns & 214~ns & 363~ns & 489~ns \\
 & 1024 & 1.11~\textmu s & 1.18~\textmu s & 1.15~\textmu s & 1.18~\textmu s & 1.15~\textmu s & 3.62~\textmu s & 3.59~\textmu s \\
 & 4096 & 11.5~\textmu s & 12.6~\textmu s & 12.2~\textmu s & 12.2~\textmu s & 12.1~\textmu s & 51.9~\textmu s & 54.3~\textmu s \\
\addlinespace
\bottomrule
\end{tabular}
\end{table}

\Cref{tab:wrap} compares the interfaces of \cref{sec:wrappers} at equal precision.
At 64 and 128 bits, where the register fast paths apply, \code{nfloat} is the cheapest interface (\BNwrapN~ns for an exponential at 64 bits), followed by \code{arf} and \code{arb} (\BNwrapF{} and \BNwrapB~ns);
the generic limb-ball entry point of \code{mp_real}, which has no fast path, costs \BNwrapM~ns.
Compared with the time of the bare one-limb kernel (\BNkexpA~ns, \cref{tab:kern-small}), the interfaces thus add $20$ to $40$~ns for argument reduction, conversion, error bounds and rounding; this overhead, and no longer the function itself, dominates at one limb.
From 256 bits on the interfaces are within ten to twenty per cent of each other, which is hardly more than the noise.
Correct rounding costs nothing measurable relative to the relaxed mode.
In FLINT~3.6 the \code{nfloat} functions were wrappers around \code{arb} and slower than it; they are now $7$ to $15$ times faster at 64 bits.

\subsection{Constants}\label{sec:bench-const}

\begin{table}[t]
\centering
\caption{Time to compute constants from scratch (no cached values) at $10^4$ to $10^7$ decimal digits:
$\pi$, $\log 2$, the logarithms of the first 13 primes, and the arguments of the first 13 and 32 Gaussian primes (\cref{sec:machin}).}
\label{tab:const}
\footnotesize
\setlength{\tabcolsep}{2.7pt}
\begin{tabular}{@{}lrrrrrrrrrrr@{}}
\toprule
 & \multicolumn{3}{c}{$\pi$} & \multicolumn{3}{c}{$\log 2$} & \multicolumn{2}{c}{13 logarithms} & \multicolumn{2}{c}{13 arguments} & 32 arg. \\
\cmidrule(lr){2-4}\cmidrule(lr){5-7}\cmidrule(lr){8-9}\cmidrule(lr){10-11}\cmidrule(l){12-12}
Digits & 3.7 & 3.6 & MPFR & 3.7 & 3.6 & MPFR & 3.7 & 3.6 & 3.7 & 3.6 & 3.7 \\
\midrule
$10^4$ & 492~\textmu s & 888~\textmu s & 794~\textmu s & 790~\textmu s & 1.52~ms & 2.48~ms & 2.70~ms & 3.75~ms & 2.69~ms & 3.38~ms & 6.21~ms \\
$10^5$ & 6.58~ms & 13.0~ms & 32.1~ms & 12.2~ms & 25.8~ms & 62.4~ms & 41.8~ms & 77.9~ms & 45.0~ms & 80.5~ms & 101~ms \\
$10^6$ & 115~ms & 199~ms & 686~ms & 227~ms & 420~ms & 1.11~s & 688~ms & 1.23~s & 795~ms & 1.41~s & 1.70~s \\
$10^7$ & 1.89~s & 3.50~s & 11.8~s & 3.75~s & 7.19~s & 22.4~s & 11.1~s & 19.5~s & 12.3~s & 21.7~s & 27.1~s \\
\bottomrule
\end{tabular}
\end{table}

\Cref{tab:const} gives the time to compute the constants of \cref{sec:constants} without any cached value.
(At $10^3$ digits both versions of FLINT read $\pi$ and $\log 2$ from static tables, so that size is omitted.)
The Chudnovsky series for $\pi$ is $1.7$ to $2.0$ times faster than in FLINT~3.6, which used the same series: the gain comes from the binary splitting itself (\cref{sec:bsplit}) and from the final division and square root.
For $\log 2$ the gain is a factor $1.9$ to $2.1$, to which the series \eqref{eq:log2} contributes in addition.
A million digits of $\pi$ take \BNpiM~s and a million digits of $\log 2$ \BNlogM~s; MPFR needs $6$ and $5$ times longer.
The 13 prime logarithms cost about three times as much as $\log 2$ alone, and are $1.4$ to $1.9$ times faster than in FLINT~3.6;
the 32 Gaussian arguments cost $2.1$ to $2.3$ times as much as 13.

\subsection{Roots of unity}\label{sec:bench-unitroots}

\begin{table}[t]
\centering
\caption{$\sin(\pi P/Q)$ and $\cos(\pi P/Q)$ together by \code{arb_sin_cos_pi_fmpq}, for six denominators $Q$ ($P \approx Q/3$) and by precision in bits.
Top: time in FLINT~3.7. Middle: time of the general sine and cosine in FLINT~3.7 applied to an enclosure of $\pi P/Q$, divided by the time above. Bottom: time of the same function in FLINT~3.6.0 divided by its time in FLINT~3.7. Warm caches.}
\label{tab:unitroots}
\small
\begin{tabular}{@{}rrrrrrr@{}}
\toprule
Bits & $Q = 7$ & $32$ & $97$ & $1009$ & $65537$ & $2^{32} + 15$ \\
\midrule
\multicolumn{7}{@{}l}{\emph{Time, FLINT 3.7}} \\
1024 & 1.80~\textmu s & 1.96~\textmu s & 1.80~\textmu s & 1.86~\textmu s & 1.83~\textmu s & 1.85~\textmu s \\
4096 & 10.1~\textmu s & 8.33~\textmu s & 16.2~\textmu s & 16.2~\textmu s & 16.3~\textmu s & 15.7~\textmu s \\
16384 & 53.4~\textmu s & 59.6~\textmu s & 119~\textmu s & 154~\textmu s & 156~\textmu s & 162~\textmu s \\
65536 & 340~\textmu s & 514~\textmu s & 694~\textmu s & 957~\textmu s & 1.46~ms & 1.63~ms \\
262144 & 1.66~ms & 2.61~ms & 3.32~ms & 4.33~ms & 7.10~ms & 13.1~ms \\
1048576 & 8.65~ms & 12.8~ms & 15.7~ms & 21.6~ms & 33.1~ms & 62.8~ms \\
4194304 & 37.7~ms & 59.0~ms & 72.8~ms & 98.9~ms & 162~ms & 299~ms \\
8388608 & 80.5~ms & 123~ms & 154~ms & 215~ms & 332~ms & 643~ms \\
\addlinespace
\multicolumn{7}{@{}l}{\emph{General kernel on $\pi P/Q$ (FLINT 3.7), relative to the above}} \\
1024 & 1.0 & 0.8 & 1.0 & 0.9 & 1.0 & 1.0 \\
4096 & 1.7 & 1.9 & 1.0 & 1.0 & 1.0 & 1.0 \\
16384 & 2.8 & 2.6 & 1.4 & 1.0 & 1.0 & 1.0 \\
65536 & 4.8 & 3.3 & 2.3 & 1.6 & 1.1 & 1.0 \\
262144 & 7.0 & 4.7 & 3.5 & 2.8 & 1.8 & 1.0 \\
1048576 & 9.2 & 6.3 & 5.5 & 3.8 & 2.6 & 1.3 \\
4194304 & 21 & 13 & 11 & 8.1 & 4.9 & 2.7 \\
8388608 & 24 & 15 & 12 & 8.6 & 5.6 & 3.0 \\
\addlinespace
\multicolumn{7}{@{}l}{\emph{FLINT 3.6.0, relative to FLINT 3.7}} \\
1024 & 2.4 & 2.1 & 2.1 & 2.1 & 2.2 & 2.1 \\
4096 & 1.7 & 1.0 & 2.0 & 2.3 & 1.9 & 2.3 \\
16384 & 1.3 & 1.1 & 2.9 & 1.9 & 1.8 & 1.8 \\
65536 & 1.5 & 1.1 & 3.3 & 3.7 & 2.5 & 2.4 \\
262144 & 2.3 & 2.0 & 4.2 & 8.4 & 4.7 & 2.5 \\
1048576 & 2.0 & 1.9 & 4.1 & 10 & 6.6 & 3.6 \\
4194304 & 2.1 & 1.8 & 3.9 & 16 & 9.5 & 5.4 \\
8388608 & 2.0 & 1.9 & 3.8 & 17 & 11 & 5.8 \\
\bottomrule
\end{tabular}
\end{table}

\Cref{tab:unitroots} measures the algebraic methods of \cref{sec:unitroots} through the ball function, for denominators with $3$ to $33$ bits:
$Q = 32$ is served by half-angle steps, the others by the Chebyshev iteration where the selection rule admits it.
At 1024 bits the general kernel is used for all of them, and there is nothing to gain.
From 4096 bits the small denominators benefit, and the advantage grows with the precision and decreases with the denominator, as the cost $\Oh(\M(n) \log Q)$ predicts:
at $2^{20}$ bits the algebraic method is $9$ times faster than the general kernel for $Q = 7$, $4$ times for $Q = 1009$ and $1.3$ times for $Q = 2^{32} + 15$;
above $65536$ limbs, where the general kernel has no tables, the factors are $21$ to $24$, $8$ to $9$ and about $3$.
In units of one multiplication, both values for $Q = 7$ cost between $4$ and $8$ multiplications at every precision from $16384$ to $8 \cdot 10^6$ bits, the cost of a few square roots:
the roots of unity of small order are obtained in essentially the time of an algebraic operation.

FLINT~3.6 also had closed forms and half-angle steps, and for $Q = 7$ and $Q = 32$ the new code is $1$ to $2.4$ times faster.
For odd denominators the old code refined a root of the minimal polynomial up to $Q = 1000$ and used the general functions beyond, and the gain is larger:
a factor $2$ to $4$ for $Q = 97$, up to $17$ for $Q = 1009$, where the old code falls back on the general functions while the Chebyshev iteration still applies, and $2$ to $11$ for $Q = 65537$.

\subsection{The AGM}\label{sec:bench-agm}

\begin{table}[t]
\centering
\caption{The AGM against series methods at $n$ limbs. Left: $\pi$ by the Chudnovsky series and by the AGM (Brent--Salamin iteration in limb-ball arithmetic), and their ratio.
Right: $e^x$ by the default kernel (multi-prime up to $65536$ limbs), by the faster of the two table-free methods, and by Newton's method on the AGM logarithm, with the ratio of the last two; and $\log x$ by the default method.}
\label{tab:agm}
\footnotesize
\setlength{\tabcolsep}{4pt}
\begin{tabular}{@{}rrrrrrrrr@{}}
\toprule
 & \multicolumn{3}{c}{$\pi$} & \multicolumn{4}{c}{$\exp$} & $\log$ \\
\cmidrule(lr){2-4}\cmidrule(lr){5-8}\cmidrule(l){9-9}
$n$ & series & AGM & ratio & default & table-free & AGM & ratio & default \\
\midrule
256 & 115~\textmu s & 389~\textmu s & 3.4 & 72.0~\textmu s & 376~\textmu s & 529~\textmu s & 1.41 & 89.2~\textmu s \\
1024 & 903~\textmu s & 3.05~ms & 3.4 & 1.61~ms & 3.13~ms & 4.45~ms & 1.42 & 2.00~ms \\
4096 & 4.91~ms & 17.3~ms & 3.5 & 11.7~ms & 19.1~ms & 24.6~ms & 1.29 & 13.0~ms \\
16384 & 28.7~ms & 91.7~ms & 3.2 & 69.3~ms & 124~ms & 140~ms & 1.12 & 78.6~ms \\
65536 & 147~ms & 468~ms & 3.2 & 708~ms & 693~ms & 714~ms & 1.03 & 509~ms \\
131072 & 340~ms & 1.08~s & 3.2 & 1.64~s & 1.68~s & 1.72~s & 1.02 & 1.26~s \\
262144 & 759~ms & 2.47~s & 3.3 & 4.18~s & 4.23~s & 3.85~s & 0.91 & 3.07~s \\
524288 & 1.85~s & 5.45~s & 2.9 & 9.63~s & 9.35~s & 8.79~s & 0.94 & 7.24~s \\
1048576 & 4.17~s & 12.7~s & 3.1 & 23.0~s & 22.2~s & 20.7~s & 0.93 & 18.2~s \\
\bottomrule
\end{tabular}

\medskip
\begin{tabular}{@{}rrrr@{}}
\toprule
$n$ & Newton--Taylor & AGM (Sasaki--Kanada) & ratio \\
\midrule
131072 & 1.22~s & 1.43~s & 1.17 \\
262144 & 3.14~s & 3.32~s & 1.05 \\
524288 & 7.47~s & 7.65~s & 1.02 \\
1048576 & 17.6~s & 17.8~s & 1.01 \\
\bottomrule
\end{tabular}
\\[2pt]{\footnotesize Second table: the two kernels for $-\log x$, $x \in [1/2, 1)$, with warm constants.}
\end{table}

\begin{table}[t]
\centering
\caption{The arctangent by the AGM at $n$ limbs. Top: prototypes in \code{arb} arithmetic at a fixed working precision on the machine of this section
(\cref{alg:atan-agm} without and with a precomputed chain, and the complex AGM), against the default ball arctangent with warm caches.
Bottom: the rigorous experimental implementation in \code{mp_real} (variable-precision steps, error bounds; not part of FLINT~3.7), measured separately on a two-core machine of the same class;
times in seconds, with the Newton--Taylor and AGM kernels for the logarithm for comparison.}
\label{tab:atanagm}
\footnotesize
\setlength{\tabcolsep}{4pt}
\begin{tabular}{@{}rrrrrrrr@{}}
\toprule
 & & \multicolumn{2}{c}{real AGM (\cref{alg:atan-agm})} & complex & \multicolumn{3}{c}{ratios of times} \\
\cmidrule(lr){3-4}\cmidrule(l){6-8}
$n$ & default & plain & cached & AGM & plain/complex & cached/complex & cached/default \\
\midrule
64 & 10.3~\textmu s & 207~\textmu s & 144~\textmu s & 238~\textmu s & 0.87 & 0.61 & 14 \\
256 & 107~\textmu s & 1.93~ms & 1.46~ms & 2.20~ms & 0.88 & 0.66 & 14 \\
1024 & 2.02~ms & 12.8~ms & 8.42~ms & 16.6~ms & 0.77 & 0.51 & 4.2 \\
4096 & 13.4~ms & 68.7~ms & 44.7~ms & 94.5~ms & 0.73 & 0.47 & 3.3 \\
11664 & 60.0~ms & 253~ms & 158~ms & 335~ms & 0.76 & 0.47 & 2.6 \\
39366 & 277~ms & 1.00~s & 620~ms & 1.40~s & 0.72 & 0.44 & 2.2 \\
132859 & 1.41~s & 4.41~s & 2.70~s & 6.47~s & 0.68 & 0.42 & 1.9 \\
199288 & 2.41~s & 7.61~s & 4.72~s & 10.4~s & 0.73 & 0.45 & 2.0 \\
\bottomrule
\end{tabular}

\medskip
\begin{tabular}{@{}rrrrrrrr@{}}
\toprule
 & & \multicolumn{4}{c}{$\atan$} & \multicolumn{2}{c}{$-\log$} \\
\cmidrule(lr){3-6}\cmidrule(l){7-8}
$n$ & bits & Newton--Taylor & real AGM & cached chain & complex AGM & Newton--Taylor & AGM \\
\midrule
1024 & $6.6 \cdot 10^4$ & 0.0026 & 0.0167 & 0.0099 & 0.0181 & 0.0023 & 0.0046 \\
11664 & $7.5 \cdot 10^5$ & 0.079 & 0.271 & 0.175 & 0.350 & 0.059 & 0.102 \\
39366 & $2.5 \cdot 10^6$ & 0.311 & 1.07 & 0.698 & 1.49 & 0.306 & 0.369 \\
132859 & $8.5 \cdot 10^6$ & 1.64 & 4.92 & 3.30 & 6.88 & 1.47 & 1.78 \\
199288 & $1.3 \cdot 10^7$ & 2.91 & 8.59 & 5.62 & 11.6 & 2.56 & 3.06 \\
\bottomrule
\end{tabular}
\end{table}

\Cref{tab:agm} places the AGM-based methods of \cref{sec:agm}.
The expectation, from the operation counts and from long experience with these algorithms \cite{BZ2010}, is that the AGM wins only asymptotically and only at very high precision; the measurements bear this out and locate the crossovers.

\subsubsection*{The constant $\pi$}
The AGM is about three times slower than the Chudnovsky series at every size from $256$ to $2^{20}$ limbs ($6.7 \cdot 10^7$ bits); the ratio stays between $2.9$ and $3.5$, and no crossover is in sight.
This is as it should be: the record computations of $\pi$ of the last decades have all used the Chudnovsky series, up to trillions of digits \cite{Yee}.

\subsubsection*{The logarithm}
The Sasaki--Kanada kernel is $2$ to $3$ times slower than the Newton--Taylor kernel up to a few thousand limbs (\cref{tab:kern-large}); the ratio then decreases steadily, to $1.2$ at $10^5$ limbs and to between $1.0$ and $1.05$ from $262144$ to $2^{20}$ limbs.
At these sizes we have only two passes of measurements, and in one of them the AGM kernel was the faster by ten to twenty per cent, so the two methods must be regarded as equally fast from about $2.5 \cdot 10^5$ limbs ($1.7 \cdot 10^7$ bits) on.
The Newton--Taylor kernel in this comparison relies on cached prime logarithms, whereas the AGM needs only $\pi$ and $\log 2$; \cref{sec:bench-inv} takes the precomputation into account.

\subsubsection*{The exponential}
The AGM exponential is a Newton--Taylor step over the AGM logarithm, started from a table-free exponential at a fraction of the precision.
Up to $32768$ limbs it is $1.7$ to $8$ times slower than the default kernel (bitwise, then multi-prime) and $1.1$ to $1.8$ times slower than the table-free kernels.
At $65536$ and $131072$ limbs the three table-free methods are within five per cent of each other, and from $262144$ limbs on the AGM exponential is the fastest of the three in the minimum over our three passes, by six to nine per cent (the ratio to the best table-free method was between $0.90$ and $1.06$ in the individual passes).
This margin is of the order of the noise of long-running measurements on this machine, so we do not claim more than parity.
The crossover between the bit-burst algorithm and the AGM for the exponential thus lies near $10^7$ bits in this implementation, where both are optimised to a comparable degree.

\subsubsection*{The arctangent}
\Cref{tab:atanagm} reports two experiments with the algorithms of \cref{sec:agm-atan}.
The first is a set of prototypes written for this paper in \code{arb} arithmetic, without variable precision in the late steps and with heuristic stopping criteria; they serve to verify \cref{prop:atan-agm} numerically
(the results agree with the default arctangent to the working precision up to $1.3 \cdot 10^7$ bits, in $2 \log_2 p$ steps as predicted) and to compare the iterations with each other.
The real iteration is $1.15$ to $1.5$ times faster than the complex AGM (about $1.4$ from $4000$ limbs on), and $1.5$ to $2.4$ times faster with the cached chain (about $2.2$ from $4000$ limbs on),
in agreement with the operation counts of \cref{sec:agm-atan}.
Against the default arctangent, however, even the cached variant is $2$ times slower at $1.3 \cdot 10^7$ bits (the plain one $3.2$ times), and $14$ times slower at $16384$ bits.

The second experiment is a rigorous implementation of \cref{alg:atan-agm} in limb-ball arithmetic on an experimental branch of FLINT,
with steps at decreasing precision and the constant $\log 2$ in place of $\pi$.
Its timings, in the lower part of \cref{tab:atanagm}, were measured on a different machine and are to be compared with each other only.
They confirm the prototype: the real iteration gains a factor $1.1$ to $1.4$ over the complex AGM and a factor $1.8$ to $2.1$ with the cached chain, and it remains $3$ times slower than the Newton--Taylor arctangent at $1.3 \cdot 10^7$ bits, $1.9$ times with the cached chain.
The ratio of an AGM-based time to the corresponding Newton--Taylor time, multiplied by $\log_2 p$, is roughly constant from $10^6$ to $10^7$ bits in these data.
Extrapolating with this crude model puts the crossover with the Newton--Taylor step near $2^{28}$ bits for the logarithm (a little above what we measured on the machine of this section),
near $2^{45}$ bits for the real arctangent iteration with a cached chain, $2^{70}$ bits without it and $2^{94}$ bits for the complex AGM.
None of the last three is a precision at which anyone will compute; a step of the arctangent iteration would have to cost less than about two multiplications beyond the AGM step itself, instead of five and a half, to change this.
This is the quantitative reason for implementing the AGM only for the logarithm and the exponential.

\subsection{Double-word and multi-double kernels}\label{sec:bench-dfloat}

\begin{table}[t]
\centering
\caption{The \code{dfloat} kernels for $N = 1, \ldots, 4$ doubles: time per function value for the scalar function, and for the vectorised function applied to an array of $1024$ arguments, with their ratio;
for comparison the C library (\code{glibc}) at $N = 1$, and the multi-limb code of FLINT~3.7 (\code{arf} in relaxed mode, and \code{arb}) and MPFR at the same precision $53N$.}
\label{tab:dfloat}
\footnotesize
\begin{tabular}{@{}llrrrrrrr@{}}
\toprule
 & & \multicolumn{3}{c}{\code{dfloat}} & & \multicolumn{2}{c}{multi-limb} & \\
\cmidrule(lr){3-5}\cmidrule(lr){7-8}
$N$ & & scalar & vector & ratio & libm & \code{arf} & \code{arb} & MPFR \\
\midrule
1 (53 bits) & $\exp$ & 8.42~ns & 1.92~ns & 4.4 & 4.55~ns & 29.3~ns & 34.3~ns & 924~ns \\
 & $\log$ & 4.42~ns & 3.66~ns & 1.2 & 4.88~ns & 25.8~ns & 28.2~ns & 908~ns \\
 & $\sin$ & 5.87~ns & 2.66~ns & 2.2 & 5.75~ns & 39.6~ns & 44.2~ns & 983~ns \\
 & $\atan$ & 5.87~ns & 5.64~ns & 1.0 & 5.24~ns & 41.1~ns & 44.5~ns & 2.18~\textmu s \\
\addlinespace
2 (106 bits) & $\exp$ & 78.8~ns & 13.5~ns & 5.8 &  & 52.1~ns & 54.0~ns & 1.23~\textmu s \\
 & $\log$ & 59.3~ns & 22.1~ns & 2.7 &  & 44.1~ns & 45.2~ns & 1.91~\textmu s \\
 & $\sin$ & 79.3~ns & 25.3~ns & 3.1 &  & 71.4~ns & 71.9~ns & 1.51~\textmu s \\
 & $\atan$ & 73.9~ns & 23.1~ns & 3.2 &  & 77.8~ns & 73.4~ns & 2.67~\textmu s \\
\addlinespace
3 (159 bits) & $\exp$ & 159~ns & 33.2~ns & 4.8 &  & 74.4~ns & 74.1~ns & 1.52~\textmu s \\
 & $\log$ & 151~ns & 47.2~ns & 3.2 &  & 75.9~ns & 75.8~ns & 2.38~\textmu s \\
 & $\sin$ & 179~ns & 57.6~ns & 3.1 &  & 112~ns & 114~ns & 1.96~\textmu s \\
 & $\atan$ & 184~ns & 51.7~ns & 3.6 &  & 130~ns & 128~ns & 4.09~\textmu s \\
\addlinespace
4 (212 bits) & $\exp$ & 307~ns & 65.3~ns & 4.7 &  & 106~ns & 106~ns & 1.83~\textmu s \\
 & $\log$ & 294~ns & 86.2~ns & 3.4 &  & 104~ns & 110~ns & 3.35~\textmu s \\
 & $\sin$ & 327~ns & 112~ns & 2.9 &  & 241~ns & 241~ns & 2.43~\textmu s \\
 & $\atan$ & 383~ns & 104~ns & 3.7 &  & 184~ns & 182~ns & 8.19~\textmu s \\
\addlinespace
\bottomrule
\end{tabular}
\end{table}

\Cref{tab:dfloat} compares the kernels of \cref{sec:dfloat} in their scalar and vectorised forms with each other and with the multi-limb code at the same precision.
The accuracy guarantees differ (a proven bound of a few ulps for \code{dfloat}, a ball or one ulp for the multi-limb functions, correct rounding for MPFR and, in most cases, for the C library), so the comparison is one of orders of magnitude.

At $N = 1$ the scalar functions take $4$ to $8$~ns, like those of the C library, and the vectorised functions $2$ to $6$~ns per element; the exponential gains the most from vectorisation (a factor $4.4$) and the arctangent nothing.
For $N \ge 2$ the scalar functions are evaluated with error-free transformations on scalar doubles and cost $60$--$80$~ns at $N = 2$, $150$--$185$~ns at $N = 3$ and $290$--$380$~ns at $N = 4$.
The vectorised functions are $2.7$ to $5.8$ times faster per element: $13$--$25$~ns at $N = 2$, $33$--$58$~ns at $N = 3$ and $66$--$112$~ns at $N = 4$.

The comparison with the multi-limb code comes out as anticipated in \cref{sec:dfloat}.
At equal precision the scalar multi-double functions are slower than the limb-based ones, by a factor $1.0$ to $1.5$ at $N = 2$, $1.4$ to $2.1$ at $N = 3$ and $1.4$ to $2.9$ at $N = 4$:
a floating-point expansion spends many floating-point operations on what a widening $64 \times 64 \to 128$-bit multiplication with \code{mulx} and a carry chain does in one or two instructions,
and the register kernels of \cref{sec:small} exploit these scalar capabilities of the processor about as well as can be done.
Vectorised, the picture is reversed, because the SIMD unit is designed for the one kind of workload and not for the other: per element, the vectorised functions are $2$ to $4$ times faster than \code{arb} at $N = 2$, $1.6$ to $2.5$ times at $N = 3$ and $1.3$ to $2.2$ times at $N = 4$.
The expansion kernels are thus the right tool for array workloads at two to four doubles of precision, and for applications whose data are already in this form, where conversions to and from limbs would dominate;
for scalar evaluation the multi-limb functions are preferable at every precision above one double.
The advantage of the vectorised kernels shrinks as $N$ grows, because the cost of multi-double arithmetic grows quadratically with a large constant.
A vector unit with IFMA, which multiplies integers in its lanes, might change both sides of this comparison.

\subsection{Decimal functions}\label{sec:bench-decimal}

\begin{table}[t]
\centering
\caption{Correctly rounded decimal functions: \code{decfloat} in FLINT~3.7 against \code{libmpdec}~4.0.0 (through Python's \code{decimal} module, which adds interpreter overhead of the order of $0.1$~\textmu s per call), by number of decimal digits.}
\label{tab:decimal}
\small
\begin{tabular}{@{}rrrrrrr@{}}
\toprule
 & \multicolumn{4}{c}{FLINT 3.7 \code{decfloat}} & \multicolumn{2}{c}{\code{libmpdec}} \\
\cmidrule(lr){2-5}\cmidrule(l){6-7}
Digits & $\exp$ & $\log$ & $\sin$ & $\atan$ & $\exp$ & $\log$ \\
\midrule
16 & 495~ns & 556~ns & 503~ns & 493~ns & 4.25~\textmu s & 12.5~\textmu s \\
34 & 701~ns & 775~ns & 771~ns & 786~ns & 11.7~\textmu s & 25.0~\textmu s \\
100 & 1.12~\textmu s & 1.24~\textmu s & 1.40~\textmu s & 1.36~\textmu s & 27.7~\textmu s & 62.0~\textmu s \\
1000 & 15.6~\textmu s & 17.0~\textmu s & 21.8~\textmu s & 18.5~\textmu s & 9.94~ms & 12.0~ms \\
10000 & 601~\textmu s & 644~\textmu s & 814~\textmu s & 681~\textmu s & 4.73~s & 10.5~s \\
100000 & 21.6~ms & 22.6~ms & 23.7~ms & 26.3~ms & --- & --- \\
\bottomrule
\end{tabular}
\end{table}

The decimal functions (\cref{sec:decimal}) convert to binary, evaluate a ball, and convert back, so their cost is that of the binary function plus two radix conversions.
\Cref{tab:decimal} shows that the conversions dominate at low precision: at 16 and 34 digits a decimal exponential takes $0.50$ and $0.70$~\textmu s, an order of magnitude more than the binary function at the same precision,
and at $1000$ digits $16$~\textmu s, three times the binary function.
From $10^4$ digits the overhead is a factor $1.3$ to $2$.
We know of no other arbitrary-precision decimal library with fast elementary functions to compare with.
\code{libmpdec}, the library behind Python's \code{decimal} module, provides correctly rounded $\exp$ and $\ln$ (and no trigonometric functions) by algorithms intended for moderate precision;
it is $9$ to $50$ times slower at 16 to 100 digits, $600$ to $700$ times slower at $1000$ digits, and about $10^4$ times slower at $10^4$ digits, where its cost is quadratic or worse.

\subsection{The cost of a generic GMP}\label{sec:bench-gmp}

\begin{table}[t]
\centering
\caption{Time of MPFR functions running on the GMP~6.3.0 shipped by the Linux distribution (generic x86-64 code) divided by their time on the GMP built for the processor of the benchmark, as selected by the dynamic linker, for the same MPFR binary.}
\label{tab:gmp}
\small
\begin{tabular}{@{}rrrrr@{}}
\toprule
Bits & $\exp$ & $\log$ & $\sin$ & $\atan$ \\
\midrule
64 & 0.96 & 0.91 & 0.96 & 0.92 \\
256 & 1.12 & 0.93 & 0.95 & 0.91 \\
1024 & 1.04 & 1.00 & 1.10 & 0.95 \\
4096 & 1.08 & 1.13 & 1.15 & 1.11 \\
16384 & 1.16 & 1.20 & 1.12 & 1.15 \\
65536 & 1.16 & 1.17 & 1.18 & 1.27 \\
262144 & 1.21 & 1.19 & 1.23 & 1.19 \\
1048576 & 1.21 & 1.21 & 1.22 & 1.20 \\
\bottomrule
\end{tabular}
\end{table}

Finally, \cref{tab:gmp} shows what the configuration of GMP is worth to MPFR.
We ran the same MPFR binary with the distribution's GMP (the same version~6.3.0, built for generic x86-64 without processor-specific assembly) substituted at load time.
Below about $2000$ bits there is no measurable difference; above, MPFR is $1.1$ to $1.3$ times slower with the generic GMP.
The effect is real but modest, and it does not change any of the conclusions above; it is of the same order as the noise of our measurements.
The configuration of FLINT matters more for FLINT itself, whose own assembly and FFT are selected at configuration time, but we did not measure misconfigured builds of FLINT.

\subsection{Reproducibility}\label{sec:bench-noise}

The virtual machine used for these measurements is noisy, and we end with an account of how far the numbers can be trusted.
A fixed workload that fits in the first-level cache (a loop of 32-limb multiplications), timed in windows of 14~ms over 100 seconds, had its median $13\%$ and its 90th percentile about $30\%$ above its minimum;
a second process on the other virtual core made no difference, so the disturbance comes from outside the virtual machine.
In addition there were periods, lasting from seconds to minutes, in which everything ran $1.5$ to $2$ times slower.
We therefore measured every quantity in at least three separate passes, spread over about three hours, and report the minimum over the passes of the minimum over the repetitions within a pass.
The exceptions, with two passes only, are the longest computations: the curves above $4.2 \cdot 10^6$ bits, the entries for $10^7$ digits in \cref{tab:times} (a single measurement for MPFR), the second part of \cref{tab:agm}, and the rows for $36000$, $40000$, $4000000$ and $4300000$ bits in \cref{tab:first}.
In the last pass each sample was also bracketed by a reference workload and discarded unless the reference ran within $15\%$ of its best known time before and after
(\BNguardrej\% of the samples were discarded, most of them because of the ordinary noise of the reference itself);
this removes the samples taken during the grossly slow periods, but not all the noise, and the guarded pass alone is not better than the minimum of the others.

For the main curves (four passes), the two best passes agree within \BNgapmed\% at the median grid point and within \BNgapq\% at nine points out of ten; the remaining tenth are points where a single pass was distinctly faster than the others, and which may be overestimated by a similar amount in other places.
Times of long computations (seconds) cannot be minimised over many repetitions and are probably overestimated by five to fifteen per cent for all libraries alike.
The measurements added for \cref{fig:emratio,fig:precomp} and \cref{tab:invfwd,tab:unitroots,tab:atanagm} were made later on the same machine, in two guarded passes each.
For nine tenths of the points the ratio between the two passes lies between $0.88$ and $1.14$ for the multiplications, the exponential kernels and the roots of unity;
the first calls of the logarithm and arctangent kernels are the noisiest quantities of this section, with ratios between $0.8$ and $1.55$, and the break-even counts derived from them are accurate to a few tens of per cent at best.
In summary, individual times in this section are accurate to about ten per cent, ratios between libraries to about fifteen, and we have not drawn conclusions from smaller differences.
\space 
\space 
\section{Discussion}\label{sec:conclusion}

\subsubsection*{What made the difference}
Looking back at the measurements, the gains over the previous implementation have different sources in different ranges.
Below $200$ bits most of the gain is the removal of overhead: the old code went through general-purpose ball arithmetic, a two-limb reduction, and tables designed for up to $512$ bits,
whereas the register paths perform one specialised computation.
From $4$ to $32$ limbs the gain comes from the dense tables: reaching $r = 63$ with single-limb multipliers leaves a series so short that the function costs little more than a dozen multiplications.
From $33$ to $600$ limbs it comes from a table-based reduction that is several times deeper than the reduction against 13 constants which the old code used from about $2240$ bits on; the signed digits and the carry-free vector arithmetic make it cheap, the vectorised form contributing a factor of about $1.2$ to $1.4$ for the forward functions on the machine of \cref{sec:bench}.
Above that range the algorithms are the same as before in outline (multi-prime reduction, bit-burst, Newton--Taylor inversion), and the gain is the sum of many moderate improvements:
limb balls instead of general balls, tapered series, the hybrid of burst steps and series, shared and precomputed transforms, faster series for the constants, and faster division and square roots.

\subsubsection*{Design trade-offs}
Several features of the measurements that might look like weaknesses are consequences of deliberate choices, or are what the underlying arithmetic leads one to expect.
The table-based kernels buy their speed with precomputation, and the default is tuned for many evaluations at low precision and for few at high precision:
the first call at a precision between $33$ and $600$ limbs builds a table worth about a hundred evaluations, and the switches at $600$ and $65536$ limbs give up a factor of $2$ and of $1.5$ on later calls
in order to keep the first call within a few evaluations (\cref{sec:mptradeoff,sec:bench-first}).
Both limits could be made run-time parameters, or the tables could be built adaptively after a number of calls; at present the lower-level kernels must be called directly by a program that wants the other trade-off.
The gain from SIMD in the bitwise kernels, a factor $1.2$ to $1.4$, is what a vector unit without integer multiplication can give to multi-limb arithmetic;
the scalar expansion kernels of \code{dfloat} are slower than the limb kernels at equal precision because limbs use the scalar multiplier of the processor far more efficiently, and faster only when vectorised;
and the AGM overtakes the series-based methods for the logarithm and the exponential only around $10^7$ bits, and not at all for $\pi$ or, in practice, for the arctangent (\cref{sec:bench-agm}).
One behaviour is not intended: above $65536$ limbs the logarithm and the arctangent still precompute the constants of the multi-prime reduction (\cref{rem:invfwd}), which makes their first call slower than necessary; this will be revised.

\subsubsection*{Limitations}
The tuning parameters were determined on a few x86-64 machines; on other architectures the kernels are correct but the crossovers are not optimal, and on 32-bit machines the generated straight-line kernels are disabled altogether.
The error bounds of the fixed-point kernels are proved on paper and documented with the code, and they are checked by extensive randomised tests against independent high-precision evaluations, but they are not formally verified;
the long accounting-type proofs in particular would be good candidates for machine checking.
Finally, correct rounding in \code{arf} relies on Ziv's strategy, for which no bound on the number of retries is known at arbitrary precision, as in MPFR.

\subsubsection*{Further work}
Several directions remain open.
The dense tables could be extended beyond $32$ limbs with $m$-bit levels computed at run time, which would smooth the transition to the bitwise kernels.
The vector code currently uses four 64-bit lanes even where eight are available, and the redundant representation carries only the reduction and reconstruction, not the series.
More fundamentally, the implementation makes no use of AVX-512 IFMA; a design that takes vector integer multiplication as its basic operation would change the shape of the series kernels and of the argument reduction, and possibly the relation between the limb kernels and the expansion kernels of \code{dfloat}.
For the inverse functions at high precision, a direct multi-prime reduction (reducing $\log x$ by dividing $x$ by smooth rationals chosen from its leading bits) would avoid the Newton--Taylor overhead.
In the binary splitting recursion, the remaining redundancy between transforms in successive levels (truncated products near the root, and the ``FFT trading'' techniques of \cite{Hoeven2010,HoevenJohansson2024}) has not been exploited.
The same kernel architecture should apply to other functions with rich functional equations, such as the gamma function and holonomic functions.

\subsubsection*{Availability}
The code is part of FLINT (\url{https://flintlib.org}), distributed under the GNU Lesser General Public License, version~3 or later.
The benchmark programs used in \cref{sec:bench}, the raw output of every pass, and the notebook that produced the tables and figures
can be found in the repository of the paper (\url{https://github.com/fredrik-johansson/new-elementary-functions}).

\space 

\appendix
\section{Tuning parameters}\label{app:params}

This appendix collects the numerical parameters of the implementation for 64-bit limbs, as found in the source tree at the commit named on the title page.
They were chosen by measurement (the comments in the source record the measured crossovers, and a script in the source tree selects and regenerates the per-size kernels of \cref{sec:codegen} on a given machine); none affects correctness, since every error bound is either independent of the parameter or expressed in terms of it.
The measurements of \cref{sec:bench} show how well the defaults fit one machine on which they were not tuned.

\Needspace{14\baselineskip}
\subsection*{Kernel selection}

\begin{center}
\small
\begin{tabularx}{\textwidth}{@{}>{\raggedright\arraybackslash}Xl@{}}
\toprule
Parameter & Value \\
\midrule
Register kernels & $n \le 3$ \\
Straight-line dense kernels & $4 \le n \le 10$ \\
Dense kernels with run-time tables & $11 \le n \le 32$ \\
Tangent from sine, cosine and a division & $n \le 22$ \\
Bitwise kernels & $33 \le n \le 600$ \\
Multi-prime kernels ($\exp$, $\sin$, $\cos$, $\tan$) & $601 \le n \le 65536$ \\
Table-free kernels ($\exp$, $\sin$, $\cos$, $\tan$) & $n > 65536$ \\
Newton--Taylor over the multi-prime kernels ($\log$, $\atan$) & $n \ge 601$ \\
Starting values of Newton--Taylor from bitwise kernels & up to $512$ limbs \\
\bottomrule
\end{tabularx}
\end{center}

\Needspace{14\baselineskip}
\subsection*{Per-size kernels}

\begin{center}
\captionsetup{hypcap=false}
\captionof{table}{Reduction depth $r$ (the remainder satisfies $t < 2^{-r}$) of the per-size kernels at $n \le 10$ limbs.
For $n \ge 4$, $r = 7L - 1$ for $L$ levels with a specialised Horner series; the entries $32$ and $63$ denote five levels,
respectively nine levels and the top level, followed by the generated rectangular-splitting series for arguments below $2^{-32}$ and $2^{-64}$.}
\label{tab:optr}
\small
\begin{tabular}{@{}lrrrrrrrrrr@{}}
\toprule
$n$ & 1 & 2 & 3 & 4 & 5 & 6 & 7 & 8 & 9 & 10 \\
\midrule
$\exp$ & 14 & 14 & 21 & 34 & 41 & 48 & 55 & 55 & 63 & 63 \\
$\logp$ & 20 & 20 & 27 & 34 & 48 & 48 & 55 & 55 & 62 & 62 \\
$\atan$ & 9 & 9 & 9 & 20 & 27 & 34 & 41 & 41 & 41 & 41 \\
$\sin$, $\cos$ & 14 & 14 & 14 & 34 & 34 & 41 & 41 & 32 & 32 & 32 \\
\bottomrule
\end{tabular}
\end{center}

\Needspace{14\baselineskip}
\subsection*{Depth of the bitwise reduction}

The default depth $r$ is a step function of $n$: the table gives, for each kernel, the values of $r$ and the least $n$ from which each value applies.
The vectorised kernels are used from $4$ limbs ($48$ for $\logp$) when a depth is requested explicitly, and from $33$ limbs by default.

\begin{center}
\small
\begin{tabularx}{\textwidth}{@{}l>{\raggedright\arraybackslash}X>{\raggedright\arraybackslash}X@{}}
\toprule
Kernel & $r$ & from $n =$ \\
\midrule
$\exp$, vectorised & 64, 96, 128, 192, 256, 320, 448, 512, 640, 768 & 1, 24, 40, 56, 80, 128, 160, 224, 256, 448 \\
$\exp$, limbs & 32, 64, 128, 192, 256, 320, 384, 448, 512 & 1, 12, 48, 125, 170, 450, 540, 700, 800 \\
$\logp$, vectorised & 96, 128, 256, 320, 448, 512 & 1, 90, 120, 240, 280, 380 \\
$\logp$, limbs & 32, 64, 128, 192, 256, 320, 448 & 1, 19, 58, 120, 300, 520, 950 \\
$\atan$, vectorised & 32, 48, 64, 96, 192, 320, 384, 512 & 1, 18, 30, 44, 88, 200, 240, 380 \\
$\atan$, limbs & 32, 64, 128, 192, 256, 320 & 1, 18, 100, 270, 450, 620 \\
$\sin, \cos, \tan$, vectorised & 48, 64, 96, 128, 192, 256, 320, 384, 448, 512, 640 & 1, 28, 32, 44, 90, 120, 150, 230, 280, 380, 420 \\
$\sin, \cos, \tan$, limbs & 32, 64, 128, 192, 256, 320, 384, 448, 512 & 1, 11, 40, 130, 330, 520, 700, 950, 1600 \\
\bottomrule
\end{tabularx}
\end{center}

\Needspace{14\baselineskip}
\subsection*{Series instead of a kernel}

For $e^{v}$ with $v \in [0,1)$ having $z$ leading zero bits, the series of the reduced argument is used directly when $z \ge z_{\min}(n)$:

\begin{center}
\small
\begin{tabular}{@{}lrrrrrrrrrr@{}}
\toprule
$n \le$ & 1 & 3 & 9 & 40 & 48 & 64 & 80 & 128 & 256 & $> 256$ \\
\midrule
$z_{\min}$ & 32 & 64 & 32 & 64 & 72 & 128 & 160 & 192 & 384 & --- \\
\bottomrule
\end{tabular}
\end{center}
(at $n = 2$ the register kernel is always used). Similar tables exist for $e^{-v}$ and for the other functions.

\Needspace{14\baselineskip}
\subsection*{Series and bit-burst}

\begin{center}
\small
\begin{tabularx}{\textwidth}{@{}l>{\raggedright\arraybackslash}X@{}}
\toprule
Parameter & Value \\
\midrule
Block size of rectangular splitting & $m \approx \sqrt{N/1.5}$, even ($\sqrt{2N/1.5}$ for joint $\sin$, $\cos$) \\
Guard bits of rectangular splitting & $\ceil{\log_2 (N+1)} + 3$ \\
$\sinh$ instead of $\exp$ series & $\nu \ge 128$ ($r < 384$), $200$ ($r < 3072$), $300$ \\
One bit-burst step & $\nu \cdot \text{threads} \ge 512$ ($r \le 128$), $600$ ($r < 1536$), $1000$ \\
Full bit-burst cascade & $\nu \ge 8192$ ($r \ge 64$), $16384$ ($r \ge 32$), $32768$ \\
Depth of table-free kernels & $r \in \{16, 32\}$ ($\exp$), $r \in \{24, 32\}$ ($\sin$, $\cos$) \\
Transformed power-table entries & used by $\ge 2$ merges, products of $150$ to $2^{20}$ limbs \\
Shared-operand products & longer product $\ge 240$ limbs \\
Leaves of the hypergeometric splitting & $24$ to $32$ terms \\
\bottomrule
\end{tabularx}
\end{center}
Here $\nu = \bits n/r$ is the nominal number of terms of the series for a remainder below $2^{-r}$.

\Needspace{14\baselineskip}
\subsection*{Multi-prime reduction, inverse functions and the AGM}

\begin{center}
\small
\begin{tabularx}{\textwidth}{@{}l>{\raggedright\arraybackslash}X@{}}
\toprule
Parameter & Value \\
\midrule
Primes and weight budget, $\exp$ & $13$ primes, $\Omega = \bits n$ \\
Gaussian primes and budget, $\sin$, $\cos$, $\tan$ & $32$ primes, $\Omega = 4 \bits n$ \\
Resynchronisation of the descent & every $8$ relations \\
Short arguments to the table-free kernels & $z$ leading zeros and at most $\lambda$ significant bits, $\lambda \le 64$ ($z \ge 16$) below $2000$ limbs, up to $\lambda \le 1024$, $4096$, $32768$ ($z < 16$, $z \ge 16$, $z \ge 64$) from $30000$ limbs \\
Newton--Taylor terms, $\log$ & $6, 8, 10, 12$ for $n \le 64$, $\le 2000$, $\le 8000$, $> 8000$ \\
Newton--Taylor terms, $\atan$ & $3, 4, 5, 6$ for the same ranges \\
Order of the AGM series & $8$ for $n < 1024$, else $12$ \\
Theta terms in the AGM logarithm & $4$ \\
\bottomrule
\end{tabularx}
\end{center}

\Needspace{14\baselineskip}
\subsection*{Roots of unity}

\begin{center}
\small
\begin{tabularx}{\textwidth}{@{}l>{\raggedright\arraybackslash}X@{}}
\toprule
Parameter & Value \\
\midrule
Order of the Chebyshev step & $12$ (at most $16$; at most $11$ terms of each series) \\
Largest denominator of the Chebyshev iteration & $2^{56}$ \\
Largest bit length of $Q$ by precision $n$ & 0, 3, 7, 8, 9, 10, 12, 17, 19, 20, 25, 30, 40, 43, 48 for $n$ below 48, 96, 160, 224, 320, 448, 640, 1280, 1792, 2560, 6144, 12288, 24576, 49152, 98304 limbs respectively; no limit beyond \\
Half-angle chains ($Q = 2^k Q_0 > 12$, $Q_0 \in \{1, 3, 5\}$, $L = k + 1$) & from $L^2$ limbs; up to $1024$ limbs if $L > 6$ unless only the cosine is wanted \\
Closed forms & $Q \le 4$ and $Q = 6$ always; $Q = 5, 10, 12$ from $12$ limbs; $Q = 8$ from $16$ limbs \\
\bottomrule
\end{tabularx}
\end{center}

\Needspace{14\baselineskip}
\subsection*{Guard bits of the wrappers}

\begin{center}
\small
\begin{tabularx}{\textwidth}{@{}l>{\raggedright\arraybackslash}X@{}}
\toprule
Wrapper & Guard bits \\
\midrule
\code{arb}, \code{acb}, \code{nfloat}, \code{mp_real} & $12$ below $4096$ bits, $16$ from $4096$ bits \\
\code{arf}, \code{acf}, relaxed modes & $20$ \\
\code{arf}, \code{acf}, strict modes & $24$, then $+32, +64, +128, \ldots$ on each retry \\
\bottomrule
\end{tabularx}
\end{center}
\space 

\bibliographystyle{amsplain}
\providecommand{\bysame}{\leavevmode\hbox to3em{\hrulefill}\thinspace}
\providecommand{\MR}{\relax\ifhmode\unskip\space\fi MR }
\providecommand{\MRhref}[2]{%
  \href{http://www.ams.org/mathscinet-getitem?mr=#1}{#2}
}
\providecommand{\href}[2]{#2}

\end{document}